\documentclass[11pt]{article}
\usepackage{preamble}

\begin{document} 
\begingroup\allowdisplaybreaks
\begin{titlepage}
\begin{flushright}
UWThPh  2026-11
\end{flushright}

\vskip 2cm
\begin{center}

{\Large{\textbf{
\boldmath $\SLtwoZ$ Dualization Algorithm for Line Defects
}}}\\

\vspace{15mm}
{{\large 
Alessandro Brolis${}^{a,b}$, 
Fabio Marino${}^c$, 
Sara Pasquetti${}^{a,b}$
}} 
\\[5mm]
\noindent {${}^a$\em Dipartimento di Fisica, Universit\`a di Milano–Bicocca, \\ Piazza della Scienza 3, I-20126 Milan, Italy,}
\\[5mm]
\noindent {${}^b$\em INFN, Sezione di Milano–Bicocca, \\ Piazza della Scienza 3, I-20126 Milan, Italy,}
\\[5mm]
\noindent {${}^c$\em Fakultät für Physik, Universität Wien, \\ Boltzmanngasse 5, 1090 Vienna, Austria.}
\\[5mm]
Email: 
{\tt{a.brolis2@campus.unimib.it}},\\
{\tt{fabio.marino@univie.ac.at}},\\ 
{\tt{sara.pasquetti@gmail.com}}
\\[15mm]
\end{center}

\begin{abstract}
We extend the $\SLtwoZ$ dualization algorithm for 3d $\Ncal=4$ linear and
circular quivers to theories decorated by line defects. We first show that
the coupled 1d/3d systems realizing vortex loops in rank-$r$ antisymmetric
representations are reproduced, on the squashed sphere $S^3_b$ and for
generic axial mass, by trigonometric Ruijsenaars-Schneider difference
operators acting on the bulk QFT blocks. The eigenvalue equations of these
operators provide crossing relations through the $\Scal$-, $\Tcal$- and
$\Ttcal$-duality walls, which promote the local duality moves of the
algorithm to moves for loop operators. In this way we derive purely within
field theory the  maps between Wilson and vortex loops across mirror dualities, recovering the results obtained from brane constructions.
The full $\SLtwoZ$ action generates dyonic loops, for which we construct
difference operators and a realization as 1d $\Ncal=2$ Chern-Simons quantum
mechanics coupled to the bulk. 
We illustrate the construction on linear and circular $\SLtwoZ$ duality webs.
\end{abstract}

\end{titlepage}

\clearpage
{\hypersetup{hidelinks} \tableofcontents}

\section{Introduction}

Infrared dualities, in which different gauge theories flow to the same infrared fixed point, are among the most remarkable non-perturbative phenomena in quantum field theory, and three dimensions provide a particularly rich setting for them.

In the context of supersymmetric field theories, mirror symmetry \cite{Intriligator:1996ex,deBoer:1996mp} is arguably the most studied infrared duality in three dimensions. For theories with $\mathcal{N}=4$ supersymmetry, it admits a realization in Hanany-Witten brane configurations \cite{Hanany:1996ie}, where D3-branes are suspended between NS5- and D5-branes. In this setup, mirror symmetry is inherited from Type IIB $\Scal$-duality, which exchanges the two types of 5-branes.

Over the past few years, a purely field-theoretic derivation of mirror symmetry has been developed through the dualization algorithm \cite{Bottini:2021vms,Hwang:2021ulb,Comi:2022aqo}.
This construction realizes mirror symmetry as a sequence of local duality moves, which provide the field-theoretic counterparts of local $\Scal$-duality transformations in the brane setup and generalize to the non-abelian case the local abelian mirror dualization of \cite{Kapustin:1999ha}.
Each move can in turn be derived from Seiberg-like dualities, such as Aharony duality \cite{Aharony:1997gp} and monopole dualities \cite{Benini:2017dud}. In this way, mirror symmetry emerges systematically as a consequence of basic infrared dualities, fitting within the broader program of deriving ``dualities from dualities'' \cite{Bottini:2022vpy}, which also encompasses the sequential deconfinement technique \cite{Pasquetti:2019uop,Benvenuti:2020gvy,Bajeot:2022lah} (see e.g.\cite{Benvenuti:2024glr,Amariti:2024usp,Amariti:2025lem} and references therein).

The dualization algorithm has subsequently been extended to the full $SL(2,\mathbb{Z})$ duality group inherited from Type IIB \cite{Comi:2022aqo} and to circular quiver theories \cite{Comi:2026lcj}, and has proven particularly effective in investigating bad theories \cite{Giacomelli:2023zkk,Giacomelli:2024laq,Comi:2025zwu}. Its local formulation has also enabled the systematic construction of mirror duals of theories with four supercharges \cite{Benvenuti:2023qtv,Benvenuti:2025huk}.

BPS line operators provide sensitive probes of infrared dynamics and of the action of dualities beyond bulk local observables. In three dimensions, Wilson and vortex loops are non-local codimension-two operators exchanged by mirror symmetry.
Wilson loops are order operators labeled by a representation of the gauge group \cite{Wilson:1974sk} and admit supersymmetric completions in $\Ncal=4$ theories \cite{Blau:1996bx}.
Vortex loops, in turn, are disorder operators defined by prescribing singular boundary conditions for gauge and matter fields near the line. Such disorder defects were already considered in Chern-Simons theories \cite{Witten:1988hf,Moore:1989yh}, while supersymmetric vortex loops were constructed in \cite{Drukker:2008jm} for ABJM theory \cite{Aharony:2008ug}.
Supersymmetric localization provides exact access to partition functions and indices decorated by these operators \cite{Kapustin:2009kz,Dimofte:2011py,Kapustin:2012iw,Drukker:2012sr}.

For abelian theories, the exchange of Wilson and vortex loops under mirror symmetry was studied using localization in \cite{Kapustin:2012iw,Drukker:2012sr}.
In particular, \cite{Kapustin:2012iw} derives this exchange by implementing the $\Scal$ operation as gauging an abelian global symmetry, with vortex insertions represented by shifts of the corresponding background gauge field.
This gives a direct field-theoretic understanding of the abelian Wilson-vortex map.
More recent studies of abelian line-defect indices include \cite{Hayashi:2025guk}; see also \cite{Hayashi:2026ngm} for Wilson line defect indices of M2-brane SCFTs.

For non-abelian theories, an additional challenge is to identify how the representation data labeling a Wilson loop are encoded in its mirror vortex defect.
A brane realization of half-BPS loop operators was developed in \cite{Hanany:2003hp,Assel:2015oxa} by introducing fundamental strings (F1) and D1-branes into the Hanany-Witten setup.
Applying $\Scal$-duality exchanges F1-strings with D1-branes and leads to an explicit realization of the vortex loop dual to a given Wilson loop as a coupled one-dimensional/three-dimensional system \cite{Assel:2015oxa}.\footnote{
Wilson loops also admit a realization in terms of one-dimensional degrees of freedom coupled to the bulk, using 1d Fermi multiplets \cite{Assel:2015oxa}.
}
The defect theory is an $\Ncal=4$ supersymmetric quiver quantum mechanics (SQM), whose gauge ranks and matter content encode the representation of the original Wilson loop. Its quiver can be read from the D1-brane configuration in the mirror setup, involving bulk D3-branes and additional NS5/NS5$'$-branes.\footnote{
Related constructions of BPS line defects using $1$d $\Ncal=2$ quiver quantum mechanics coupled to $3$d $\Ncal=2^*$ SQCD were developed in \cite{Closset:2023bdr, Closset:2025akk, Closset:2026bnk}; see also \cite{Cheng:2026dqr}, where the defect indices realize K-theoretic stable envelopes of $T^*\mathrm{Gr}(k,n)$.
}

The resulting non-abelian mirror maps were verified in \cite{Assel:2015oxa} by matching Wilson and vortex loop expectation values on the round sphere $S^3$.
For the vortex defects, the localized expression combines the bulk partition function with the supersymmetric index of the coupled SQM \cite{Cordova:2014oxa,Hori:2014tda}.
Further developments in the study of vortex loops and line-defect duality maps include \cite{Closset:2016arn, Dimofte:2019zzj,Dey:2021jbf,Dey:2021gbi,Nawata:2021nse,Hosomichi:2021gxe,Thull:2022lif}.

In this work, we extend the dualization algorithm to 3d $\Ncal=4$ dualities decorated by half-BPS Wilson and vortex loops.
Our goal is a systematic, purely field-theoretic derivation of their mirror maps, including the non-abelian maps obtained from branes in \cite{Assel:2015oxa}.

A crucial ingredient of our construction is that, at the level of the
$S^3_b$ partition function, the coupled 1d/3d system realizing a vortex in the  rank-$r$ antisymmetric representation
is equivalent to the action of a
Ruijsenaars-Schneider difference operator
\cite{Bullimore:2014nla,Bullimore:2014awa} on the bulk QFT block.

This description allows us to supplement the elementary moves
of the dualization algorithm with the crossing identities of
\cite{Bullimore:2014awa}.
These identities relate the action of a vortex difference
operator on one side of an $\Scal$-duality wall to a Wilson
insertion on the other.\footnote{
Related intertwining relations between duality kernels and
loop operators appeared earlier in the AGT correspondence,
where Wilson and 't~Hooft operators are represented by Verlinde
loop operators acting on conformal blocks
\cite{Alday:2009fs,Drukker:2009id}.
The interpretation of conformal-block transformation kernels
as partition functions of theories supported on duality walls
was developed in \cite{Drukker:2010jp}.
}
They provide the relations needed to incorporate line defects
into the sequence of local dualizations, allowing the mirror
map to be determined directly in the difference-operator
description.

Combining these ingredients, we obtain an algorithmic construction of mirror duals decorated by Wilson and vortex loops.
We consider Wilson loops in rank-$r$ antisymmetric representations and their vortex counterparts.
Products of these insertions and their conjugates, together with representation-theoretic decompositions, allow us to extend the analysis to more general representations.

Finally, we extend the construction to the full $SL(2,\mathbb{Z})$ action, under which dyonic loop operators arise naturally, in analogy with the mixed Wilson-'t~Hooft operators of four-dimensional gauge theories and their transformation under $\Scal$-duality \cite{Kapustin:2005py}; see also \cite{Arbalestrier:2025jsg} for the $SL(2,\mathbb{Z})$ action on line operators in a non-supersymmetric setting.
The brane picture provides the physical motivation, while the derivation proceeds through field-theoretic dualities and difference-operator identities.
The dyon difference operators we obtain coincide, up to normalization, with members of the commuting families of the Ding-Iohara-Miki algebra studied in \cite{Mironov:2024sbc}; here we identify them as dyonic loop operators and provide their realization as coupled 1d/3d systems.

Along $\SLtwoZ$ duality webs, the same line defect can be realized by a 1d $\Ncal=4$ or by a 1d $\Ncal=2$ Chern-Simons quantum mechanics, depending on the duality frame.
Dyons with higher D1-charge can be generated by further duality-wall conjugations; explicit closed-form expressions for the corresponding difference operators are left for future work.

The dualization algorithm has also been extended to theories with four supercharges, in particular to the chiral-planar dualities of 3d $\mathcal{N}=2$ Chern-Simons-matter theories \cite{Benvenuti:2025huk}. In an upcoming paper \cite{N2paper} we obtain the line-defect maps for these dualities as the $\mathcal{N}=2$ limit of the results derived here. In that setting a simple brane realization of the defects is generally not available, and the field-theoretic, difference-operator approach developed in this work is the natural, and often the only, tool to derive the duality maps.

The difference-operator language also offers a direct route beyond the cases treated here. Difference operators compose naturally, and their crossing relations with the duality walls hold for arbitrary ordered products of insertions. This gives access to loops in general representations and to multiple line insertions.

Our analysis in this work is carried out at the level of the $S^3_b$ partition function. Since line defects act by difference operators also on the superconformal index, the same local construction applies to defect-decorated indices. The index provides a much finer probe than the sphere partition function: it allows for the spectroscopy of local operators in the presence of defects, and it can be used to investigate the topological field theories arising in suitable limits. These applications will play a central role in the $\Ncal = 2$ analysis of \cite{N2paper}. 

\paragraph{Organization of the paper.}
In Section~\ref{sec:preliminaries} we present a quick review of the $\SLtwoZ$ dualization algorithm for 3d $\Ncal=4$ theories. In Section~\ref{sec:loops} we introduce the BPS line defects analyzed in this work, namely Wilson, vortex and dyon loops. We discuss both their UV realization as coupled 1d/3d systems and their 
partition function contribution as characters or difference operators. In Section~\ref{subsec:loops_and_dualitywalls} we extend the algorithmic formalism to the presence of line defects. To this end, we present crossing relations between the defects and the duality walls, and derive  how the defects transform under $\SLtwoZ$ transformations. In Sections~\ref{sec:loops_in_SQCD} and~\ref{sec:loops_in_TUN} we put the dualization algorithm to work, deriving the mirror maps between Wilson and vortex loops in a non-abelian $U(N)$ gauge theory with fundamental hypermultiplets (SQCD) and in the $T[U(N)]$ theory of Gaiotto and Witten \cite{Gaiotto:2008ak}, respectively. We show that our framework recovers the duality maps of \cite{Assel:2015oxa}. Finally, in Section~\ref{sec:SL2Z_webs}, we exploit the algorithm to map BPS line defects across full $\SLtwoZ$ duality webs involving linear and circular quiver theories.

\section{\texorpdfstring{\boldmath Quick review: $\SLtwoZ$ dualization algorithm}{Quick review: SL(2,Z) dualization algorithm}}
\label{sec:preliminaries}
In this section we briefly review the dualization algorithm of \cite{Bottini:2021vms,Hwang:2021ulb,Comi:2022aqo}.
For 3d $\mathcal{N}=4$ quiver theories, the algorithm constructs the dual of a given theory entirely within field theory. In this way it gives a field-theoretic proof of mirror duality, whose only inputs are elementary Seiberg-like dualities.

From the string theory perspective, mirror dualities descend from Type IIB $\Scal$-duality. Linear and circular 3d $\Ncal=4$ quivers are realized by Hanany-Witten brane setups, and on these $\mathcal{S}$-duality acts brane by brane: every 5-brane gets conjugated by an $\mathcal{S}$-duality wall placed on its left and an $\mathcal{S}^{-1}$-wall placed on its right, namely
$\text{D5}= \mathcal{S}\!\cdot\! \text{NS5} \!\cdot\! \mathcal{S}^{-1}$ and $\overline{\text{NS5}}= \mathcal{S} \!\cdot\! \text{D5} \!\cdot\! \mathcal{S}^{-1}$ \cite{Gaiotto:2008ak,Gulotta:2011si,Assel:2014awa}.
The dualization algorithm is the field-theoretic implementation of this local action. We now summarize its main ingredients, and refer to Appendix~\ref{app:dualization_algorithm} for the complete treatment.

Following \cite{Gaiotto:2008ak}, the $\Scal$-duality wall is realized in field theory by the $FT[U(N)]$ theory,\footnote{$FT[U(N)]$ differs from the $T[U(N)]$ theory of \cite{Gaiotto:2008ak} by a set of gauge-singlet chiral multiplets which flip its Higgs branch moment map.} denoted in compact notation by
 \begin{equation}
    \mathcal{S}^{\pm 1}\text{-wall} :\;\;
    \includegraphics[width=0.14\textwidth, valign=c, raise=1ex]{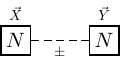}
    \;\;.
 \end{equation}
The theory has a Lagrangian UV description \eqref{eq:S_wall_eq}, reviewed in Appendix~\ref{app:dualization_algorithm}, and it is self-mirror: exchanging its manifest $U(N)$ flavor symmetry with its emergent $U(N)$ topological symmetry leaves it invariant,
\begin{equation}
    \Zcal^{(N,N)}_{\Scal^{\pm 1}}(\vec{X};\vec{Y};m_A)
    \;\;
    =
    \;
     \includegraphics[width=.5\textwidth, valign=c, raise=-0.4ex]{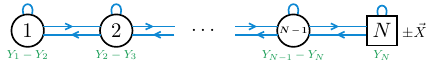}
     \,.
     \label{eq:S_wall_eq}
\end{equation}
Here, and throughout the paper, a quiver diagram stands for the $S^3_b$ partition function of the corresponding UV theory; explicit expressions are given in Appendix~\ref{app:dualization_algorithm}, and our quiver conventions in Appendix~\ref{app:conventions}.

The group relation $\Scal\Scal^{-1}=1$ is reflected in the fact that an $\Scal$-wall and an $\Scal^{-1}$-wall glued together give the identity. For the partition function this reads \cite{Bottini:2021vms}
\begin{equation}
    \Zcal^{(N,N)}_{\Scal^{\pm 1}}(\vec{X};\vec{Z};m_A)
    \Delta_{N}(\vec{Z};m_A)
    \Zcal^{(N,N)}_{\Scal^{\mp 1}}(\vec{Z};\vec{Y};m_A)
    =
    \Idwall{X}{Y}{N}{N}
    \,,
\end{equation}
where, as explained in Appendix~\ref{app:conventions}, an integration over Cartan fugacities appearing twice is always implied, and $\Delta_N(\vec{X};m_A)$ is the $\mathcal{N}=4$ vector-multiplet measure of \eqref{eq:def_DeltaN_3d}. The r.h.s.~is the Identity-wall
\begin{equation}
    \Idwall{X}{Y}{N}{N}
    =
    \frac{1}{\Delta_N(\vec{X};m_A)} \sum_{\sigma\in S_N}\prod_{j=1}^{N}\delta\left(X_j-Y_{\sigma(j)}\right)
    \,
    =
    \,\,
    \includegraphics[width=0.24\textwidth, valign=c, raise=1ex]{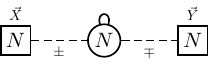}
    \;\,,
    \label{eq:idwall_def_dummy}
\end{equation}
where the adjoint chiral $a$ is coupled to the moment maps $A_L$ and $A_R$ of the left and right $\mathcal{S}$-walls through the superpotential $W=a(A_L+A_R)$.

The second ingredient is a set of elementary QFT blocks, one for each type of 5-brane:
 \begin{equation}
        \includegraphics[width=0.16\textwidth, valign=c, raise=-1ex]{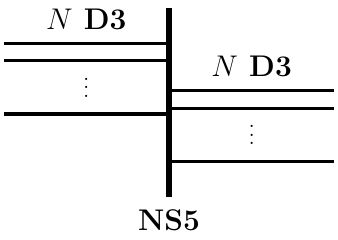}
        \qquad\quad
        \Zcal_{\Bcal_{(\pm1,0)}}^{(N,N)}(\vec{X};\vec{Y};V;m_A)
        \;
        =
        \includegraphics[width=0.2\textwidth, valign=c, raise=-1ex]{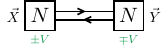}
        \,,
        \label{eq:B10_FirstDef}
    \end{equation}
        \begin{equation}
        \includegraphics[width=0.16\textwidth, valign=c, raise=0ex]{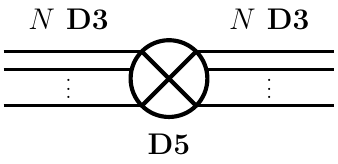}
        \qquad\quad
        \Zcal_{\Bcal_{(0,\pm1)}}^{(N,N)}(\vec{X};\vec{Y};V;m_A)
        \;
        =
        \includegraphics[scale=1.14, valign=c, raise=5.1ex]{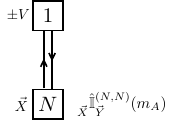}
        \,,
        \label{eq:B01_First_Def_with_I}
    \end{equation}
which we call the bifundamental block and the flavor block, respectively.
Each block should be regarded as a matrix whose two indices run over the two $N$-component parameter vectors of its $U(N)$ global symmetries. For this reason, the flavor block comes together with an Identity-wall.

The action of $\Scal$-duality on these blocks is captured by two basic duality moves:
\begin{enumerate}
\item The bifundamental block is $\mathcal{S}$-dualized into a fundamental flavor, which is the field-theory version of $\overline{\text{NS5}}=\mathcal{S} \!\cdot\! \text{D5} \!\cdot\! \mathcal{S}^{-1}$:
\begin{equation}
    \includegraphics[width=.45\textwidth]{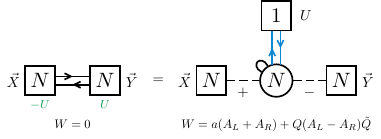}
\end{equation}
On the right-hand side we have written the superpotential, which couples the moment maps of the $\mathcal{S}$-walls to the adjoint chiral $a$ and to the fundamental and antifundamental chirals $Q$ and $\Tilde{Q}$. In terms of partition functions, this move is the identity
\begin{align}
    &
    \Zcal_{\Bcal_{(-1,0)}}^{(N,N)}(\vec{X};\vec{Y};U;m_A)
    =
    \label{eq:Sdualisation_B10_SB01_symmetric}\\
    &\qquad
    \Zcal_{\Scal}^{(N,N)}(\vec{X};\vec{Z};m_A)
    \Delta_N(\vec{Z};m_A)
    \Zcal_{\Bcal_{(0,1)}}^{(N,N)}(\vec{Z};\vec{W};U;\widehat{m}_A)
    \Delta_N(\vec{W};m_A)
    \Zcal_{\Scal^{-1}}^{(N,N)}(\vec{W};\vec{Y};m_A)
    \,.\nonumber
    \end{align}
\item The inverse move turns a fundamental block into a bifundamental block, realizing $\text{D5} = \mathcal{S} \!\cdot\! \text{NS5} \!\cdot\! \mathcal{S}^{-1}$ in field theory:
\begin{equation}
    \includegraphics[width=.54\textwidth]{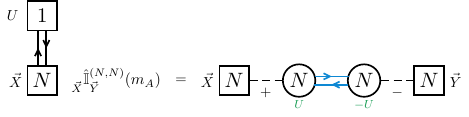}
\end{equation}
The corresponding partition function identity is
\begin{align}
    &
    \Zcal_{\Bcal_{(0,1)}}^{(N,N)}(\vec{X};\vec{Y};U;m_A)
    =
    \nonumber\\
    &\quad
    \Zcal_{\Scal}^{(N,N)}(\vec{X};\vec{Z};m_A)
    \Delta_N(\vec{Z})
    \Zcal_{\Bcal_{(1,0)}}^{(N,N)}(\vec{Z};\vec{W};U;\widehat{m}_A)
    \Delta_N(\vec{W})
    \Zcal_{\Scal^{-1}}^{(N,N)}(\vec{W};\vec{Y};m_A)
        \label{eq:Sdualisation_B01_SB10_symmetric}
    \,.
\end{align}
\end{enumerate}
Within this framework, any linear or circular quiver with unitary gauge nodes can be expressed as an ordered product of blocks, the gauge nodes being restored by a Haar integration over the repeated fugacities.
Figure~\ref{fig:algorithm_example} shows the algorithm at work on a portion of a linear quiver.
\begin{figure}[!ht]
    \centering
    \includegraphics[width=1\textwidth]{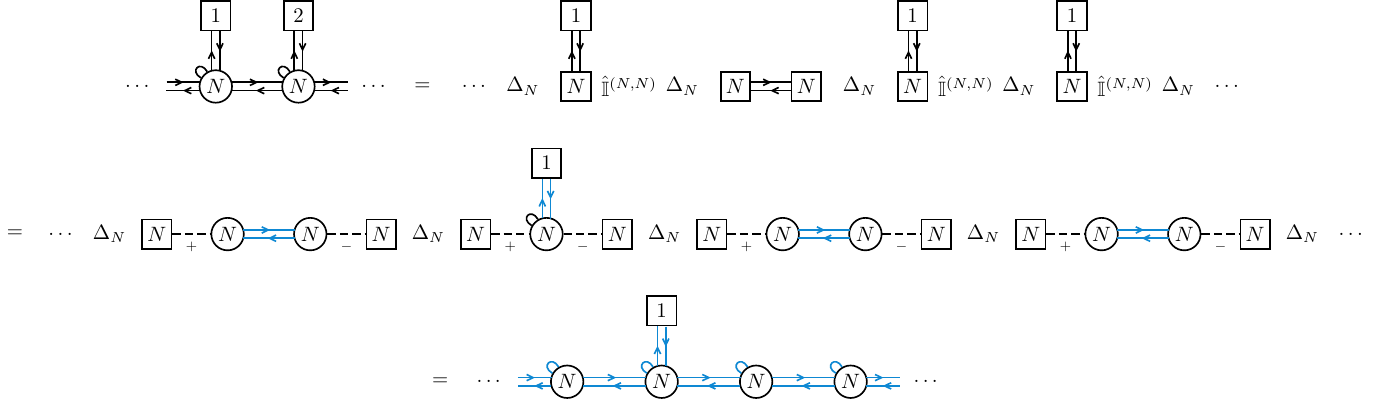}
  \caption{The three steps of the dualization algorithm. The quiver is first cut into QFT blocks; each block is then dualized by a basic move; finally, adjacent $\mathcal{S}$-walls are fused into Identity-walls and the repeated Cartans are integrated back, giving the mirror theory. Following each step carefully, all parameters (FI parameters, flavor fugacities, etc.) are mapped across the duality.
   }
    \label{fig:algorithm_example}
\end{figure}

For simplicity, the review above is restricted to QFT blocks and Identity-walls of constant rank $N$. When the ranks vary along the quiver, one chops it into \textit{asymmetric} $U(N)\times U(M)$ bifundamental blocks; their dualization involves \textit{asymmetric} Identity-walls, which are then removed in an additional step.
Several examples of this procedure appear in the body of the paper, and a more complete discussion can be found in Appendix~\ref{app:dualization_algorithm} and in \cite{Comi:2022aqo}.

The algorithm has also been generalized to theories with $\Ncal=2$ supersymmetry \cite{Benvenuti:2023qtv, Benvenuti:2024mpn} and to the full $\SLtwoZ$ duality group \cite{Comi:2022aqo}. The generators $\Scal$ and $\Tcal$ of $\SLtwoZ$ obey
\begin{align}
    \Scal^{-1} &= -\Scal\,,\qquad (\Scal\Tcal)^3 = \bbone\,,
    \label{eq:propr_Swall}
\end{align}
which implies in particular $\Tcal = (\Scal\Tcal\Scal\Tcal\Scal)^{-1}$.
It is also useful to define the further generator \cite{Gaiotto:2008ak,Assel:2014awa}
\begin{equation}
    \Ttcal \;\equiv\; \Tcal\Scal^{-1}\Tcal \;=\; -\Scal\Tcal^{-1}\Scal \,,
    \label{eq:def_Tt_as_operator}
\end{equation}
and the three elements are represented by the matrices
\begin{equation}
    \Scal=\begin{pmatrix} 0 & -1 \\ 1 & 0 \end{pmatrix}\,,\qquad
    \Tcal=\begin{pmatrix} 1 & 0 \\ 1 & 1 \end{pmatrix}\,,\qquad
    \Ttcal=\begin{pmatrix} 1 & 1 \\ 0 & 1 \end{pmatrix}\,.
    \label{eq:SL2Z_operators_matrices}
\end{equation}
They act on doublets labeling $(p,q)$ 5-branes, \ie bound states with NS5-charge $p$ and D5-charge $q$,\footnote{More precisely, a $(p,q)$ 5-brane carries magnetic charges $p$ and $q$ under the NS-NS and R-R two-forms $B_2$ and $C_2$, respectively. The $(-p,-q)$ 5-brane is the $(p,q)$ 5-brane with reversed orientation.}
\begin{equation}
    \begin{pmatrix} p\\q \end{pmatrix}
    \rightarrow \, p\,(\text{NS}5)+q\,(\text{D}5)\,,
    \label{eq:pq_5_branes}
\end{equation}
which we write in short as $\left(\begin{smallmatrix}p\\q\end{smallmatrix}\right)=(p,q)$.
This is the origin of the labels of the QFT blocks in \eqref{eq:B10_FirstDef} and \eqref{eq:B01_First_Def_with_I}.
Throughout this paper the NS5-charge is restricted to $p\in\{0,\pm1\}$, whereas the D5-charge $q$ can be any integer.

In field theory, the $\Tcal$ generator is realized by the $\Tcal$-wall, i.e.~a background Chern-Simons level $+1$ together with an Identity-wall:
\begin{equation}
    \Zcal^{(N,N)}_{\Tcal^{\pm 1}}(\vec{X};\vec{Y};m_A)
    \;\,
    =
    \;
     \includegraphics[width=.22\textwidth, valign=c, raise=1.5ex]{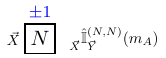}
     \,.
     \label{eq:T_wall_eq}
\end{equation}
Similarly to the NS5- and D5-branes, a $(1,q)$-brane is associated with its own QFT block:\footnote{The $(\pm1,q)$ configuration is obtained from the $(\pm1,0)$ one, \ie from an NS5-brane, through the action of powers of $\Tcal$.}
 \begin{equation}
        \includegraphics[width=0.16\textwidth, valign=c, raise=-1ex]{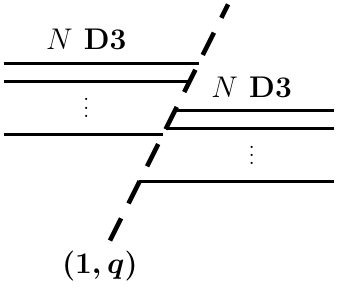}
        \qquad\quad
        \Zcal_{\Bcal_{(\pm1,q)}}^{(N,N)}(\vec{X};\vec{Y};V;m_A)
        \;\,
        =
        \includegraphics[width=0.214\textwidth, valign=c, raise=0.5ex]{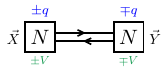}
        \,.
    \end{equation}

For a generic QFT block, the basic duality moves are $S^3_b$ partition function identities which take, schematically, the form of a \emph{conjugation} by a pair of walls $\Mcal$, $\Mcal^{-1} \in \SLtwoZ$:
\begin{equation}
\Bcal_{(p,q)}=\Mcal\,\Bcal_{(p',q')}\,\Mcal^{-1}
\qquad\text{with}\qquad
\begin{pmatrix} p \\ q\end{pmatrix}=\Mcal\begin{pmatrix} p' \\ q'\end{pmatrix}\,.
\label{eq:conjugation_move}
\end{equation}
For the basic charges $p,q\in\{0,\pm1\}$ and for $\Mcal=\Scal$, $\Tcal$, $\Ttcal$, the rule \eqref{eq:conjugation_move} gives
\begin{equation}
\begin{aligned}
\Bcal_{(\pm1,0)}&=\Scal\,\widehat{\Bcal}_{(0,\mp1)}\,\Scal^{-1}\,,\\
\Bcal_{(0,\pm1)}&=\Scal\,\widehat{\Bcal}_{(\pm1,0)}\,\Scal^{-1}\,,\\
\Bcal_{(\pm1,1)}&=\Scal\,\Bcal_{(1,\mp1)}\,\Scal^{-1}\,,
\end{aligned}
\qquad
\begin{aligned}
\Bcal_{(\pm1,0)}&=\Tcal\,\Bcal_{(\pm1,\mp1)}\,\Tcal^{-1}\,,\\
\Bcal_{(0,\pm1)}&=\Tcal\,\Bcal_{(0,\pm1)}\,\Tcal^{-1}\,,\\
\Bcal_{(\pm1,\pm1)}&=\Tcal\,\Bcal_{(\pm1,0)}\,\Tcal^{-1}\,,
\end{aligned}
\qquad
\begin{aligned}
\Bcal_{(\pm1,0)}&=\Ttcal\,\Bcal_{(\pm1,0)}\,(\Ttcal)^{-1}\,,\\
\Bcal_{(0,\pm1)}&=\Ttcal\,\widehat{\Bcal}_{(\mp1,\pm1)}\,(\Ttcal)^{-1}\,,\\
\Bcal_{(\pm1,\pm1)}&=\Ttcal\,\widehat{\Bcal}_{(0,\pm1)}\,(\Ttcal)^{-1}\,,
\end{aligned}
\label{eq:basic_moves_schematic}
\end{equation}
where a hat, $\widehat{\Bcal}$, indicates that the block has twisted axial mass (cyan edges in our color code).
These moves are genuine IR dualities, proven in \cite{Bottini:2021vms,Hwang:2021ulb,Comi:2022aqo} through repeated use of Seiberg-like dualities, and they constitute the core of the dualization algorithm.
The associated $S^3_b$ partition function identities are listed in Appendix~\ref{app:dualization_algorithm}; for instance, the first relations in the first and second lines of \eqref{eq:basic_moves_schematic} stand for \eqref{eq:Sdualisation_B10_SB01} and \eqref{eq:Sdualisation_B01_SB10}, respectively.

\section{Wilson, vortex and dyon loops}
\label{sec:loops}

In this section we discuss the line defects relevant for the present work, namely Wilson, vortex and dyon loops. For each of them we present a microscopic realization as a coupled 1d/3d system and a realization as a character or difference operator, based on supersymmetric localization on the squashed $S^3_b$. The latter will be instrumental for developing an $\SLtwoZ$ dualization algorithm in the presence of defects.

The straight line defects considered here are distinguished by the 1d subalgebra of the 3d $\Ncal=4$ Poincar\'e superalgebra they preserve. Wilson and vortex lines are half-BPS and preserve 1d $\Ncal=4$ superalgebras with unbroken $U(1)_C\times SU(2)_H$ and $SU(2)_C\times U(1)_H$ R-symmetries, respectively \cite{Assel:2015oxa}. In the IR they flow to half-BPS superconformal line defects \cite{Assel:2015oxa}.
Line defects in 3d $\Ncal=4$ can also be engineered by configurations of 1-branes or strings in the Hanany-Witten brane setup realizing the quiver \cite{Hanany:2003hp,Assel:2015oxa}. Moreover, while it has already been shown that half-BPS line defect insertions can be realized by coupling a 1d $\Ncal=4$ supersymmetric gauged quantum mechanics (SQM) defect theory to the 3d bulk \cite{Assel:2015oxa}, we provide here an analogous microscopic definition for dyon loops, featuring a 1d $\Ncal=2$ Chern-Simons SQM, which we fix by requiring that its index reproduces the action of the dyon difference operator. For vortex and dyon loops we also illustrate the correspondence between the associated 1d SQM theory and a difference operator realization of the defect.

One important fact we will exploit is that such line defects can be placed on $S^3_b$ supersymmetrically. For generic $b$, this requires the loop to wrap one of the two circles on which the orbits of the $U(1)\times U(1)$ isometry degenerate, so that it preserves the supercharge used for localization (see \cite{Willett:2016adv,Pestun:2016zxk,Hosomichi:2014hja,Teschner:2016yzf} for reviews, and \cite{Drukker:2012sr,Hosomichi:2021gxe} for vortex loops).

\subsection{Wilson loops}
\label{subsec:WilsonLoop}

Wilson loops are non-local and gauge invariant operators labeled by a representation $\mathcal{R}$ of the gauge (or flavor) group. In a 3d $\Ncal=4$ UV gauge theory, they can be written in Lorentzian signature as
\begin{equation}
    \Wloop_{\mathcal{R}} = \text{Tr}_{\mathcal{R}}\, \Pcal \exp \oint i \left( A_\mu \dot{x}^\mu + \sqrt{-\dot{x}^2}\, \sigma \right) d\tau \,,
\label{eq:WL_flat}
\end{equation}
where $A_\mu$ is the gauge field inside the 3d $\Ncal=2$ vector multiplet contained in the $\Ncal=4$ vector and $\sigma\equiv\sigma_3$ is the real scalar.
For a straight timelike contour $x^\mu(\tau)$ in flat space, this coupling defines a half-BPS line defect. The scalar $\sigma_3$ is one component of the triplet $\vec{\sigma}=(\sigma_1,\sigma_2,\sigma_3)$ transforming under the $SU(2)_C$ factor of the R-symmetry, so its coupling breaks $SU(2)_C$ to $U(1)_C$.
When the vector multiplet is taken to be non-dynamical, this expression defines a flavor Wilson loop for a global symmetry.

It was shown in \cite{Hanany:2003hp,Assel:2015oxa} that Wilson loops are engineered in Type IIB brane setup by F1-strings ending on D3-branes on one side and on D5- or D5'-branes on the other, depending on whether the line operator is in the symmetric or antisymmetric representation respectively.
They also admit an equivalent description in field theory in terms of a 1d defect theory coupled to the 3d bulk \cite{Assel:2015oxa}. In the case of a $U(N)$ Wilson line, this comprises a 1d $\Ncal=4$ Fermi multiplet. Projecting onto the sector with $r$ fermionic excitations produces the Wilson line in the rank-$r$ antisymmetric representation.

Expectation values of supersymmetric Wilson loops can be computed exactly by supersymmetric localization \cite{Kapustin:2009kz,Hama:2010av,Hama:2011ea}. On $S^3_b$, the path integral reduces to a matrix integral over the Cartan subalgebra of the gauge group, and \eqref{eq:WL_flat} inserts in the integrand a character in the representation $\mathcal{R}$ of $U(N)$ evaluated on the exponentiated gauge fugacities. Depending on which $S^1$ inside the $S^3_b$ is wrapped by the loop, the fugacities enter rescaled by $b$ or $b^{-1}$ \cite{Tanaka:2012nr,Drukker:2012sr,Kapustin:2013hpk}.
A flavor Wilson loop inserts the same character evaluated on the mass parameters of the flavor symmetry.

In this paper we restrict to loop operators in the rank-$r$ \emph{antisymmetric representation}.
Consider a group $U(N)_X$ with fugacities $\vec{X}=(X_1,\dots,X_N)$.
In our conventions, the Wilson loops in the rank-$r$ antisymmetric representation wrapping the two circles of $S^3_b$ insert respectively
\begin{align}
    \Wloop_r^{(N)}(\vec{X})
    &\equiv
    \chi_r^{(N)}(\vec{X})
    =
    \sum_{1\leq j_1<\dots<j_r\leq N}
    e^{-2\pi b (X_{j_1}+\dots+X_{j_r})}
    \,,
\label{eq:wilson_loop_def}
\end{align}
and $\widetilde{\Wloop}_r^{(N)}(\vec{X})$, obtained from~\eqref{eq:wilson_loop_def} by replacing $b\to b^{-1}$.
Flipping the sign of the fugacities gives the characters in the conjugate antisymmetric representation: $\Wloop_r^{(N)}(-\vec{X})=\Wloop_{\bar{r}}^{(N)}(\vec{X})$.

\subsection{Vortex loops}
\label{subsec:VortexLoop}

Vortex defects are codimension-two disorder operators in 3d theories defined by the path integral with a prescribed singular behavior for gauge and matter fields with a non-trivial holonomy around curves linking the line \cite{Drukker:2012sr,Kapustin:2012iw}. Placing the line along the $x^3$ axis in flat space and denoting by $(r,\varphi)$ the polar coordinates of the transverse $(x^1,x^2)$ plane, a vortex configuration is characterized by a singular connection $A\sim \beta \diff{\varphi}$ and field strength $F_{12}=2\pi\beta\delta^{(2)}(x^1,x^2)$, with $\beta$ in the Cartan subalgebra of the gauge group.

Vortex lines in 3d $\Ncal=4$ quiver theories are half-BPS line defects that can be engineered in Type IIB brane setup by D1-branes ending on D3-branes on one end and on NS5- or NS5'-branes on the other,
depending on whether the representation is symmetric or antisymmetric, respectively
\cite{Hanany:2003hp,Assel:2015oxa}. Moreover, \cite{Assel:2015oxa} argued that a UV microscopic definition of vortex loops can be read from the brane setup, and is obtained by adding 1d $\Ncal=4$ quantum mechanical degrees of freedom on the line coupled to the 3d $\Ncal=4$ bulk.

It was shown in \cite{Assel:2015oxa,Hosomichi:2021gxe} that localization computes a vortex-loop insertion by combining the bulk (round $S^3$ or squashed $S^3_b$) partition function with the 1d $\Ncal=4$ SQM index on a circle \cite{Cordova:2014oxa,Hori:2014tda}. The normalized expectation value is obtained by dividing the resulting coupled partition function by the bulk partition function. Remarkably, a vortex loop on $S^3_b$ can also be realized by a difference (or shift) operator acting on the Cartan fugacities of the $U(N)$ symmetry node where it is inserted \cite{Bullimore:2014nla,Gaiotto:2012xa}.
We now review both the 1d $\Ncal=4$ SQM realization of a vortex in the antisymmetric representation and its difference operator description, and we establish an explicit correspondence between them.

\subsubsection{Vortex loops as coupled 1d/3d systems}
\label{subsubsec:VortexLoop_as_1d/3d_coupled}
The 1d defect theory realizing $U(N)$ vortex loops in a 3d $\Ncal=4$ bulk is a 1d $\Ncal=4$ quiver quantum mechanics (SQM) specified by the representation of $U(N)$ \cite{Assel:2015oxa}.
The case of vortices in the rank-$r$ antisymmetric representation is the simplest one, as the associated SQM consists of a single gauge group factor $U(r)$ with fundamental and antifundamental $\Ncal=4$ chiral multiplets.

The 1d/3d coupling identifies flavor symmetries of the SQM with bulk gauge or flavor symmetries. The corresponding bulk vector multiplets gauge these SQM symmetries when they are dynamical, or provide background couplings when they are non-dynamical. The matter fields are coupled through the superpotential
\begin{equation}
    W = \Tilde{q}^{\,i}_I q^I_a Q^a_i
    \label{eq:1d3d_coupling_cubic_superpotential}
\end{equation}
between the 1d chiral multiplets $q$, $\Tilde{q}$ and the bulk hypermultiplet restricted to the defect\footnote{Here $Q$ denotes the 1d $\Ncal=4$ chiral multiplet obtained from the appropriate component of a bulk $\Ncal=4$ hypermultiplet restricted to the line.}.
Here the index $I$ is a 1d gauge index, while $i$ and $a$ are simultaneously indices for the 1d flavor symmetries and for the 3d flavor or gauge symmetries.
This coupling is constrained by the embedding of the preserved 1d $\Ncal=4$ supersymmetry algebra into the 3d $\Ncal=4$ Poincar\'e superalgebra. We refer the reader to Appendix~\ref{app:coupling_bulk-defect_1d-3d} and \cite{Assel:2015oxa} for more details.

Consider the case where the bulk is a bifundamental hypermultiplet (\ie a Wess-Zumino model), namely the QFT block $\Bcal_{(1,0)}$.
The 1d/3d coupled system realizing a vortex insertion can be encoded in a mixed 1d/3d quiver diagram which directly assigns a cubic superpotential \eqref{eq:1d3d_coupling_cubic_superpotential} (see for example Figure~\ref{fig:VL_coupled}, representing a $U(N)_X$ vortex loop for the bifundamental hyper, as explained below).
\begin{figure}[!ht]
    \centering
    \includegraphics[width=0.16\textwidth]{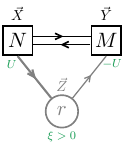}
    \caption{The 1d/3d mixed quiver realizing a vortex loop in the rank-$r$ antisymmetric representation of $U(N)_X$ for a 3d bifundamental hyper QFT block $\Bcal_{(1,0)}$. The 1d SQM is colored in \textcolor{gray}{gray} to distinguish it from the bulk. The vectors represent Cartan fugacities for each node, while the FI parameters are colored in \textcolor{Green}{green}. The thicker gray line indicates the 1d chiral providing the poles for the SQM index evaluation.}
    \label{fig:VL_coupled}
\end{figure}

The coupled 1d/3d partition function combines the $S^3_b$ partition function and the 1d $\Ncal=4$ index \cite{Hori:2014tda,Cordova:2014oxa}.
The index of the 1d defect theory realizing the vortex defect in Figure~\ref{fig:VL_coupled} reads
\begin{align}
    &
    \Ical_{\text{1d}}(\vec{X};\vec{Y};m_A;r)
    \nonumber \\
    &\quad
    =
    \Wcal^{\text{flav}}_{r}
    \left[\frac{\pi b}{\sin \pi b\left(-Q-2im_A\right)}\right]^r \frac{1}{r!} \oint \prod_{\alpha=1}^r \frac{\diff{Z_\alpha}}{2\pi}\;\Ical_{\text{vec}}(\vec{Z};m_A)\;\Ical_{\text{chir}}(\vec{Z};\vec{X};\vec{Y};m_A)
    \,,
    \label{eq:SQM_index_vortex_1dN=4}
\end{align}
where the vector and chiral multiplet contributions are
\begin{align}
    &\Ical_{\text{vec}}(\vec{Z};m_A) = \prod_{\substack{\alpha,\beta=1 \\ \alpha \neq \beta}}^r \frac{\sin \pi b \left(-i(Z_\beta - Z_\alpha) \right)}{\sin \pi b \left(Q+2im_A-i(Z_\beta - Z_\alpha) \right)}\,, \\[5pt]
    &\Ical_{\text{chir}}(\vec{Z};\vec{X};\vec{Y};m_A)  \\
    &\quad=\prod_{\alpha=1}^r \left[\prod_{n=1}^N \frac{\sin \pi b \left(-\tfrac{3}{2}im_A - \tfrac{b}{2} +i(Z_\alpha-X_n)\right)}{\sin \pi b \left(-\tfrac{im_A}{2} - \tfrac{b}{2} -i(Z_\alpha-X_n)\right)}\prod_{m=1}^M\frac{\sin \pi b \left(-\tfrac{3}{2}im_A - \tfrac{b}{2} -i(Z_\alpha-Y_m)\right)}{\sin \pi b \left(-\tfrac{im_A}{2} - \tfrac{b}{2} +i(Z_\alpha-Y_m)\right)}\right]
    \nonumber
   \,.
\end{align}
The charges of the 1d $\Ncal=4$ chiral fields are fixed by coupling the SQM to the bulk. This amounts to choosing an embedding of the 1d $\Ncal=4$ superalgebra inside the 3d $\Ncal=4$ Poincaré one and ensuring the superpotential coupling \eqref{eq:1d3d_coupling_cubic_superpotential} is uncharged under all the non-R-symmetry global symmetries. In this regard we follow \cite{Gadde:2013dda}, which provides our formula \eqref{eq:SQM_index_vortex_1dN=4} for the index upon dimensional reduction (see also Appendix~\ref{app:coupling_bulk-defect_1d-3d}).

The prefactor $\Wcal^{\text{flav}}_{r}$ is an abelian background Wilson loop inserted in the SQM index \cite{Assel:2015oxa} given by:
\begin{equation}
    \Wcal^{\text{flav}}_{r}
    =
    e^{-2\pi b w r f}
    \label{eq:bkg_WL_factor}
\end{equation}
and is sensitive to the choice of residues via the presence of the parameter $f$
\begin{equation}
    f=
\begin{cases}
    +1 \quad \text{if residues are taken on the antifundamentals}\,,\\
    -1 \quad \text{if residues are taken on the fundamentals}\,.
\end{cases}
\label{eq:f_parameter_definition}
\end{equation}

In the above, $w$ is a background FI parameter chosen as explained in the following; see the discussion below equation \eqref{eq:VL_diffoperator_on_B10}.
The dependence of $\Ical_{\text{1d}}$ on $w$ and on the chamber label $f$ is suppressed in the notation.
The coupled 1d/3d partition function is obtained by multiplying this 1d index by the $S^3_b$ partition function of the $\Bcal_{{(1,0)}}$ block \eqref{eq:B10_def}.

Here we assumed the bulk bifundamental chiral fields to which we couple the 1d chirals have R-charge 0. If we had twisted 3d chirals (of R-charge 1) we would need an SQM index which can be obtained from \eqref{eq:SQM_index_vortex_1dN=4} by replacing $m_A\to\widehat{m}_A=\tfrac{iQ}{2}-m_A$.

The index exhibits simple poles due to the matter contribution. Denoting by $\xi$ the 1d FI parameter, in the chamber $\xi>0$ residues are selected at the antifundamental poles, with $r\leq N$; while in the chamber $\xi<0$ they are selected at the fundamental poles, with $r\leq M$. To discuss both chambers we therefore assume $r\leq\min(N,M)$. These are two FI phases of the same fixed SQM and correspond in general to different vortex insertions in the bulk theory.
Throughout this work, we choose to mark the 1d chirals with respect to which we evaluate the residues by a thick gray line, as in Figure~\ref{fig:VL_coupled}.

Let us consider the case when we pick the residues at the poles given by the antifundamentals\footnote{The case of residues evaluated at the poles for fundamental chirals is analogous.} (see Figure~\ref{fig:VL_coupled}), which corresponds to turning on $\xi>0$ for the SQM. As shown in Section~\ref{subsubsubsec:VortexLoop_as_diff_operators}, such 1d $\Ncal=4$ defect theory realizes a $U(N)_X$ vortex line in the rank-$r$ antisymmetric representation of the $U(N)_X$ group of the 3d theory.
The poles are given by
\begin{equation}
    Z_\alpha=\frac{ib}{2}-\frac{m_A}{2}+X_{j_\alpha}
    \,,
    \label{eq:poles_residue_antifund}
\end{equation}
each of them being specified by a subset $\{j_{\alpha}: \alpha=1,\dots,r\} \subset \{j: j=1,\dots,N\}$.
For each subset there are $r!$ permutations of the entries of the pole vector $\vec{Z}$, all contributing the same residue. This multiplicity cancels the Weyl factor $1/r!$ in \eqref{eq:SQM_index_vortex_1dN=4}, leaving a sum over $\binom{N}{r}$ subsets. After cancellations among the sine factors, we find
\begin{align}
    \Ical_{\text{1d}}(\vec{X};\vec{Y};m_A;r)
    =
    \Wcal^{\text{flav}}_{r}
    &\sum_{\substack{\Jcal\subset\{1,\dots, N\} \\ |\Jcal|=r }}\
    \prod_{\substack{j\in \Jcal \\ k\in\overline{\Jcal}}}\; \frac{\sin \pi b\left(Q+2im_A-i(X_j-X_k)\right)}{\sin \pi b\left(-i(X_j-X_k)\right)}
    \nonumber\\
    &\qquad\qquad
    \times
    \prod_{j\in\Jcal}
    \prod_{m=1}^M\; \frac{\sin \pi b\left(-im_A-i(X_j-Y_m)\right)}{\sin \pi b\left(Q+im_A-i(X_j-Y_m)\right)}
    \,.
\end{align}
As already anticipated, from this we can compute the partition function of the coupled 1d/3d system in Figure~\ref{fig:VL_coupled} by just multiplying it by  the  $\Bcal_{{(1,0)}}$ block\footnote{
Indeed, the result in \eqref{eq:VL_SQM_result} can also be obtained by dimensional reduction of \cite[eq.~(5.33)]{Gadde:2013dda}.
}:
\begin{align}
    \Zcal_{\mathrm{1d/3d}} (\vec{X};\vec{Y};U;m_A;r)
    =
    \Zcal_{\Bcal_{(1,0)}}^{(N,M)}(\vec{X};\vec{Y};U;m_A) \,\,
    \Ical_{\text{1d}}(\vec{X};\vec{Y};m_A;r)
    \,.
    \label{eq:VL_SQM_result}
\end{align}

\subsubsection{Vortex loops as difference operators}
\label{subsubsubsec:VortexLoop_as_diff_operators}

The insertion of a vortex defect in the rank-$r$ antisymmetric representation of a (gauge or flavor) symmetry group $U(N)_X$ in a 3d $\Ncal=4$ theory can be realized by the action  on  QFT blocks of the 
Ruijsenaars-Schneider difference operator
\cite{Bullimore:2014nla,Bullimore:2014awa} 
\begin{equation}
    \Vloop_{r}^{(N)}(\vec{X};m_A)
    =
    \sum_{\substack{\Jcal\subset\{1,\dots, N\} \\ |\Jcal|=r }}\;
    \prod_{\substack{j\in \Jcal \\ k\in\overline{\Jcal}}}\;
    \frac{\sin \left(\pi b\left(Q+2im_A-i(X_j-X_k)\right)\right)}{\sin \left(\pi b\left(-i(X_j-X_k)\right)\right)} \;
    \prod_{j\in\Jcal}
    e^{ib\partial_{X_j}}
    \,,
    \label{eq:vortex_loop_def}
\end{equation}
where we denote with $\Jcal$ any possible $r$-element subset of $\{1,\dots,N\}$, and where $\overline{\Jcal}$ is the complement of $\Jcal$ inside $\{1,\dots,N\}$.
We can also define another set of operators $\widetilde{\Vloop}_r^{(N)}$ by replacing $b \to b^{-1}$ inside \eqref{eq:vortex_loop_def}.
Moreover, flipping the sign of the fugacities inside the vortex loop operator is equivalent to considering the vortex operator in the conjugate representation.
In the following, arrows specify the direction of action.
These operators are suitable to act on fundamental chiral fields that are untwisted (i.e.~carrying R-charge 0, following the conventions in Appendix~\ref{app:conventions_3dN2PF}). To act on twisted fields (carrying R-charge 1) one has to replace $m_A\to\widehat{m}_A=\tfrac{iQ}{2}-m_A$ in \eqref{eq:vortex_loop_def}.

The vortex operator  obeys a conjugation property with respect to the $\Ncal=2$ adjoint chiral field (see Appendix~\ref{app:conjugation} for a proof):
\begin{equation}
A_N(\vec{Z};\widehat{m}_A)\VloopR{r}{N}(\vec{Z};\widehat{m}_A) A_N(\vec{Z};m_A) = \VloopR{r}{N}(\vec{Z};m_A)
\,.
\label{eq:conjugation-property-adjoint}
\end{equation}
This allows one to switch between twisted and untwisted vortex
operators in the presence of adjoint chirals.

We now show that the result for the coupled 1d/3d partition function in \eqref{eq:VL_SQM_result} can be recovered by acting with the vortex difference operator \eqref{eq:vortex_loop_def} on the bifundamental QFT block $\Bcal_{(1,0)}$ \eqref{eq:B10_def}. This establishes an explicit correspondence between the two descriptions of the defect.
To see this, let us consider
\begin{align}
    &\prod_{j\in \Jcal}e^{ib\vec{\partial}_{X_j}} \Zcal_{\Bcal_{(1,0)}}^{(N,M)}(\vec{X};\vec{Y};U;m_A)
    =
    e^{-2\pi b U r} \times
    e^{2\pi i U\left(\sum_{n=1}^NX_n-\sum_{m=1}^M Y_m\right)}
    \nonumber\\
    &\qquad\times
    \prod_{n\in \overline{\Jcal}}\,\prod_{m=1}^M \sbfunc{\tfrac{iQ}{2}-m_A\pm(X_n-Y_m)}
    \prod_{j\in \Jcal}
    \prod_{m=1}^M \sbfunc{\tfrac{iQ}{2}-m_A\pm(X_j+ib-Y_m)}
    \nonumber \\
    &\qquad
    =
    e^{-2\pi b U r} \times \Zcal_{\Bcal_{(1,0)}}^{(N,M)}(\vec{X};\vec{Y};U;m_A) \prod_{j\in\Jcal}\, \prod_{m=1}^M\; \frac{\sin \pi b\left(-im_A-i(X_j-Y_m)\right)}{\sin \pi b\left(Q+im_A-i(X_j-Y_m)\right)}
    \,,
    \label{eq:vortex_on_B10}
\end{align}
where we used the shift property \eqref{eq:sb_shift} of the double sine function.
Note that an exponential factor $e^{-2\pi b U r}$ is produced by the shift of the background FI. All in all, this implies that the action of the vortex operator on the QFT block $\Bcal_{(1,0)}$ gives
\begin{align}
    & \VloopR{r}{N}(\vec{X};m_A) \, \Zcal_{\Bcal_{(1,0)}}^{(N,M)}(\vec{X};\vec{Y};U;m_A)
    =
    e^{-2\pi b U r} \,
    \Zcal_{\Bcal_{(1,0)}}^{(N,M)}(\vec{X};\vec{Y};U;m_A)
    \label{eq:VL_diffoperator_on_B10}\\
    & \times
    \sum_{\substack{\Jcal\subset\{1,\dots, N\} \\ |\Jcal|=r }}
    \;\left[\prod_{\substack{j\in \Jcal \\ k\in \overline{\Jcal}}}\; \frac{\sin \pi b\left(Q+2im_A-i(X_j-X_k)\right)}{\sin \pi b\left(-i(X_j-X_k)\right)}\right]
    \left[\prod_{j\in\Jcal}\prod_{m=1}^M\;\frac{\sin \pi b\left(-im_A-i(X_j-Y_m)\right)}{\sin \pi b\left(Q+im_A-i(X_j-Y_m)\right)}\right]
    \nonumber\,.
\end{align}

The appearance of the factor $e^{-2\pi b U r}$ is the reason why we included the abelian background Wilson loop factor $\Wcal^{\text{flav}}_{r}$ in the definition of the SQM index \eqref{eq:SQM_index_vortex_1dN=4}.
In general, the parameter $w$ in \eqref{eq:bkg_WL_factor} 
is the background FI that the QFT block acted on by the difference operator
carries on the node whose Cartans are shifted, namely the node at which the
SQM residues are evaluated. 
For example, in the setup of Figure~\ref{fig:VL_coupled} we have $\Wcal^{\text{flav}}_{r} = e^{-2\pi b r U}$. 
When this node is gauged, $w$ is in general only
part of its FI parameter, the remaining contributions coming from blocks on which the operator does not act. 
If the operator acts on a flavor block \eqref{eq:B01_def} (which carries no FI), $w$ is given by the FI of the next QFT block with non-zero NS5-charge (see the case of Figure~\ref{fig:SQCD_VL} and the related footnote~\ref{footnote:vortex_on_flavor_blocks}). 
With this definition of $\Wcal^{\text{flav}}_{r}$, the result \eqref{eq:VL_diffoperator_on_B10} precisely matches the coupled 1d/3d partition function \eqref{eq:VL_SQM_result}.

We have therefore established the equality depicted in the first line of Figure~\ref{fig:VL_sx}.
An analogous computation yields
\begin{align}
\label{negV}
    &\VloopR{r}{N}(-\vec{X};m_A) \, \Zcal_{\Bcal_{(1,0)}}^{(N,M)}(\vec{X};\vec{Y};U;m_A)
    =
    e^{2\pi b U r} \,
    \Zcal_{\Bcal_{(1,0)}}^{(N,M)}(\vec{X};\vec{Y};U;m_A)  \\
    & \times \sum_{\substack{\Jcal\subset\{1,\dots, N\} \\ |\Jcal|=r }}\;\left[\prod_{\substack{j\in \Jcal \\ k\in \overline{\Jcal}}}\; \frac{\sin \pi b\left(Q+2im_A-i(X_k-X_j)\right)}{\sin \pi b\left(-i(X_k-X_j)\right)}\right]
    \left[\prod_{j\in\Jcal}\prod_{m=1}^M \frac{\sin \pi b\left(-im_A+i(X_j-Y_m)\right)}{\sin \pi b\left(Q+im_A+i(X_j-Y_m)\right)}\right]
    \nonumber\,.
    \end{align}
This is reproduced by a coupled 1d/3d system with a different 1d $\Ncal=4$ theory, in which the chirals rotated by $U(N)_X$ are \emph{fundamentals} of $U(r)$ rather than antifundamentals. The residues are now taken at their poles, which corresponds to turning on the FI parameter $\xi'<0$ of this SQM (see Figure~\ref{fig:VL_sx}).
One can also verify that the remaining equalities in Figure~\ref{fig:VL_sx} hold.
In particular, the identities in the bottom row describe vortex loops in the rank-$r$ antisymmetric representation of $U(M)_Y$.
This allows us to establish a correspondence between the difference operator and the 1d/3d coupled system realizations of the vortex.

\begin{figure}[!htbp]
    \centering
    \includegraphics[width=1.0\textwidth]{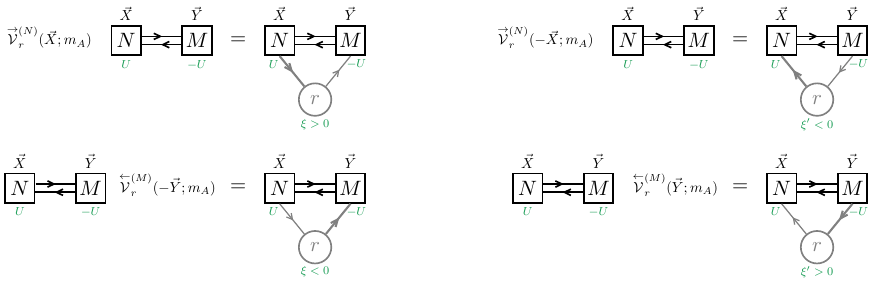}
    \caption{
    The correspondence between difference operator and 1d/3d system realizing vortex lines.
    Top: the operator with fugacity $\vec{X}$ (resp.~$-\vec{X}$) acting on the $\Bcal_{(1,0)}$ block matches the coupled 1d/3d partition function with residues evaluated at the $N$ SQM antifundamentals (resp.~fundamentals).
    Bottom: the operator with fugacity $-\vec{Y}$ (resp.~$\vec{Y}$) matches the coupled 1d/3d partition function with residues at the $M$ SQM fundamentals (resp.~antifundamentals).
    }
    \label{fig:VL_sx}
\end{figure}

\subsection{Dyon loops}
\label{subsec:dyon_loops}

We now introduce a difference operator generalizing the vortex loop \eqref{eq:vortex_loop_def}. We name it dyon loop operator since it will be identified later on with a $(1,q)$ dyon loop defect, labeled by a rank-$r$ antisymmetric representation of a $U(N)$ group (see Section~\ref{subsec:dualisation_loops}).
We define the dyon loop operator, with $q\in\mathbb{Z}$, as
\begin{align}
 \label{eq:higher_dyon_loop_def}
    \Dloop_{r,(1,q)}^{(N)}(\vec{X};m_A)
    =    e^{-q\pi i r b^2}
        \sum_{\substack{\Jcal\subset\{1,\dots, N\} \\ |\Jcal|=r }}\;
    \prod_{\substack{j\in \Jcal \\ k\in\overline{\Jcal}}}\;
    \frac{\sin \left(\pi b\left(Q+2im_A-i(X_j-X_k)\right)\right)}{\sin \left(\pi b\left(-i(X_j-X_k)\right)\right)}
    \prod_{j\in\Jcal}\left(
    e^{-2\pi b q X_j}
    \times
    e^{ib\vec{\partial}_{X_j}}\right)
    \,.
   \end{align}
We also define a set $\widetilde{\Dloop}_{r,(1,q)}^{(N)}$ by replacing $b \to b^{-1}$ in \eqref{eq:higher_dyon_loop_def}.
For dyons we use the same arrow prescription as for vortices to specify which factors each difference operator acts on.
Note that by setting $q=0$ we recover the vortex loop operator as in \eqref{eq:vortex_loop_def}.

Up to a normalization independent of $\vec X$, the operators~\eqref{eq:higher_dyon_loop_def} coincide with the commuting difference operators $\widehat{\mathfrak D}^{(-q)}_r$ of the $N$-particle representation of the elliptic Hall/Ding-Iohara-Miki algebra studied in \cite[eqs.~(48)--(49)]{Mironov:2024sbc}, upon identifying their variables as $x_i=e^{2\pi bX_i}$, $\mathsf{q}=e^{2\pi ib^2}$, $\mathsf{t}=e^{2\pi ib(Q+2im_A)}$, and their labels as $k=r$ and $p=-q$. Their Hamiltonian index $k$ thus corresponds to the rank of our antisymmetric representation, while the integer $p$ encodes the electric charge of the dyon.

Dyon loops admit a conjugation property with respect to the $\Ncal=2$ adjoint chiral field, generalizing the one for vortices \eqref{eq:conjugation-property-adjoint} (see Appendix~\ref{app:conjugation}). This reads
\begin{align}
A_N(\vec{Z};\widehat{m}_A)\DloopR{r,(1,q)}{N}(\vec{Z};\widehat{m}_A) A_N(\vec{Z};m_A) = \DloopR{r,(1,q)}{N}(\vec{Z};m_A)
\,.
\label{eq:conjugation-property-adjoint-dyons}
\end{align}

Following the lines of Section~\ref{subsubsubsec:VortexLoop_as_diff_operators}, one can now act with dyon loop operators on the QFT block $\Bcal_{(1,0)}$ \eqref{eq:B10_def} and ask which coupled 1d/3d system reproduces the result\footnote{This is indeed the way we derived the 1d $\Ncal=2$ index \eqref{eq:dyon_SQM_index_1dN=2}: namely by determining the 1d integrand whose residue computation would match the action of the difference operator on the bifundamental block. In turn, the way we derived the dyon difference operator is discussed in Section~\ref{subsec:crossing_relations}; see \eqref{eq:Tloop_and_CSterm}.}. For example, one can show that
\begin{equation}
    \DloopR{r,(1,q)}{N}(\vec{X};m_A)
    \, \Zcal_{\Bcal_{(1,0)}}^{(N,M)}(\vec{X};\vec{Y};U;m_A)
    =
     \Zcal_{\Bcal_{(1,0)}}^{(N,M)}(\vec{X};\vec{Y};U;m_A) \,\,   \Ical_{\text{1d}}^{(q)}(\vec{X};\vec{Y};m_A;r)
     \,,
     \label{eq:DL_difference_operator_SQM_equivalence}
\end{equation}
establishing an explicit correspondence between the difference operator realization and the microscopic bulk-defect description. This equality is represented in the top-left corner of Figure~\ref{fig:DL_sx}.
With similar considerations, one can also prove the remaining equalities in the figure.
\begin{figure}[!ht]
    \centering
    \includegraphics[width=1.0\textwidth]{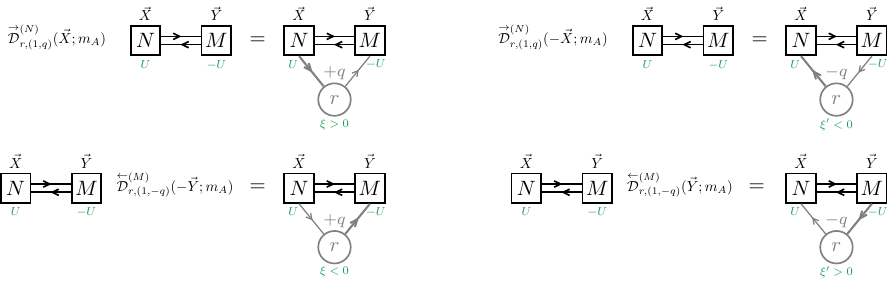}
    \caption{
    Top (bottom): the explicit correspondence between difference operators and 1d/3d coupled systems realizing $U(N)_X$ ($U(M)_Y$) dyon loops. The dyon loops of the left column carry charge $(1,q)$ while the ones on the right are charged $(-1,-q)$ (see \eqref{eq:WL_VL_DL_charges_map}). 
    }
    \label{fig:DL_sx}
\end{figure}

The 1d $\Ncal=2$ defect theory coupling to the bulk\footnote{The 1d/3d coupling procedure is implemented as already discussed in Section~\ref{subsubsec:VortexLoop_as_1d/3d_coupled}.} implementing a $(1,q)$ dyon loop is shown on the r.h.s.~of the top-left equality in Figure~\ref{fig:DL_sx} and is given by the following 1d index
\begin{align}
    \Ical_{\text{1d}}^{(q)}(\vec{X};\vec{Y};m_A;r)
    &=
    e^{-\pi b q r f m_A}\Wcal^{\text{flav}}_{r}
    \left[\frac{\pi b}{\sin \pi b\left(-Q-2im_A\right)}\right]^r
    \nonumber\\[2pt]
    &\quad
    \times
    \frac{1}{r!} \oint\left( \prod_{\alpha=1}^r \frac{\diff{Z_\alpha}}{2\pi}\right)\;
    e^{-2\pi b q \sum_{\alpha=1}^r Z_\alpha}\,
    \Ical_{\text{vec}}(\vec{Z};m_A)\;\Ical_{\text{chir}}(\vec{Z};\vec{X};\vec{Y};m_A)
    \,.
    \label{eq:dyon_SQM_index_1dN=2}
\end{align}
The factor $e^{-2\pi b q \sum_{\alpha=1}^r Z_\alpha}$ is the localized contribution of a 1d CS coupling at integer level $q$ (in our conventions, $e^{-2\pi b q Z}$ corresponds to level $+q$). The level is consistently integer, since the fermions of each 1d $\Ncal=4$ chiral multiplet come in pairs with equal gauge charge, so that the induced half-integer shifts cancel, see \eg~\cite{Hori:2014tda}. 
This coupling reduces the $\Ncal=4$ supersymmetry of the model \eqref{eq:SQM_index_vortex_1dN=4} to $\Ncal=2$.
The additional overall prefactors depend on the squashing parameter $b$, on the CS level $q$ and on the axial mass. They also depend on the residue chamber through the parameter $f$, defined in \eqref{eq:f_parameter_definition}, and fix the normalization so that the index reproduces the difference operators in Figure~\ref{fig:DL_sx}.
Note that setting $q=0$ we recover the $\Ncal=4$ SQM index realizing a vortex \eqref{eq:SQM_index_vortex_1dN=4}.

Similarly to the case of vortices, the 1d $\Ncal=2$ SQM coupling to 3d twisted fields (of R-charge 1) is obtained by sending $m_A\to\widehat{m}_A=\tfrac{iQ}{2}-m_A$ in \eqref{eq:dyon_SQM_index_1dN=2}.

This defect theory describes different dyons in the bulk depending on which poles we choose to evaluate the residues, as well as on the CS level. The computation is analogous to the one illustrated for vortex loops in Section~\ref{subsubsec:VortexLoop_as_1d/3d_coupled}. For example, by taking residues at the antifundamental poles (as in the first equality of Figure~\ref{fig:DL_sx}) we find
\begin{align}
  \Ical_{\text{1d}}^{(q)}(\vec{X};\vec{Y};m_A;r)
  &=
   e^{-q\pi i r b^2}\,
   \Wcal^{\text{flav}}_{r}
  \sum_{\substack{\Jcal\subset\{1,\dots, N\} \\ |\Jcal|=r }}\;\prod_{\substack{j\in \Jcal \\ k\in\overline{\Jcal}}}\; \frac{\sin \pi b\left(Q+2im_A-i(X_j-X_k)\right)}{\sin \pi b\left(-i(X_j-X_k)\right)}
  \nonumber\\
  &\quad
  \times
  \prod_{j\in\Jcal}\left[
  e^{-2\pi b q X_j}
  \prod_{m=1}^M \frac{\sin \pi b\left(-im_A-i(X_j-Y_m)\right)}{\sin \pi b\left(Q+im_A-i(X_j-Y_m)\right)}\right]
  \,.
\end{align}

\section{Duality walls and loops}
\label{subsec:loops_and_dualitywalls}

In this section we discuss how line defects transform under $\SLtwoZ$ transformations. 
As reviewed in Section~\ref{sec:preliminaries}, QFT blocks are realized in Type IIB by $(p,q)$ 5-branes, as in \eqref{eq:pq_5_branes}. Line operators in 3d $\Ncal=4$ theories are similarly realized by $(p,q)$-strings\footnote{A $(p,q)$-string is a string which carries electric D1-charge $p$ under the R-R field $C_2$ and F1-charge $q$ under the NS-NS field $B_2$. \label{footnote:pq_strings}}
\begin{equation}
    \begin{pmatrix} p\\q \end{pmatrix}
    \rightarrow \, p\,(\text{D}1)+q\,(\text{F}1)
\end{equation}
terminating on D3-branes at one end and on $(p,q)$ 5-branes at the other.

In this work, we consider line defects in the rank-$r$ antisymmetric representation of $U(N)$, implemented by $r$ strings of charge $(0,\pm1)$ or $(\pm1,q)$, with integer $q$ in the latter case. Our explicit difference-operator realizations are restricted to unit absolute D1-charge. 
The characters and difference operators discussed in the previous section are then associated to line defects implemented by the bound states:
\begin{subequations}
\begin{align}
    (0,\pm1) \;
    &\longleftrightarrow \;
    \Wloop_r^{(N)}(\pm\vec{X}) 
    \,,\\
    (\pm1,0) \;
    &\longleftrightarrow \;
    \VloopR{r}{N}(\pm\vec{X};\ell)
    \,,\;
    \VloopL{r}{N}(\mp\vec{X};\ell) \,,\\
    (\pm1,q) \;
    &\longleftrightarrow \;
    \DloopR{r,(1,\pm q)}{N}(\pm\vec{X};\ell)
    \,,\;
    \DloopL{r,(1,\mp q)}{N}(\mp\vec{X};\ell) \,,
\end{align}
\label{eq:WL_VL_DL_charges_map}%
\end{subequations}
where $\ell$ can be either $m_A$ or $\widehat{m}_A$. 
The left/right action ambiguity for vortices and dyons originates from the hopping property \eqref{eq:hopping_dyon} (see discussion below). 

Under $\SLtwoZ$ transformations, these charge doublets transform by matrix multiplication, just as the 5-brane charges discussed in Section~\ref{sec:preliminaries}. The local duality moves for QFT blocks implement these transformations in field theory by conjugation with pairs of walls. We now derive analogous field-theoretic duality moves for BPS loop operators.

We first present crossing relations between loop operators and the $\Scal$-, $\Tcal$- and $\Ttcal$-duality walls. Relations that exchange a difference operator with a Wilson loop character are eigenvalue equations for the wall partition functions. We then use these relations to derive $\SLtwoZ$ duality moves for loop operators, analogous to those for QFT blocks. The extension of the dualization algorithm to line defects will use the crossing relations directly.

\subsection{Crossing relations}
\label{subsec:crossing_relations}

\paragraph{Crossing between loops and the $\Scal$-wall.}
The $\Scal$ generator of the $\SLtwoZ$ duality group is related to the $FT[U(N)]$ theory as (see Appendix~\ref{app:dualization_algorithm})
\begin{subequations}
\begin{align}
    \Zcal_{\Scal}^{(N,N)}(\vec{X};\vec{Y};m_A) 
    &= 
    \Zcal_{FT[U(N)]}(-\vec{X};\vec{Y};m_A) 
    = 
    \Zcal_{FT[U(N)]}(\vec{X};-\vec{Y};m_A) 
    \,,\\
    \Zcal_{\Scal^{-1}}^{(N,N)}(\vec{X};\vec{Y};m_A) 
    &= 
    \Zcal_{\Scal}^{(N,N)}(-\vec{X};\vec{Y};m_A) 
    = 
    \Zcal_{\Scal}^{(N,N)}(\vec{X};-\vec{Y};m_A) 
    \label{subeq:relation_S_Sinv}
    \,.
\end{align}%
\label{eq:def_Swall_and_FT}%
\end{subequations}%
The $S^3_b$ partition function of the $T[U(N)]$ theory is a common eigenfunction of the vortex difference operators, with eigenvalues given by the corresponding antisymmetric Wilson loop characters \cite{Bullimore:2014nla,Bullimore:2014awa}. Combining these eigenvalue equations with the adjoint conjugation property \eqref{eq:conjugation-property-adjoint} discussed in the previous section gives the following relations for the $FT[U(N)]$/$\mathcal{S}$-wall  theory:
\begin{subequations}
\begin{align}
    \VloopR{r}{N}(\vec{X};m_A)
    \Zcal_{\Scal^{\pm1}}^{(N,N)}(\vec{X};\vec{Y};m_A)
    &=
    \Wloop_r^{(N)}(\mp\vec{Y})
    \Zcal_{\Scal^{\pm1}}^{(N,N)}(\vec{X};\vec{Y};m_A)
    \,,
    \label{subeq:loops_on_S_Wentry2}\\
    \VloopR{r}{N}(\vec{Y};m_A)
    \Zcal_{\Scal^{\pm1}}^{(N,N)}(\vec{X};\vec{Y};m_A)
    &=
    \Wloop_r^{(N)}(\mp\vec{X})
    \Zcal_{\Scal^{\pm1}}^{(N,N)}(\vec{X};\vec{Y};m_A)
    \,.
    \label{subeq:loops_on_S_Wentry1}
\end{align}
\label{eq:loops_on_S}%
\end{subequations}
These crossing relations allow us to sweep a half-BPS line defect past an $\Scal$-duality wall, trading a vortex for a Wilson loop and vice versa.

Equations~\eqref{eq:loops_on_S} also admit an interpretation
as the bispectral eigenvalue problem of the quantum
trigonometric Ruijsenaars-Schneider system
\cite{Bullimore:2014awa}.
The vortex difference operators
$\VloopR{r}{N}(\vec{X};m_A)$ in \eqref{eq:vortex_loop_def}, with $r=1,\dots,N$,
form a commuting family of Hamiltonians.
Viewed as a function of $\vec{X}$, the wall partition
function is their joint eigenfunction, with eigenvalues
given by the Wilson characters
$\Wloop_r^{(N)}(\mp\vec{Y})$.
The second set of equations exchanges the roles of the
two sets of variables: the same kernel is a joint
eigenfunction of the Hamiltonians acting on $\vec{Y}$,
with eigenvalues $\Wloop_r^{(N)}(\mp\vec{X})$.
Thus, the exchange of Higgs and Coulomb branch parameters
under mirror symmetry realizes the exchange of coordinate
and spectral variables in the bispectral problem \cite{Gaiotto:2013bwa}.
The adjoint flip relating our $FT[U(N)]$ kernel to the
$T[U(N)]$ partition function used in
\cite{Bullimore:2014awa} is accounted for by multiplication
by the adjoint chiral factor and the corresponding
twisting of the difference operators, preserving this
bispectral interpretation.

As shown in Appendix~\ref{app:proof_loops_on_S}, for dyon loops of ``minimal'' charge $(1,\pm 1)$ the following equations hold
\begin{subequations}
\begin{align}
    \DloopR{r,(1,-1)}{N}(\vec{X};m_A)
    \Zcal_{\Scal^{\pm1}}^{(N,N)}(\vec{X};\vec{Y};m_A) 
    &=
    \Zcal_{\Scal^{\pm 1}}^{(N,N)}(\vec{X};\vec{Y};m_A) 
    \DloopL{r,(1,-1)}{N}(\pm\vec{Y};m_A)
    \,,\label{subeq:DS_SD}\\
    \DloopR{r,(1,+1)}{N}(\vec{X};m_A)
    \Zcal_{\Scal^{\pm1}}^{(N,N)}(\vec{X};\vec{Y};m_A) 
    &=
    \Zcal_{\Scal^{\pm1}}^{(N,N)}(\vec{X};\vec{Y};m_A) 
    \DloopL{r,(1,+1)}{N}(\mp\vec{Y};m_A)
    \,,
    \label{subeq:DS_SD_refl}
\end{align}
\label{eq:Dloops_on_S}%
\end{subequations}
which state that dyon loops remain dyons when swept across $\Scal$-walls, but their charge changes. 

\paragraph{The Identity-wall and formal integration by parts.}
The identities involving the Identity-wall are understood distributionally under gluing with the appropriate $\Ncal=4$ vector multiplet measure. Arrows and parentheses specify which factors each difference operator acts on.
Multiplying \eqref{subeq:loops_on_S_Wentry2} on the right by an $\Scal^{-1}$-wall, together with the appropriate $\Ncal=4$ measure and an implicit integration, we get
\begin{align}
    &
    \VloopR{r}{N}(\vec{X};m_A) 
    \Zcal_{\Scal}^{(N,N)}(\vec{X};\vec{Z};m_A)
    \Delta_N(\vec{Z};m_A)
    \Zcal_{\Scal^{-1}}^{(N,N)}(\vec{Z};\vec{Y};m_A) 
    \nonumber\\
    &\quad=
    \Zcal_{\Scal}^{(N,N)}(\vec{X};\vec{Z};m_A)
    \Delta_N(\vec{Z};m_A) 
    \Wloop_{r}^{(N)}(-\vec{Z})
    \Zcal_{\Scal^{-1}}^{(N,N)}(\vec{Z};\vec{Y};m_A) 
    \nonumber\\
    &\quad=
    \Zcal_{\Scal}^{(N,N)}(\vec{X};\vec{Z};m_A)
    \Delta_N(\vec{Z};m_A) 
    \Zcal_{\Scal^{-1}}^{(N,N)}(\vec{Z};\vec{Y};m_A) 
    \VloopL{r}{N}(-\vec{Y};m_A) 
    \,.
\end{align}
By fusing the walls, this can be written as the local relation\footnote{The arrows indicate which factors the difference operators act on when this identity is inserted into a product of QFT blocks. In particular, the operator on the r.h.s.~acts on the factors to its left as indicated by the parentheses.}:
\begin{align}
\VloopR{r}{N}(\vec{X};m_A)
    \Idwall{X}{Y}{N}{N}
    =
    \Idwall{X}{Y}{N}{N} 
    \VloopL{r}{N}(-\vec{Y};{m}_A)
    \,.
    \label{eq:Vloop_Idwall}
\end{align}
This relation generalizes to dyon loop operators as follows:
\begin{align}
\DloopR{r,(1,q)}{N}(\vec{X};m_A)
    \Idwall{X}{Y}{N}{N} 
    =
    \Idwall{X}{Y}{N}{N}
    \DloopL{r,(1,-q)}{N}(-\vec{Y};{m}_A)
    \,.
    \label{eq:Dloop_Idwall}
\end{align}
Equation~\eqref{eq:Dloop_Idwall} implies a formal transpose relation for the dyon difference operator with respect to the bilinear gluing pairing defined by the $\Ncal=4$ vector multiplet measure. 
Let $F(\vec{Z})$ and $G(\vec{Z})$ denote the localized contributions on the two sides of the gluing. Multiplying \eqref{eq:Dloop_Idwall} by $F(\vec{X})\Delta_N(\vec{X};m_A)$ on the left and by $\Delta_N(\vec{Y};m_A) G(\vec{Y})$ on the right, and integrating over both sets of Cartans, one obtains
\begin{align}
    &
    \int \diff{\vec{Z}_{N}} \Delta_N(\vec{Z};m_A)  
    F(\vec{Z}) \DloopR{r,(1,q)}{N}(\vec{Z};m_A)G(\vec{Z})
    \nonumber\\
    =&
    \int \diff{\vec{Z}_{N}}   
    F(\vec{Z})\DloopL{r,(1,-q)}{N}(-\vec{Z};m_A) \Delta_N(\vec{Z};m_A) G(\vec{Z})
    \,. 
    \label{eq:hopping_dyon}
\end{align}

This identity transfers the action of the difference operator from one of the glued contributions to the other, flipping the sign of its Cartan argument and of $q$ in its label as displayed in \eqref{eq:hopping_dyon}; by \eqref{eq:WL_VL_DL_charges_map}, both sides describe the same $(1,q)$ bound state.

\paragraph{Crossing between loops and the $\Tcal$-wall.}

Recall that the $\Tcal$-wall is defined as a background CS level $\pm 1$ multiplied by an Identity-wall (and also a phase, see Appendix~\ref{app:dualization_algorithm}). Therefore, in order to derive crossing relations between BPS loop operators and $\Tcal$-walls, we shall first determine how the difference operators transform when their action is moved past a CS level $\pm 1$ contribution to the $S^3_b$ partition function (see also Appendix~\ref{app:conventions_3dN2PF}). This is also how we derived the form of the dyon difference operator \eqref{eq:higher_dyon_loop_def}:
\begin{align}
    &\VloopR{r}{N}(\vec{X};m_A) \,
    e^{\mp\pi i \sum_{j=1}^{N} X_j^2}
    =
    e^{\mp\pi i \sum_{j=1}^N X_j^2}
    \DloopR{r,(1,\mp1)}{N}(\vec{X};m_A) 
    \,.
    \label{eq:Tloop_and_CSterm}
\end{align}
 
While the crossing relation for Wilson loops is trivial, multiplying \eqref{eq:Tloop_and_CSterm} by an Identity-wall and using \eqref{eq:Dloop_Idwall}, we find
\begin{subequations}
\begin{align}
    \Wloop_r^{(N)}(\vec{X})
    \Zcal_{\Tcal^{\pm1}}^{(N,N)}(\vec{X};\vec{Y};m_A)  
    &=
    \Zcal_{\Tcal^{\pm1}}^{(N,N)}(\vec{X};\vec{Y};m_A)
    \Wloop_r^{(N)}(\vec{Y})
    \,,\label{subeq:WT_TW}
    \\[5pt]
    \VloopR{r}{N}(\vec{X};m_A)
    \Zcal_{\Tcal^{\pm1}}^{(N,N)}(\vec{X};\vec{Y};m_A)  
    &=
    \Zcal_{\Tcal^{\pm1}}^{(N,N)}(\vec{X};\vec{Y};m_A)
    \DloopL{r,(1,\pm1)}{N}(-\vec{Y};m_A) 
    \,,\label{subeq:VortexT_TD}
    \\[5pt]
    \DloopR{r,(1,\pm1)}{N}(\vec{X};m_A) 
    \Zcal_{\Tcal^{\pm1}}^{(N,N)}(\vec{X};\vec{Y};m_A)
    &=
    \Zcal_{\Tcal^{\pm1}}^{(N,N)}(\vec{X};\vec{Y};m_A)  
    \VloopL{r}{N}(-\vec{Y};m_A) 
    \,.\label{subeq:DT_TV}
\end{align}
\label{eq:loops_on_T}
\end{subequations}
In general, one can show that the action of a higher F1-charge dyon on a $\Tcal$-wall reads
\begin{align}
    \DloopR{r,(1,q)}{N}(\vec{X};m_A)
    \Zcal_{\Tcal^{\pm1}}^{(N,N)}(\vec{X};\vec{Y};m_A)
    &=
    \Zcal_{\Tcal^{\pm1}}^{(N,N)}(\vec{X};\vec{Y};m_A)  
    \DloopL{r,(1,-q\pm1)}{N}(-\vec{Y};m_A) 
    \,.\label{eq:DTinv_TinvD_1q}
\end{align}
In particular, we see that sweeping a vortex loop past a $\Tcal$-duality wall produces a dyon difference operator acting on the other Cartan fugacity.

\paragraph{Crossing between loops and the $\Ttcal$-wall.}

Recalling the definition $\Tcal^{T} = \Tcal\Scal^{-1}\Tcal = \Scal^{\pm1}\Tcal^{-1}\Scal^{\mp1}$ (see Appendix~\ref{app:Tt_wall}) and using equations \eqref{eq:loops_on_S}, \eqref{eq:loops_on_T},
we can prove crossing relations between the line defects and the $\Ttcal$-wall\footnote{The combinations $\DloopR{r,(1,\pm1)}{N}(\vec{X};m_A) \Zcal_{(\Ttcal)^{\mp1}}^{(N,N)}(\vec{X};\vec{Y};m_A)$ 
are not included because they would lead to loops with D1-charge $2$, for which we do not have a difference operator realization.}
\begin{subequations}
\begin{align}
    \Wloop_r^{(N)}(\vec{X})
    \Zcal_{(\Ttcal)^{\pm1}}^{(N,N)}(\vec{X};\vec{Y};m_A)
    &=
    \Zcal_{(\Ttcal)^{\pm1}}^{(N,N)}(\vec{X};\vec{Y};m_A)
    \DloopL{r,(1,\pm1)}{N}(\pm\vec{Y};m_A) 
    \,,\label{subeq:WTt_DtW}\\[5pt]
    \VloopR{r}{N}(\vec{X};m_A)
    \Zcal_{(\Ttcal)^{\pm1}}^{(N,N)}(\vec{X};\vec{Y};m_A)
    &=
    \Zcal_{(\Ttcal)^{\pm1}}^{(N,N)}(\vec{X};\vec{Y};m_A)
    \VloopL{r}{N}(-\vec{Y};m_A)
    \,,\label{subeq:VortexTt_TtVortex}\\[5pt]
    \DloopR{r,(1,\pm1)}{N}(\vec{X};m_A) 
    \Zcal_{(\Ttcal)^{\pm1}}^{(N,N)}(\vec{X};\vec{Y};m_A)
    &=
    \Zcal_{(\Ttcal)^{\pm1}}^{(N,N)}(\vec{X};\vec{Y};m_A)
    \Wloop_r^{(N)}(\pm\vec{Y})
    \,.\label{subeq:DTt_TtW}
\end{align}
\label{eq:loops_on_Tt}%
\end{subequations}
Since $\mathcal{Z}^{(N,N)}_{(\mathcal{T}^T)^{\pm1}}(\vec X;\vec Y;m_A)$ is symmetric under $\vec X\leftrightarrow\vec Y$, as are the $\mathcal{T}$- and $\mathcal{S}^{-1}$-walls it is built from, \eqref{subeq:DTt_TtW} 
also holds with the two sets of variables exchanged:
$\overrightarrow{\mathcal{D}}{}^{(N)}_{r,(1,\pm1)}(\vec Y;m_A)\,\mathcal{Z}^{(N,N)}_{(\mathcal{T}^T)^{\pm1}}(\vec X;\vec Y;m_A)=\mathcal{W}^{(N)}_r(\pm\vec X)\,\mathcal{Z}^{(N,N)}_{(\mathcal{T}^T)^{\pm1}}(\vec X;\vec Y;m_A)$.
The $\mathcal{T}^T$-wall is thus a joint eigenfunction of the $(1,\pm1)$ dyon operators in both sets of variables, the dyonic analogue of the bispectral structure of \eqref{eq:loops_on_S}. 
More details about the proof are shown in Appendix~\ref{app:proof_loops_on_Tt}.

\subsection{\texorpdfstring{$\SLtwoZ$ dualization of loop operators}{SL(2,Z) dualization of loop operators}}
\label{subsec:dualisation_loops}

We can now derive $\SLtwoZ$ duality moves for line defects in complete analogy with the ones for QFT blocks in \eqref{eq:basic_moves_schematic}.

\paragraph{Dualization of the Wilson loop.}
The matrices $\Scal$, $\Tcal$ and $\Ttcal$ map the charge vector $(0,1)$ to $(-1,0)$, $(0,1)$ and $(1,1)$, respectively. The brane realization therefore predicts that $\Ttcal$-dualization maps a Wilson loop to a dyon loop (more on this is discussed below).  

Using the crossing relations \eqref{subeq:loops_on_S_Wentry2}, \eqref{subeq:WT_TW} and \eqref{subeq:WTt_DtW}, we can now conjugate an antisymmetric Wilson loop by pairs of duality walls. This gives the $\SLtwoZ$ duality moves of a Wilson loop:
\begin{subequations}
\begin{align}
    &
    \Zcal_{\Scal}^{(N,N)}(\vec{X};\vec{Z};m_A) 
    \Delta_N(\vec{Z};m_A) 
    \Wloop_r^{(N)}(\vec{Z})
    \Zcal_{\Scal^{-1}}^{(N,N)}(\vec{Z};\vec{Y};m_A)
    \nonumber\\
    &\quad=
    \VloopR{r}{N}(-\vec{X};m_A)
    \Idwall{X}{Y}{N}{N}
    \,,
    \label{eq:Sdualisation_Wilson}
    \\[2ex]
    &
    \Zcal_{\Tcal}^{(N,N)}(\vec{X};\vec{Z};m_A) 
    \Delta_N(\vec{Z};m_A) 
    \Wloop_r^{(N)}(\vec{Z})
    \Zcal_{\Tcal^{-1}}^{(N,N)}(\vec{Z};\vec{Y};m_A)
    \nonumber\\
    &\quad=
    \Wloop_r^{(N)}(\vec{X})
    \Idwall{X}{Y}{N}{N}
    \,,
    \label{eq:Tdualisation_Wilson}
    \\[2ex]
    &
    \Zcal_{\Ttcal}^{(N,N)}(\vec{X};\vec{Z};m_A) 
    \Delta_N(\vec{Z};m_A) 
    \Wloop_r^{(N)}(\vec{Z})
    \Zcal_{(\Ttcal)^{-1}}^{(N,N)}(\vec{Z};\vec{Y};m_A)
    \nonumber\\
    &\quad=
    \DloopR{r,(1,1)}{N}(\vec{X};m_A)
    \Idwall{X}{Y}{N}{N}
    \,.
    \label{eq:Ttdualisation_Wilson}
\end{align}
\end{subequations}
These identities represent the field-theoretic counterpart of the $\SLtwoZ$ transformations on the $(0,1)$-string doublet in the Hanany-Witten setup.

\paragraph{Dualization of the vortex loop.}
The charge vector $(1,0)$ is mapped to $(0,1)$, $(1,1)$ and $(1,0)$ by the matrices $\Scal$, $\Tcal$ and $\Ttcal$, respectively.
Using \eqref{subeq:loops_on_S_Wentry1}, \eqref{subeq:VortexT_TD}, \eqref{subeq:VortexTt_TtVortex} and applying \eqref{eq:Dloop_Idwall}, we can analogously obtain the $\SLtwoZ$ duality moves for vortex lines. These read
\begin{subequations}
\begin{align}
    &
    \Zcal_{\Scal}^{(N,N)}(\vec{X};\vec{Z};m_A) 
    \Delta_N(\vec{Z};m_A) 
    \VloopR{r}{N}(\vec{Z};m_A)
    \Zcal_{\Scal^{-1}}^{(N,N)}(\vec{Z};\vec{Y};m_A)
    \nonumber\\
    &\quad=
    \Wloop_r^{(N)}(\vec{Y})
    \Idwall{X}{Y}{N}{N}
    \,,
    \label{eq:Sdualisation_Vortex}
    \\[2ex]
    &
    \Zcal_{\Tcal}^{(N,N)}(\vec{X};\vec{Z};m_A) 
    \Delta_N(\vec{Z};m_A) 
    \VloopR{r}{N}(\vec{Z};m_A)
    \Zcal_{\Tcal^{-1}}^{(N,N)}(\vec{Z};\vec{Y};m_A)
    \nonumber\\
    &\quad=
    \DloopR{r,(1,1)}{N}(\vec{X};m_A)
    \Idwall{X}{Y}{N}{N} 
    \,,
    \label{eq:Tdualisation_Vortex}
    \\[2ex]
    &
    \Zcal_{\Ttcal}^{(N,N)}(\vec{X};\vec{Z};m_A) 
    \Delta_N(\vec{Z};m_A) 
    \VloopR{r}{N}(\vec{Z};m_A)
    \Zcal_{(\Ttcal)^{-1}}^{(N,N)}(\vec{Z};\vec{Y};m_A)
    \nonumber\\
    &\quad=
    \VloopR{r}{N}(\vec{X};m_A)
    \Idwall{X}{Y}{N}{N} 
    \,.
    \label{eq:Ttdualisation_Vortex}
\end{align}
\end{subequations}
This proves at the field theory level that the $\Tcal$-dualization of a vortex line is a dyon loop with charge $(1,1)$, further supporting the argument by which dyon loops are realized by the difference operator in \eqref{eq:higher_dyon_loop_def} and by the defect theory \eqref{eq:dyon_SQM_index_1dN=2}.

\paragraph{Dualization of the dyon loop.}
Lastly, consider dyonic charge vectors. The vector $(1,1)$ is mapped to $(-1,1)$ by $\Scal$, while $(1,-1)$ is mapped to $(1,0)$ and $(0,-1)$ by $\Tcal$ and $\Ttcal$, respectively.

We can find $\SLtwoZ$ duality transformations for dyon loops by employing \eqref{subeq:DS_SD_refl}, \eqref{subeq:DT_TV}, \eqref{subeq:DTt_TtW} together with \eqref{eq:Dloop_Idwall}:
\begin{subequations}
\begin{align}
    &
    \Zcal_{\Scal}^{(N,N)}(\vec{X};\vec{Z};m_A) 
    \Delta_N(\vec{Z};m_A) 
    \DloopR{r,(1,+1)}{N}(\vec{Z};m_A)
    \Zcal_{\Scal^{-1}}^{(N,N)}(\vec{Z};\vec{Y};m_A) 
    \nonumber\\
    &\quad=
    \DloopR{r,(1,-1)}{N}(-\vec{X};m_A)
    \Idwall{X}{Y}{N}{N} 
    \,,
    \label{eq:Sdualisation_D}
    \\[2ex]
    &
    \Zcal_{\Tcal}^{(N,N)}(\vec{X};\vec{Z};m_A)
    \Delta_N(\vec{Z};m_A) 
    \DloopR{r,(1,-1)}{N}(\vec{Z};m_A) 
    \Zcal_{\Tcal^{-1}}^{(N,N)}(\vec{Z};\vec{Y};m_A)  
    \nonumber\\
    &\quad=
    \VloopR{r}{N}(\vec{X};m_A)
    \Idwall{X}{Y}{N}{N} 
    \,,
    \label{eq:Tdualisation_D}
    \\[2ex]
    &
    \Zcal_{\Ttcal}^{(N,N)}(\vec{X};\vec{Z};m_A)  
    \Delta_N(\vec{Z};m_A) 
    \DloopR{r,(1,-1)}{N}(\vec{Z};m_A) 
    \Zcal_{(\Ttcal)^{-1}}^{(N,N)}(\vec{Z};\vec{Y};m_A)  
    \nonumber\\
    &\quad=
    \Wloop_{r}^{(N)}(-\vec{Y})
    \Idwall{X}{Y}{N}{N}
    \,.
    \label{eq:Ttdualisation_D}
\end{align}
\end{subequations}

\paragraph{Interpretation of the difference operator as dyon loop.}
Observe that through \eqref{eq:Ttdualisation_Wilson} we proved that the basic
duality move for a Wilson loop under $\Ttcal$ yields the operator
$\Dloop_{r,(1,1)}^{(N)}$, which leads us to interpret it as a difference
operator realizing the insertion in the bulk of a dyon loop with charges
$(1,1)$. Similarly, equation \eqref{eq:Tdualisation_Vortex} proves that the $\Tcal$-dualization of a vortex line is a dyon
loop with charge $(1,1)$, further supporting this interpretation.
Conjugating a vortex loop by integer powers of $\Tcal$ generates the family
\eqref{eq:higher_dyon_loop_def} with charges $(1,q)$, establishing the
identification for arbitrary integer $q$. This explains the bound
state/difference operator correspondence in \eqref{eq:WL_VL_DL_charges_map}.
The matching of localized insertions established in
\eqref{eq:DL_difference_operator_SQM_equivalence} further identifies the 1d
$\Ncal=2$ CS SQM in \eqref{eq:dyon_SQM_index_1dN=2}, coupled to the 3d bulk,
as a microscopic UV realization of these dyon operators.

The CS level of this realization has a simple interpretation. Since a
$\Bcal_{(1,q')}$ block differs from $\Bcal_{(1,0)}$ only by background CS
terms, see \eqref{eq:B1q_def}, 
the following equality holds:
\begin{align}
    \DloopR{r,(1,q)}{N}(\vec{X};m_A)\,
    \Zcal_{\Bcal_{(1,q')}}^{(N,M)}(\vec{X};\vec{Y};U;m_A)
    &=
    e^{-\pi i q'\sum_{j}X_j^2+\pi i q'\sum_{k}Y_k^2}\,
    \nonumber\\
    &\quad 
    \times
    \DloopR{r,(1,q-q')}{N}(\vec{X};m_A)\,
    \Zcal_{\Bcal_{(1,0)}}^{(N,M)}(\vec{X};\vec{Y};U;m_A)
    \,.
    \label{eq:dyon_on_B1q}
\end{align}
By using \eqref{eq:DL_difference_operator_SQM_equivalence}, we see that the action of a $(1,q)$ dyon on a $\Bcal_{(1,q')}$ block is therefore
realized by the SQM \eqref{eq:dyon_SQM_index_1dN=2} with CS level
$q-q'=-\langle(1,q),(1,q')\rangle$, where
\begin{equation}
\label{eq:pairing}
    \langle(p,q),(p',q')\rangle=p\,q'-q\,p'
\end{equation}
is the pairing between the two charge vectors.
Here the charge of a block $\Bcal_{(-1,q')}$, which carries the same CS terms as $\Bcal_{(1,-q')}$ and differs from it only by the sign of the FI (see \eqref{eq:B1q_def}), is taken to be $(1,-q')$. With this convention, $-\langle\,\cdot\,,\cdot\,\rangle$ gives the CS level for all the realizations in Figure~\ref{fig:DL_sx}, 
with the line charges read from \eqref{eq:WL_VL_DL_charges_map}.
When the two charges are parallel, the pairing vanishes and the CS level is zero, so that the defect is
realized by the 1d $\Ncal=4$ SQM \eqref{eq:SQM_index_vortex_1dN=4}.
An important point is that flavor blocks $\mathcal{B}_{(0,1)}$ do not affect the determination of the CS level of the defect SQM: when a difference operator acts on such a block, its action is transferred via the Identity-walls to the next block with non-zero NS5-charge in the direction in which the operator acts. 

The supersymmetry manifest in the 1d/3d coupled system realization of a given defect thus
depends (via the pairing) on the block with non-zero NS5-charge on which the operator acts, and is not invariant under
duality. For instance, in the web of Section~\ref{subsubsec:linear_web_starting_W} (see Figure~\ref{fig:web_linear_startW}), the same vortex
defect is realized by a 1d $\Ncal=4$ SQM in frame $B$ and by a 1d $\Ncal=2$ CS
SQM in frame $C$.

\subsection{Loop dualization algorithm}
\label{subsec:loop_algorithm}

Now we have all the elements to establish an $\SLtwoZ$ dualization algorithm in the presence of line defects. This extends the dualization algorithm \cite{Comi:2022aqo} for 3d $\Ncal=4$ theories to coupled 1d/3d systems realizing Wilson, vortex and dyon loops. This systematic approach proceeds in steps:
\begin{enumerate}
    \item Chop the quiver into QFT blocks and express the line defects as characters or difference operators.
    \item Dualize each block according to the basic duality moves (see Appendix~\ref{app:dualization_algorithm}).
    \item Use the available crossing relations to sweep the line defects past the duality walls whenever possible.
    \item Glue back the blocks. 
    If asymmetric blocks or asymmetric Identity-walls are present, follow the RG flow triggered by VEVs.
    \item  If applicable, re-express the resulting loop operator as a new 1d/3d coupled system.
\end{enumerate}
For concreteness, we illustrate in Figure~\ref{fig:algorithm_example_loops} the mirror dualization of the quiver in Figure~\ref{fig:algorithm_example} decorated by a Wilson loop for the $U(N)$ node with two flavors. 
In steps 1 and 2, we decompose the quiver into QFT blocks treating the Wilson loop as a character in the gauge fugacities (omitted for simplicity) and dualize each block. Note that at this stage the line ends up enclosed between an $\Scal^{-1}$- and an $\Scal$-wall. This allows us to use the crossing relation \eqref{subeq:loops_on_S_Wentry1} to trade the Wilson loop on one side of the $\Scal$-wall for a vortex loop on the other side. By fusing the duality walls together to produce an Identity-wall, the vortex loop operator will eventually act (from the right) on the left part of the quiver. 
The difference operator acts on the factors indicated by the arrows and carrying the shifted Cartan variables. This also includes classical FI and CS contributions when these depend on the shifted Cartans.
After gluing the blocks back together via integration in step 4, we use the equalities in Figure~\ref{fig:VL_sx} to re-express the vortex action as a 1d/3d coupled system, where we evaluate the 1d index residues at the poles of the fundamental chirals.
\begin{figure}[!ht]
    \centering
    \includegraphics[width=1\textwidth]{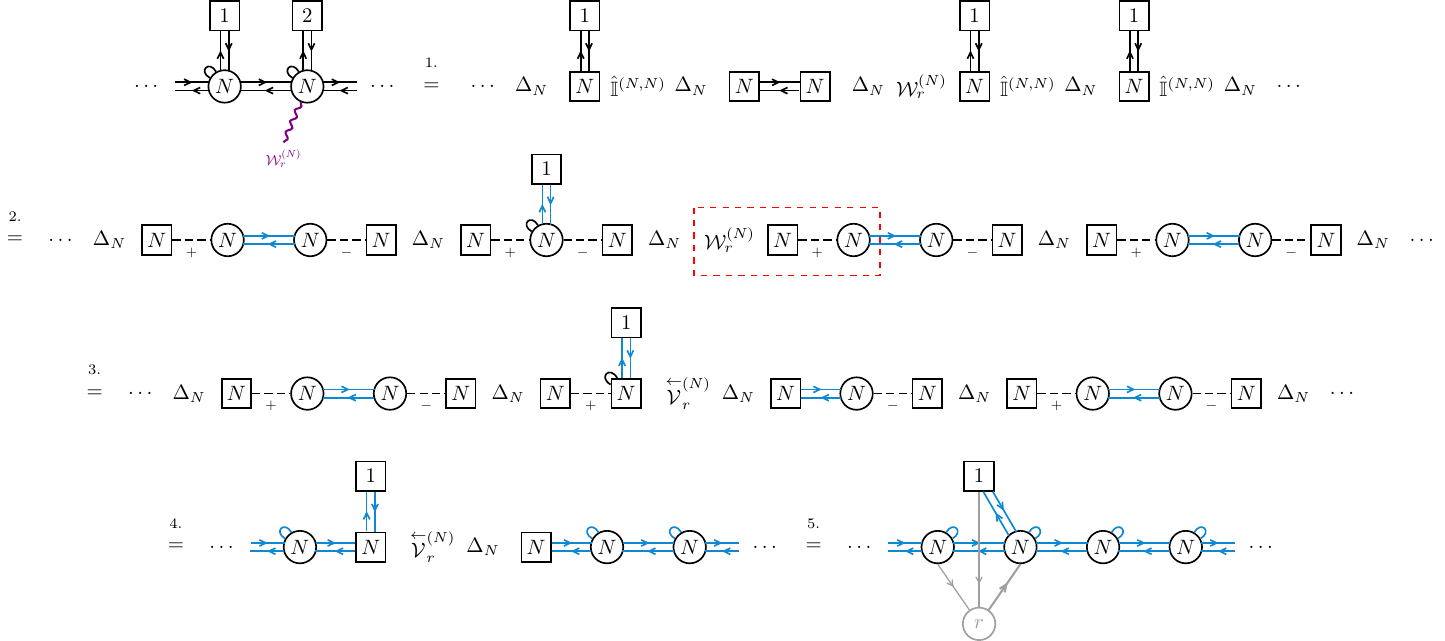}
  \caption{
  Mirror dualization algorithm in the presence of a Wilson loop, marked by a \textcolor{violet}{violet} wavy line attached to the node where it is inserted. After dualizing each block, the line defect becomes adjacent to an $\Scal$-duality wall (as highlighted by a dashed red box), allowing us to use crossing relations which sweep it past the wall turning it into a vortex loop. 
   By carefully performing each step, this procedure allows us to map all the parameters (FIs, flavor fugacities, etc.) across duality.
   }
    \label{fig:algorithm_example_loops}
\end{figure}

This procedure applies to any loop we consider in this paper. If one starts with a 1d/3d quiver realizing a vortex or a dyon, in the first step one simply has to express the defect in terms of the associated difference operator acting on the appropriate block, as dictated by Figures~\ref{fig:VL_sx},~\ref{fig:DL_sx}. The algorithmic construction implements other $\SLtwoZ$ transformations by conjugation with the corresponding duality walls using the crossing relations of Section~\ref{subsec:crossing_relations}.

Finally, let us comment on the case of multiple line insertions. 
For lines inserted at different nodes, the same local dualization procedure applies. When multiple lines are inserted at the same node, one applies the crossing relations sequentially, keeping the order of the operators.

For Wilson loops, composition is governed by the usual tensor-product fusion rules, which at the level of characters read
\begin{equation}
    \Wloop_{\mathcal{R}}^{(N)}(\vec{X})
    \Wloop_{\mathcal{R}'}^{(N)}(\vec{X})
    =
    \sum_{\mathcal{R}''}
    \Ncal_{\mathcal{R}\mathcal{R}'}^{\mathcal{R}''}
    \Wloop_{\mathcal{R}''}^{(N)}(\vec{X})
    \,,
    \label{eq:Wilson_loop_fusion}
\end{equation}
where $\Ncal_{\mathcal{R}\mathcal{R}'}^{\mathcal{R}''}$ is the Littlewood-Richardson coefficient expressing the multiplicity of $\mathcal{R}''$ in $\mathcal{R}\otimes\mathcal{R}'$. The antisymmetric characters generate the symmetric polynomial representation ring of $U(N)$; including their conjugates generates the full ring of symmetric Laurent polynomials. Appropriate linear combinations of products of antisymmetric Wilson loops and their conjugates give Wilson loops in arbitrary irreducible representations.

The crossing relations transport these compositions through the duality walls. For instance, applying \eqref{subeq:loops_on_S_Wentry2} twice yields 
\begin{align}
    &\VloopR{r}{N}(\pm\vec{X};m_A)
    \left(
    \VloopR{s}{N}(\pm\vec{X};m_A)
    \Zcal_{\Scal}^{(N,N)}(\vec{X};\vec{Y};m_A)
    \right)
    \nonumber\\
    &\qquad=
    \Wloop_s^{(N)}(\mp\vec{Y})
    \Wloop_r^{(N)}(\mp\vec{Y})
    \Zcal_{\Scal}^{(N,N)}(\vec{X};\vec{Y};m_A)
    \,,
    \label{eq:multiple_line_Sdualization}
\end{align}
which extends to arbitrarily long sequences of Wilson and vortex loop insertions, represented by ordered operator compositions. The outer difference operator also acts on the coefficients produced by the inner action. Multiple-line crossing relations follow by iteration whenever the required single-line crossing relations are available.

Applying this procedure to the Wilson character identities above expresses the mirror duals of Wilson loops in arbitrary representations as linear combinations of compositions of the antisymmetric difference operators \eqref{eq:vortex_loop_def} 
and their conjugates, which we take as the definition of the corresponding vortex operators. By construction, they obey the same fusion rules as the Wilson loops. For non-antisymmetric  representations, they differ from the difference operators labeled by the same representation in \cite{Bullimore:2014nla} by an invertible linear recombination with lower representations.

The same argument also recovers the commutativity of the vortex operators. Since Wilson characters commute, the r.h.s.~of \eqref{eq:multiple_line_Sdualization} is invariant under exchanging $r$ and $s$. Gluing the difference of the two expressions to an inverse $\Scal$-wall, with the $\Ncal=4$ vector multiplet measure, and fusing the walls to an Identity-wall gives
\begin{equation}
    \left[
    \VloopR{r}{N}(\vec{X};m_A),
    \VloopR{s}{N}(\vec{X};m_A)
    \right]
    =0
    \,.
    \label{eq:vortex_family_commutativity}
\end{equation}
This reproduces the known commutativity of the trigonometric Ruijsenaars-Schneider Hamiltonians \cite{Bullimore:2014nla}. Here and below, the commutators refer to operators acting to the right on the same function of the Cartan variables, with $b$ and $m_A$ fixed.

Commutativity extends to dyons carrying the same charge vector $(1,q)$. Indeed, setting $G_q(\vec{X})=e^{-\pi i q\sum_{j=1}^N X_j^2}$, the definition \eqref{eq:higher_dyon_loop_def} implies, for any function $F(\vec{X})$,
\begin{equation}
    \DloopR{r,(1,q)}{N}(\vec{X};m_A)F(\vec{X})
    =
    G_q(\vec{X})\,
    \VloopR{r}{N}(\vec{X};m_A)
    \left(
    G_q(\vec{X})^{-1}F(\vec{X})
    \right)
    \,.
    \label{eq:dyon_family_CS_conjugation}
\end{equation}
For fixed $q$, the same conjugation therefore relates the entire dyon family to the commuting vortex family, so that
\begin{equation}
    \left[
    \DloopR{r,(1,q)}{N}(\vec{X};m_A),
    \DloopR{s,(1,q)}{N}(\vec{X};m_A)
    \right]
    =0
    \,.
    \label{eq:dyon_family_commutativity}
\end{equation}
Thus, varying the antisymmetric representation at fixed charge vector gives a commuting family of difference operators. Wilson and vortex operators, as well as dyons with different values of $q$, generally do not commute, so their mixed compositions require keeping the operator ordering.

For example, mirror duality maps the two $U(N)$ Wilson loop insertions in the quiver above to a composition of two vortex difference operators, as shown in Figure~\ref{fig:algorithm_example_multiple_loops}. Here the resulting defect is described by this operator composition; constructing its SQM realization requires going beyond the single-operator construction reviewed in Section~\ref{subsec:VortexLoop}.
This framework thus provides a systematic way to analyze how products of line insertions map under mirror symmetry (or more general $\SLtwoZ$ dualities). 
We defer the investigation of this aspect to future work.

\begin{figure}[!ht]
    \centering
    \includegraphics[width=1\textwidth]{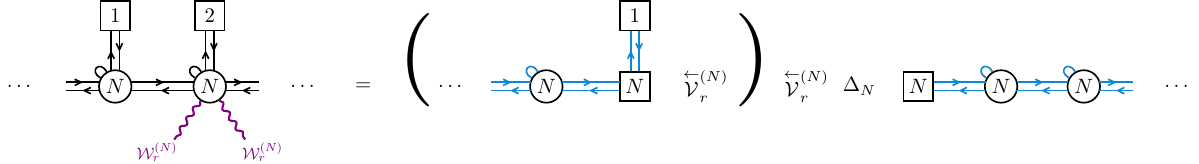}
  \caption{
  The mirror dualization with two Wilson loops results in a composition of two vortex difference operators acting on the left part of the dual bulk quiver. 
   }
    \label{fig:algorithm_example_multiple_loops}
\end{figure}

\subsubsection{Useful identities for vortex and dyon loops }
\label{subsec:hopping_duality}

The difference-operator realization of vortex and dyon loops provides local identities that we can use to manipulate loop insertions during dualization.

The simplest non-trivial property we will employ in the following states that we are allowed to sweep a vortex loop across a \emph{symmetric} bifundamental block, letting it act on either set of Cartan variables \cite{Bullimore:2014awa}:
\begin{align}
    \VloopR{r}{N}(\vec{X};m_A) \, \Zcal_{\Bcal_{(\pm 1,0)}}^{(N,N)}(\vec{X};\vec{Y};U;m_A) 
    =
    \Zcal_{\Bcal_{(\pm 1,0)}}^{(N,N)}(\vec{X};\vec{Y};U;m_A) \VloopL{r}{N}(-\vec{Y};m_A) 
    \,.
    \label{eq:VL_past_bifund_block}
\end{align}

We now show that in the general case of dyons, the defect admits two fully equivalent UV descriptions, related by the so-called \emph{hopping duality} \cite{Gadde:2013dda}.
Consider a $(1,q)$ dyon loop in the rank-$r$ antisymmetric representation of a gauge group $U(N)$ inside a generic quiver. As discussed in Section~\ref{subsec:dyon_loops}, this can be described as a mixed 1d/3d quiver as on the l.h.s.~of Figure~\ref{fig:hopping_step1}.
\begin{figure}[!ht]
    \centering
    \includegraphics[width=1\textwidth]{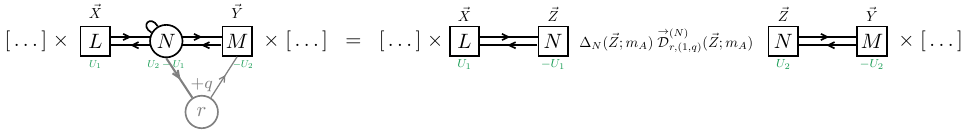}
    \caption{On the left, a $U(N)$ dyon loop $(1,q)$ is realized as a coupled 1d/3d system on a generic 3d $\Ncal=4$ quiver. The dots represent additional fields that may be present if $U(L)_X$ and $U(M)_Y$ are gauge nodes.
    On the right, the quiver is decomposed into QFT blocks. The dyon loop acts as a difference operator on the rightmost bifundamental block. The integration over the repeated Cartan $\vec{Z}$ is understood.}
    \label{fig:hopping_step1}
\end{figure}\\
The SQM index is evaluated by taking residues in the $U(r)$ gauge variables at poles supplied by the antifundamental chirals coupled to the bulk $U(N)$ node. 
We can now decompose the quiver into basic QFT blocks and write the dyon loop as a difference operator acting on the rightmost bifundamental block.
Here brackets denote unnormalized defect partition functions; normalized expectation values are obtained by dividing by the bulk partition function.
The expectation value of the defect thus reads
\begin{align}
    &\langle \Dloop_{r,(1,q)}^{(N)}\rangle \label{eq:hopping_step1}\\
    &=
    \left[\,\dots\right] 
    \Zcal_{\Bcal_{(1,0)}}^{(L,N)}(\vec{X};\vec{Z};U_1;m_A)
    \Delta_N(\vec{Z};m_A)
    \DloopR{r,(1,q)}{N}(\vec{Z};m_A) 
    \Zcal_{\Bcal_{(1,0)}}^{(N,M)}(\vec{Z};\vec{Y};U_2;m_A)\left[\,\dots\right] \nonumber
    \\
    &=
    \left[\,\dots\right] 
    \Zcal_{\Bcal_{(1,0)}}^{(L,N)}(\vec{X};\vec{Z};U_1;m_A) 
    \DloopL{r,(1,-q)}{N}(-\vec{Z};m_A)
    \Delta_N(\vec{Z};m_A)
    \Zcal_{\Bcal_{(1,0)}}^{(N,M)}(\vec{Z};\vec{Y};U_2;m_A)\left[\,\dots\right]
    \nonumber
    \,,
\end{align}
where the dots $\left[\,\dots\right]$ represent spectator contributions independent of $\vec{Z}$ in this local configuration. The difference operator must also act on any additional factors that depend on 
$\vec{Z}$. In the second step we used the formal transpose relation \eqref{eq:hopping_dyon}
(see Figure~\ref{fig:hopping_step2} for a diagrammatic representation).
\begin{figure}[!ht]
    \centering
    \includegraphics[width=0.78\textwidth]{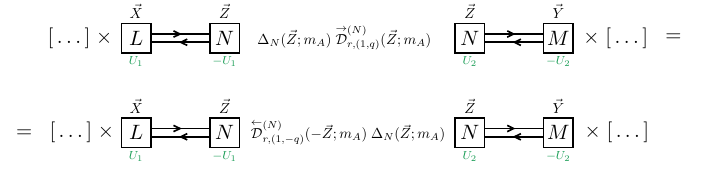}
    \caption{The formal transpose relation \eqref{eq:hopping_dyon} of the dyon loop operator.}
    \label{fig:hopping_step2}
\end{figure}  
   
The action of the dyon operator on the leftmost block
is realized by a different SQM coupled to the 3d bulk theory. 
In particular, the defect index is now evaluated by taking residues in the $U(r)$ gauge variables at poles supplied by the fundamental chirals coupled to the same bulk $U(N)$ node. 
Therefore, by means of equation \eqref{eq:hopping_dyon}, 
we have just shown that the same dyon loop admits two equivalent microscopic descriptions in terms of two 1d $\Ncal=2$ (for $q=0$, $\Ncal=4$) quantum mechanical systems coupled to the bulk.

Such an equivalence goes under the name of hopping duality \cite{Gadde:2013dda} and is depicted in Figure~\ref{fig:hopping_step3}.
This explains why we also refer to equation \eqref{eq:hopping_dyon} as hopping duality, with a slight abuse of terminology.
For vortex loops ($q=0$), the corresponding pair of SQM realizations and their hopping relation were identified from the brane construction in \cite{Assel:2015oxa}. 

The two coupled descriptions use opposite signs of the SQM FI parameter, selecting residues associated with the same $U(N)$ bulk node. They provide two distinct UV realizations of the defect, whose localized partition functions coincide by \eqref{eq:hopping_step1}.

\begin{figure}[!ht]
    \centering
    \includegraphics[width=1\textwidth]{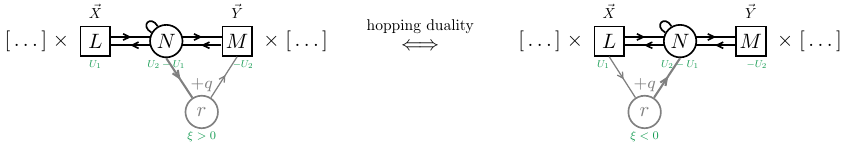}
    \caption{Hopping duality for a coupled 1d/3d bulk-defect system describing a $U(N)$ dyon $(1,q)$.}
    \label{fig:hopping_step3}
   \end{figure}
As a last remark, note that hopping duality together with \eqref{eq:VL_past_bifund_block} enables us to move a vortex operator past a plateau of symmetric bifundamental blocks, which is a fact we will employ in the next section.

\section{\texorpdfstring{\boldmath Loops in SQCD under $\Scal$-duality}{Loops in SQCD under S-duality}}
\label{sec:loops_in_SQCD}

Having developed an extension of the dualization algorithm for line defects, we now put it to work in the simplest non-trivial example: 3d $\Ncal=4$ SQCD with gauge group $U(N)$ and $F\geq 2N$ fundamental hypermultiplets, decorated by half-BPS loop operators\footnote{In this section we restrict to Wilson and vortex loops, which are exchanged by $\Scal$-duality, and postpone the analysis of dyon loops to the $\SLtwoZ$ duality webs of Section~\ref{sec:SL2Z_webs}.} and dualized under mirror symmetry, \ie under the $\Scal$ generator of $\SLtwoZ$. This provides a purely field-theoretic proof that Wilson and vortex loops are exchanged between the mirror duals. This map was already found by brane arguments and supported by checks on the round $S^3$ partition function \cite{Assel:2015oxa}.

We first show in Section~\ref{subsec:VL_in_SQCD} that the $\Scal$-dual of a gauge vortex loop is a Wilson loop which, depending on the coupling of the vortex defect to the bulk, may be dressed by flavor Wilson loops. Conversely, in Section~\ref{subsec:WL_in_SQCD} we show that a gauge Wilson loop is mapped to a vortex loop under mirror symmetry, which admits several equivalent descriptions.   
Finally, in Section~\ref{subsec:SQCD_flavor} we consider flavor defects, whose duals depend on the choice of flavor subgroup.
Our findings are supported by matching the expectation values of the loops via exact manipulations of the $S^3_b$ partition function and difference operators. As assumed throughout this work, angular brackets denote unnormalized defect partition functions.

\subsection{Gauge vortex loop}
\label{subsec:VL_in_SQCD}

Consider $U(N)$ SQCD with $F=F_1+F_2$ fundamental hypermultiplets with $F\geq2N$ so that the theory is good in the sense of \cite{Gaiotto:2008ak}.
We associate flavor fugacities $\vec{X}^{(1)}=(X^{(1)}_1,\dots,X^{(1)}_{F_1})$ and $\vec{X}^{(2)}=(X^{(2)}_1,\dots,X^{(2)}_{F_2})$ to the first $F_1$ and to the last $F_2$ hypermultiplets respectively, and we collect them into $\vec{X}=(\vec{X}^{(1)},\vec{X}^{(2)})$ with components $X_a$, $a=1,\dots,F$.\footnote{
Whenever the local expressions below involve the boundary fugacities $X_{F_1}^{(1)}$ and $X_1^{(2)}$, we assume $F_1,F_2>0$, so that both flavor sets are non-empty. The endpoint splittings $F_1=0$ and $F_2=0$ are instead described by the corresponding endpoint blocks.
}
We parametrize the FI parameter of $U(N)$ as $Y_1-Y_2$.

Inserting a $U(N)$ vortex loop requires choosing not only a representation, but also a splitting (even trivial) of the hypermultiplets to which the defect SQM theory couples\footnote{In the brane setup engineering the SQCD, this corresponds to placing the set of D1-branes between a certain number of D5-branes on the left and on the right. }. Changing the splitting corresponds to changing the vortex loop considered. Here we consider a rank-$r$ antisymmetric $U(N)$ gauge vortex whose defect theory couples to the $U(N)$ and a $U(F_2)$ subgroup of the flavor symmetry as in Figure~\ref{fig:SQCD_VL}. 
Recall that hopping duality allows us to describe this vortex equivalently by a dual 1d/3d system where the defect SQM couples instead to the set of $F_1$ flavors (see Figure~\ref{fig:hopping_step3}).

The expectation value on $S^3_b$ of the vortex loop in SQCD reads\footnote{
The convergence of the bulk partition function does not necessarily guarantee the convergence of the matrix integral in the presence of loop operator insertions. Wilson loops modify the asymptotic behavior of the integrand, while vortex loops, whether implemented by difference operators or coupled one-dimensional theories, can introduce additional contributions affecting convergence. Accordingly, identities involving loop insertions (such as \eqref{eq:SQCD_VL_result}, see below) are understood meromorphically, as explained also in \cite{Assel:2015oxa}. 
}
\begin{align}
    & 
    \left\langle
    \Vloop_r^{(N)}
    \right\rangle_{\text{SQCD}}
    =
    \Zcal_{\text{SQCD}}(\vec{X};\vec{Y};m_A)\Big|_{\Vloop_r^{(N)}}
    \nonumber\\[5pt]
    &\qquad
    =
    \text{BF}
    \times
    \int
    \diff{\vec{Z}_N}\Delta_{N}(\vec{Z};m_A) 
    \,
    e^{2\pi i (Y_1-Y_2)\sum_{j=1}^N Z_j}
    \,
    \Ical_{\text{1d}}(\vec{Z};\vec{X}^{(2)};m_A;r)
    \nonumber\\
    &\qquad\qquad\times
    \prod_{j=1}^{N}\left[
    \prod_{k=1}^{F_1}\sbfunc{\tfrac{iQ}{2}-m_A\pm(Z_j-X_k^{(1)})}
    \prod_{k=1}^{F_2}\sbfunc{\tfrac{iQ}{2}-m_A\pm(Z_j-X_k^{(2)})}
    \right]
    \,.
    \label{eq:SQCD_VL_def}
\end{align}
Here the SQM index is evaluated at the poles provided by the antifundamental chirals, so that $f=1$ and $w=-Y_2$ in the background Wilson loop factor \eqref{eq:bkg_WL_factor} included in the index \eqref{eq:SQM_index_vortex_1dN=4}.
We also conventionally introduced BF couplings\footnote{If one does not introduce these BF couplings from the beginning on the electric side of the duality, they are generated along the computation anyway, and one eventually finds an extra BF factor on the mirror side.}
\begin{equation}
    \text{BF} 
    =
    e^{2\pi i Y_2 \sum_{a=1}^{F} X_a}
    \,.
    \label{eq:BF_SQCD}
\end{equation}

\afterpage{
\begin{landscape}
\begin{figure}
    \centering
    \includegraphics[width=1.6\textwidth]{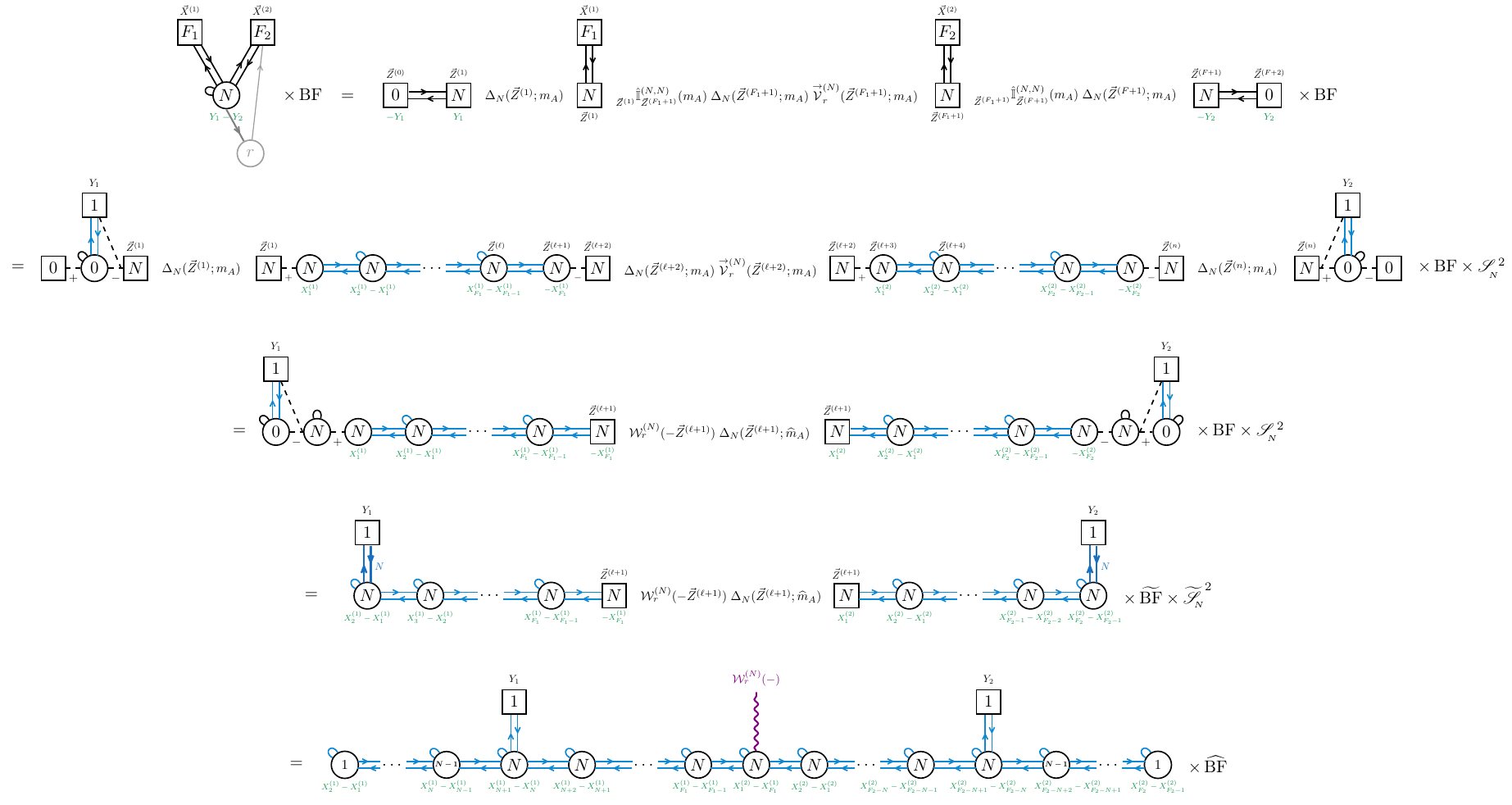}
    \caption{The $\Scal$-dualization of SQCD with a gauge vortex loop in the case $F_1,F_2\geq N$. The BF couplings are given in \eqref{eq:BF_SQCD} and \eqref{eq:BFhat_SQCD}.
    In the bottom line, the parenthesis next to the (violet) Wilson loop contains the sign of its gauge Cartan.
    }
    \label{fig:SQCD_VL}
\end{figure}
\end{landscape}
}

We now apply our algorithmic framework to show that \eqref{eq:SQCD_VL_def} matches the expectation value of a Wilson loop in the mirror dual theory. 
Step 1 consists in decomposing the SQCD into QFT blocks expressing the defect as difference operator (see the first line of Figure~\ref{fig:SQCD_VL}), which amounts to rewriting \eqref{eq:SQCD_VL_def} as\footnote{
The action of the vortex on the flavor blocks is the same as on the bifundamental we considered in \eqref{eq:vortex_on_B10}. In fact, since the operator in \eqref{eq:SQCD_VL_step0} only shifts $\vec{Z}^{(F_1+1)}$, it commutes with the integrations over the Cartans on its right. By performing them, the Identity-walls of the $\Bcal_{(0,+1)}$ blocks identify all their fugacities with $\vec{Z}^{(F_1+1)}$ and the operator eventually acts truly on $F_2$ hypermultiplets (not just one) and on the FI coupling of the rightmost bifundamental asymmetric block. This correctly reproduces the 1d index computation.
\label{footnote:vortex_on_flavor_blocks}
}
\begin{align}
    \left\langle
    \Vloop_r^{(N)}
    \right\rangle_{\text{SQCD}}
    &= 
    \text{BF}
    \times
    \Zcal_{\Bcal_{(-1,0)}}^{(0,N)}(\vec{Z}^{(0)};\vec{Z}^{(1)};Y_1;m_A)
    \Delta_{N}(\vec{Z}^{(1)};m_A)
    \nonumber\\
    &\quad\times
    \prod_{j=1}^{F_1}
    \Zcal_{\Bcal_{(0,+1)}}^{(N,N)}(\vec{Z}^{(j)};\vec{Z}^{(j+1)};X_j^{(1)};m_A)
    \Delta_{N}(\vec{Z}^{(j+1)};m_A)
    \,
    \VloopR{r}{N}(\vec{Z}^{(F_1+1)};m_A)
    \nonumber\\
    &\quad\times
    \prod_{j=1}^{F_2}
    \Zcal_{\Bcal_{(0,+1)}}^{(N,N)}(\vec{Z}^{(F_1+j)};\vec{Z}^{(F_1+1+j)};X_j^{(2)};m_A)
    \Delta_{N}(\vec{Z}^{(F_1+1+j)};m_A)
    \nonumber\\
    &\quad\times
    \Zcal_{\Bcal_{(-1,0)}}^{(N,0)}(\vec{Z}^{(F_1+F_2+1)};\vec{Z}^{(F_1+F_2+2)};Y_2;m_A)
    \,,
    \label{eq:SQCD_VL_step0}
\end{align}
where the integration over repeated fugacities is understood as usual, and $\vec{Z}^{(0)}$, $\vec{Z}^{(F_1+F_2+2)}$ are fictitious zero-dimensional Cartan vectors.
As a comment, note that hopping duality allows us to rewrite \eqref{eq:SQCD_VL_step0} by means of the operator $\VloopL{r}{N}(-\vec{Z}^{(F_1+1)};m_A)$ acting on the $F_1$ flavors on its left, realizing an equivalent UV description of the defect with an SQM whose antifundamentals couple to $U(F_1)$.

We now perform the $\Scal$-dualization: we replace each $\Bcal_{(-1,0)}$ and $\Bcal_{(0,+1)}$ block according to \eqref{eq:Sdualisation_B10_SB01} and \eqref{eq:Sdualisation_B01_SB10} respectively, which leads to the second line of Figure~\ref{fig:SQCD_VL}.
In this step we relabel all the gauge Cartans for convenience.
The two asymmetric bifundamental blocks at the ends of the quiver are mapped to asymmetric flavor blocks $\Bcal_{(0,+1)}$, which by definition \eqref{eq:B01_def} contain an asymmetric Identity-wall. Each of them comes with the set of singlets
\begin{equation}
    \sing{N}=\prod_{j=1}^N\sbfunc{\tfrac{iQ}{2}-j(iQ-2m_A)}
    \,,
    \label{eq:def_singlets}
\end{equation}
so that the total singlet contribution at this step is $\sing{N}^2$.
The dualized partition function close to the vortex loop reads 
\begin{align}
    [\,\dots]
    &\times
    \Zcal_{\Bcal_{(+1,0)}}^{(N,N)}(\vec{Z}^{(\ell)};\vec{Z}^{(\ell+1)};X_{F_1}^{(1)};\widehat{m}_A)
    \Delta_{N}(\vec{Z}^{(\ell+1)})
    \nonumber\\
    &\times
    \Zcal_{\Scal^{-1}}^{(N,N)}(\vec{Z}^{(\ell+1)};\vec{Z}^{(\ell+2)};m_A) 
    \Delta_{N}(\vec{Z}^{(\ell+2)};m_A)
    \VloopR{r}{N}(\vec{Z}^{(\ell+2)};m_A)
    \label{eq:SQCD_VL_step1}
    \\[3pt]
    &\times
    \Zcal_{\Scal}^{(N,N)}(\vec{Z}^{(\ell+2)};\vec{Z}^{(\ell+3)};m_A) 
    \Delta_{N}(\vec{Z}^{(\ell+3)})
    \Zcal_{\Bcal_{(+1,0)}}^{(N,N)}(\vec{Z}^{(\ell+3)};\vec{Z}^{(\ell+4)};X_{1}^{(2)};\widehat{m}_A)
    \times
    [\,\dots]
    \nonumber\,.
\end{align}

Using the crossing relation \eqref{subeq:loops_on_S_Wentry2}, we move the vortex loop past the $\Scal$-wall on the right, which turns it into a Wilson loop in the conjugate representation
\begin{align}
    [\,\dots]
    &\times
    \Zcal_{\Bcal_{(+1,0)}}^{(N,N)}(\vec{Z}^{(\ell)};\vec{Z}^{(\ell+1)};X_{F_1}^{(1)};\widehat{m}_A)
    \Delta_{N}(\vec{Z}^{(\ell+1)})
    \nonumber\\
    &\times
    \Zcal_{\Scal^{-1}}^{(N,N)}(\vec{Z}^{(\ell+1)};\vec{Z}^{(\ell+2)};m_A) 
    \Delta_{N}(\vec{Z}^{(\ell+2)};m_A)
    \Zcal_{\Scal}^{(N,N)}(\vec{Z}^{(\ell+2)};\vec{Z}^{(\ell+3)};m_A) 
    \label{eq:SQCD_VL_centered_step3_p2}
    \\[3pt]
    &\times
    \Wloop_{r}^{(N)}(-\vec{Z}^{(\ell+3)})
    \Delta_{N}(\vec{Z}^{(\ell+3)})
    \Zcal_{\Bcal_{(+1,0)}}^{(N,N)}(\vec{Z}^{(\ell+3)};\vec{Z}^{(\ell+4)};X_{1}^{(2)};\widehat{m}_A)
    \times
    [\,\dots]
    \nonumber\,.
\end{align}
Upon fusing the adjacent $\Scal^{-1}$- and $\Scal$-wall and integrating over $\vec{Z}^{(\ell+3)}$, \eqref{eq:SQCD_VL_centered_step3_p2} becomes
\begin{align}
    [\,\dots]
    &\times
    \Zcal_{\Bcal_{(+1,0)}}^{(N,N)}(\vec{Z}^{(\ell)};\vec{Z}^{(\ell+1)};X_{F_1}^{(1)};\widehat{m}_A)
    \Wloop_{r}^{(N)}(-\vec{Z}^{(\ell+1)})
    \Delta_N(\vec{Z}^{(\ell+1)};\widehat{m}_A)
    \nonumber\\
    &\times
    \Zcal_{\Bcal_{(+1,0)}}^{(N,N)}(\vec{Z}^{(\ell+1)};\vec{Z}^{(\ell+4)};X_{1}^{(2)};\widehat{m}_A)
    \times
    [\,\dots]
    \,,
    \label{eq:SQCD_VL_step2}
\end{align}
namely a Wilson loop in the conjugate representation $\overline{\Lambda^r}$ of the $F_1$-th gauge node (counting from the left) of the dual quiver, consistently with $(1,0)=\Scal\,(0,-1)$ and \eqref{eq:WL_VL_DL_charges_map}.
The resulting configuration is shown in the third line of Figure~\ref{fig:SQCD_VL} where, at each end of the quiver, the $\Scal^{-1}$-wall of the asymmetric flavor block and the $\Scal$-wall of the adjacent bifundamental have been fused into an asymmetric Identity-wall.

\paragraph{Sequential Higgsing.}

It remains to deal with the asymmetric Identity-walls defined in \eqref{eq:def_asymm_Id_wall} at the two ends, which is what brings the dual theory to the end of the RG flow.
This can be done by implementing the delta functions of the asymmetric Identity-walls and following the sequential Higgsing triggered by relevant VEVs \cite{Hwang:2021ulb,Comi:2022aqo}. The delta functions in these Identity-walls freeze the Cartans $\vec{V}$ of the outermost $U(N)$ gauge node to 
\begin{equation}
    \vec{V}=\vec{P}_N(Y_1)
    \,,
    \quad
    \text{with}\quad
    \vec{P}_n(Y)
    \equiv
    \Big\{\tfrac{n+1-2k}{2}(iQ-2m_A)+Y\Big\}_{k=1,\dots,n}
    \,,
    \label{eq:geometric_specialisation}
\end{equation}
so that the $U(N)$ node is fully Higgsed and replaced by a tower of $N$ fundamental hypermultiplets of the adjacent gauge node, all carrying flavor fugacity $Y_1$ but different R-charges according to \eqref{eq:geometric_specialisation}. The same happens at the right end of the quiver with the replacement $Y_1 \to Y_2$. In this step (see the fourth line of Figure~\ref{fig:SQCD_VL}, where each tower is depicted with bold arrows labeled by their multiplicity $N$) new singlets and extra BF couplings are generated: we denote their combined contribution with $\sing{N}^2$ and $\text{BF}$ by $\widetilde{\sing{N}}^2$ and $\widetilde{\text{BF}}$.  

One can build a neutral meson out of the two chirals of R-charge $2-N$ in one of the two towers connected by $N-2$ pairs of bifundamental chirals along the chain of gauge nodes. 
This meson thus acquires a VEV and triggers a sequential Higgsing towards the interior of the gauge node chain\footnote{For good theories in the sense of \cite{Gaiotto:2008ak}, the two VEVs propagating from the two ends of the quiver towards its center never meet. This happens instead for bad theories \cite{Giacomelli:2023zkk,Giacomelli:2024laq}.}.
At the level of the partition function, this VEV arises from the poles of the chirals composing the meson pinching the integration contour.
Denoting by $\vec{Z}^{(j)}$ the Cartans of the $j$-th gauge node from the left end, the pinching occurs, up to Weyl permutations, at
\begin{equation}
\begin{cases}
    Z^{(1)}_1 =  \left(1-\tfrac{N}{2}\right)(iQ-2m_A)+Y_1\\
    Z^{(2)}_1 =  \left(1-\tfrac{N-1}{2}\right)(iQ-2m_A) + Y_1\\
    \,\,\vdots\\
    Z^{(N-2)}_1 = \left(1-\tfrac{3}{2}\right)(iQ-2m_A) + Y_1\\
    Z^{(N-1)}_1= Y_1
\end{cases}
\qquad
\begin{cases}
    Z^{(1)}_2 =  \left(\tfrac{N}{2}-1\right)(iQ-2m_A) + Y_1\\
    Z^{(2)}_2 =  \left(\tfrac{N-1}{2}-1\right)(iQ-2m_A) + Y_1\\
    \,\,\vdots\\
    Z^{(N-2)}_2 = \left(\tfrac{3}{2}-1\right)(iQ-2m_A)+ Y_1
\end{cases}
\label{eq:freezing_SQCD_first}
\end{equation}
with analogous conditions imposed at the right end.
The partition function of the Higgsed theory is obtained by evaluating the residues at these points. In the process, new singlets, new BF couplings and new towers of chirals on the adjacent nodes are generated \cite{Comi:2022aqo}. Since the new towers give rise again to a neutral meson, a new VEV is turned on triggering a further Higgsing, and so on.
In general, the $j$-th gauge node from the left end ($j=1,\dots,N-1$) has $N-j$ frozen fugacities
\begin{equation}
    \vec{Z}^{(j)}
    =
    \big(\vec{\widetilde{Z}}{}^{(j)},\vec{P}_{N-j}(Y_1)\big)
    \,,
    \label{eq:freezing_cond_jth_node}
\end{equation}
where $\vec{\widetilde{Z}}{}^{(j)}$ collects the $j$ Cartans that are still integrated over, and analogously the $j$-th gauge node from the right end has $N-j$ Cartans frozen to $\vec{P}_{N-j}(Y_2)$.
In total, $\left\lfloor \frac{N}{2} \right\rfloor$ such VEVs are turned on, after which no further neutral meson is present. At the end, all the singlets cancel out and we are left with the BF couplings
\begin{equation}
    \widehat{\text{BF}} 
    =
    e^{2\pi i (Y_1+Y_2)\sum_{a=1}^{N} X_a} 
    \times 
    e^{2\pi i Y_2\sum_{a=N+1}^{F-N} X_a}
    \,.
    \label{eq:BFhat_SQCD}
\end{equation}
The resulting quiver is the mirror of SQCD: a linear quiver with $F-1$ gauge nodes featuring a right and left tail of increasing ranks and a \emph{plateau} of rank $N$ nodes extending from position $N$ to $F-N$ (counting from the left).

\paragraph{The fate of the dual Wilson loop.}
The dual Wilson loop may be affected by the Higgsing depending on the values of $F_1$ and $F_2$. 
\begin{itemize}
    \item If $F_1\geq N$ and $F_2\geq N$, the $F_1$-th node belongs to the plateau and the Wilson loop is not affected by the Higgsing: the dual defect is a gauge Wilson loop of the $F_1$-th $U(N)$ node of the mirror quiver. Our purely field-theoretic algorithmic framework thus proves that the expectation value on $S^3_b$ of a $U(N)$ vortex loop in SQCD coincides with that of a $U(N)$ gauge Wilson loop (in the conjugate representation) in the mirror dual theory
    \begin{align}
    \left\langle
    \Vloop_r^{(N)}
    \right\rangle_{\text{SQCD}}
    =
    \Zcal_{\text{SQCD}}(\vec{X};\vec{Y};m_A)\Big|_{\Vloop_r^{(N)}}
    =
    \Zcal_{\widehat{\text{SQCD}}}(\vec{Y};\vec{X};\widehat{m}_A)\Big|_{\Wloop_{\bar{r}}^{(N)}}
    =
    \left\langle
    \Wloop_{\bar{r}}^{(N)}
    \right\rangle_{\widehat{\text{SQCD}}}
    \,,
    \label{eq:SQCD_VL_result}
    \end{align}
    where $\Zcal_{\widehat{\text{SQCD}}}$ is the partition function of the mirror quiver, including the BF \eqref{eq:BFhat_SQCD}.
    \item If $F_1<N$, the $F_1$-th node is reached by the VEV propagating from the left end, and its fugacities are frozen according to \eqref{eq:freezing_cond_jth_node}: $\vec{Z}^{(F_1)}=\big(\vec{\widetilde{Z}}{}^{(F_1)},\vec{P}_{N-F_1}(Y_1)\big)$. Since the Wilson loop is a character, it decomposes according to the branching of $\Lambda^r$ of $U(N)$ into $\Lambda^{r-s}\otimes\Lambda^s$ of $U(F_1)\times U(N-F_1)$:
    \begin{equation}
        \Wloop_r^{(N)}(-\vec{Z}^{(F_1)})
        =
        \sum_{s=\max[0,r-F_1]}^{\min[r,N-F_1]}
        \chi_{s}^{(N-F_1)}\Big[-\vec{P}_{N-F_1}(Y_1)\Big]\,
        \Wloop_{r-s}^{(F_1)}\big(-\vec{\widetilde{Z}}{}^{(F_1)}\big)
        \,,
        \label{eq:WL_decomposition}
    \end{equation}
    where $\chi_s$ is the character in the rank-$s$ antisymmetric representation of $U(N-F_1)$ (see \eqref{eq:wilson_loop_def}), which is not a symmetry group of the dual theory. In fact, its Cartans are frozen by the geometric progression \eqref{eq:geometric_specialisation} in terms of the $U(1)_{Y_1}$ fugacity $Y_1$, implying that each term in \eqref{eq:WL_decomposition} factorizes into a gauge and a flavor contribution. Indeed we have 
    \begin{equation}
    \chi_s\Big[-\vec{P}_{N-F_1}(Y_1)\Big]
    =
    e^{2\pi b\,s\,Y_1}\,c_s
    \,,
\end{equation}
where $c_s$ is a coefficient depending only on $b$ and $m_A$.
Therefore, each term is a $U(F_1)$ gauge Wilson loop in the conjugate rank-$(r-s)$ antisymmetric representation dressed by an abelian flavor Wilson loop of charge $-s$.
 This recovers the decomposition of the gauge vortex into gauge and flavor Wilson lines of \cite{Assel:2015oxa}.
Summarizing, for $F_1<N$ we find
\begin{equation}
    \left\langle
    \Vloop_r^{(N)}
    \right\rangle_{\text{SQCD}}
    =
    \sum_{s=\max[0,r-F_1]}^{\min[r,N-F_1]}
    \chi_{s}\Big[-\vec{P}_{N-F_1}(Y_1)\Big]
    \left\langle
    \Wloop_{\overline{r-s}}^{(F_1)}
    \right\rangle_{\widehat{\text{SQCD}}}
    \,,
    \label{eq:SQCD_VL_result_tail}
\end{equation}
    \item If $F_2<N$, the same happens at the right end, with $F_1$ and $Y_1$ replaced by $F_2$ and $Y_2$.
\end{itemize}

The full dualization is shown in Figure~\ref{fig:SQCD_VL} for the $F_1,F_2\geq N$ case, while in Figure~\ref{fig:SQCD_VL_result} the result \eqref{eq:SQCD_VL_result_tail} is shown for the three possible cases.
In the extreme case $F_1=0$, where the SQM couples to all the $F$ flavors, only the term $s=r$ survives, and the dual defect is a purely flavor Wilson loop for $U(1)_{Y_1}$ multiplying the mirror partition function.

As a last comment, consider the case of balanced SQCD, \ie $F=2N$. The dualization proceeds exactly as above and in the special case $F_1=F_2=N$ the dual Wilson loop sits on the central node and is untouched by the Higgsing (see Figure~\ref{fig:SQCD_balanced_VL_result}).

\begin{figure}[!ht]
    \centering
    \includegraphics[width=1\textwidth]{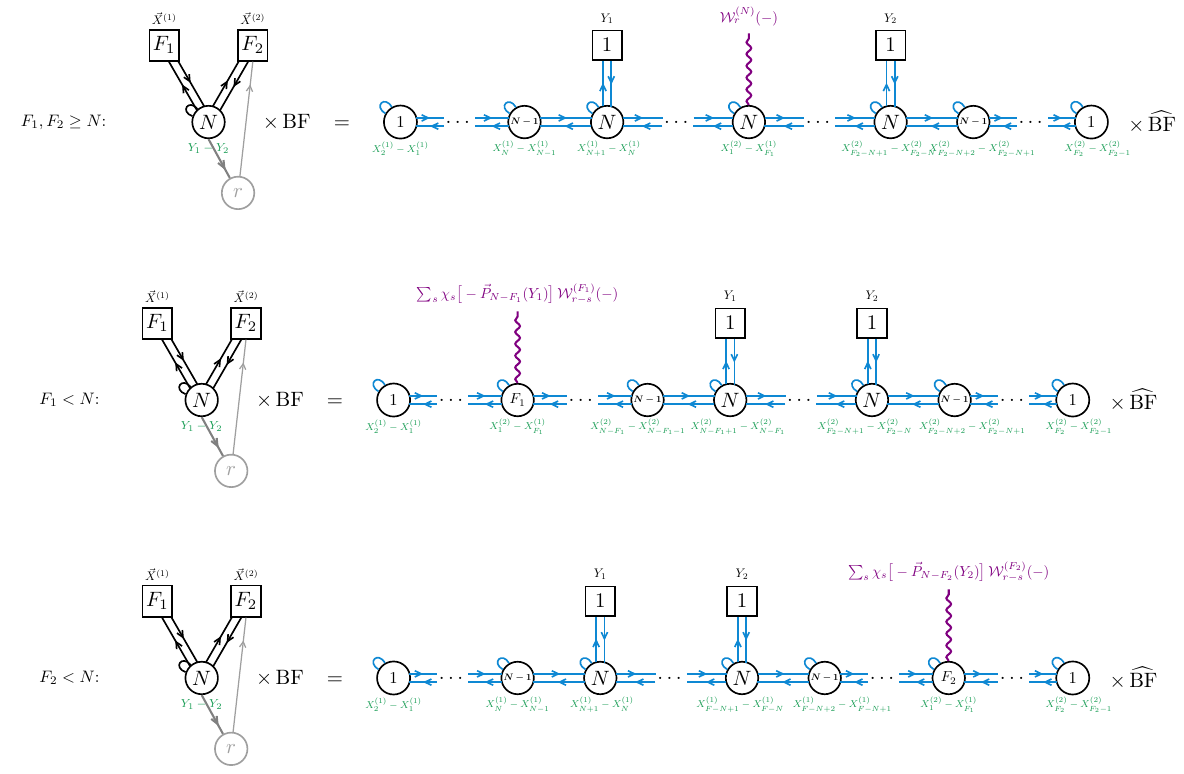}
    \caption{The $\Scal$-dual of SQCD with a gauge vortex loop. The dual defect is a gauge Wilson loop in the conjugate representation inserted in the $F_1$-th node of the mirror quiver. For $F_1,F_2\geq N$ (top) this is a $U(N)$ node of the plateau. For $F_1<N$ (middle) or $F_2<N$ (bottom) it lies in one of the two tails, where it branches as in \eqref{eq:WL_decomposition} into $U(F_1)$ or $U(F_2)$ gauge Wilson loops dressed by flavor Wilson loops.
    }
    \label{fig:SQCD_VL_result}
\end{figure}

\begin{figure}[!ht]
    \centering
    \includegraphics[width=0.8\textwidth]{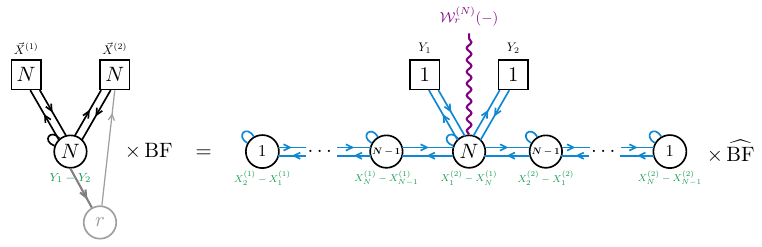}
    \caption{Mirror duality of balanced SQCD with a gauge vortex loop.
    }
    \label{fig:SQCD_balanced_VL_result}
\end{figure}

\subsection{Gauge Wilson loop}
\label{subsec:WL_in_SQCD}

Consider now the converse situation, where SQCD with $F=F_1+F_2\geq 2N$ flavors is decorated by a $U(N)$ Wilson loop; see Figure~\ref{fig:SQCD_WL}. Its expectation value on $S^3_b$ reads
\begin{align}
    & 
    \left\langle
    \Wloop_r^{(N)}
    \right\rangle_{\text{SQCD}}
    =
    \Zcal_{\text{SQCD}}(\vec{X};\vec{Y};m_A)\Big|_{\Wloop_r^{(N)}}
    \nonumber\\[5pt]
    &\qquad
    =
    \text{BF}
    \times
    \int
    \diff{\vec{Z}_N}\Delta_{N}(\vec{Z};m_A) 
    \,
    e^{2\pi i (Y_1-Y_2)\sum_{j=1}^N Z_j}
    \,
    \Wloop_r^{(N)}(\vec{Z})
    \nonumber\\
    &\qquad\qquad\times
    \prod_{j=1}^{N}\left[
    \prod_{k=1}^{F_1}\sbfunc{\tfrac{iQ}{2}-m_A\pm(Z_j-X_k^{(1)})}
    \prod_{k=1}^{F_2}\sbfunc{\tfrac{iQ}{2}-m_A\pm(Z_j-X_k^{(2)})}
    \right]
    \,.
    \label{eq:SQCD_WL_def}
\end{align}

\afterpage{
\begin{landscape}
\begin{figure}
    \centering
    \includegraphics[width=1.6\textwidth]{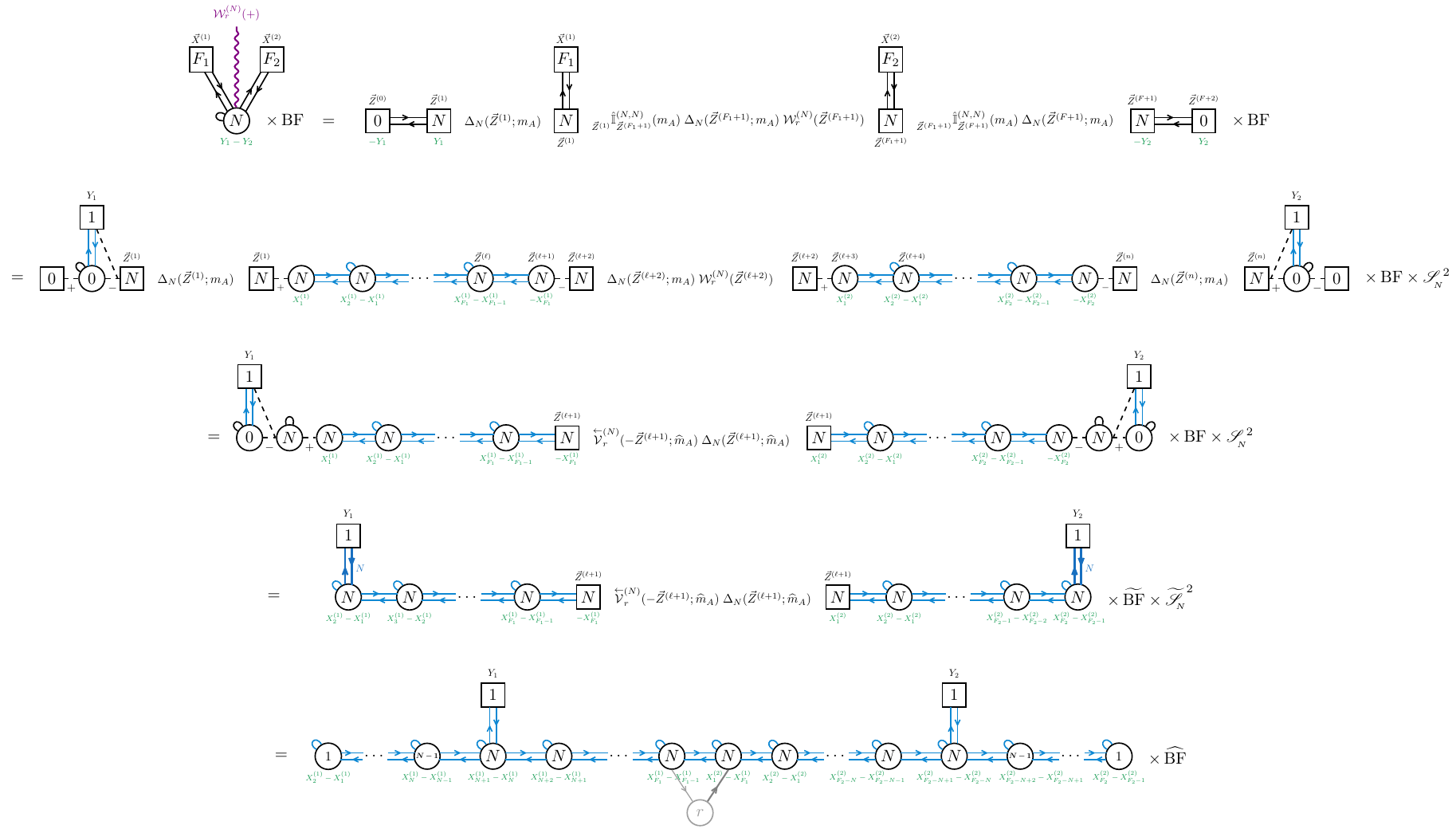}
    \caption{
    The $\Scal$-dualization of SQCD with a gauge Wilson loop. The BF couplings are given in \eqref{eq:BF_SQCD} and \eqref{eq:BFhat_SQCD}.
    In the first line, the parenthesis next to the (violet) Wilson loop contains the sign of its gauge Cartan.
    }
    \label{fig:SQCD_WL}
\end{figure}
\end{landscape}
}

When we decompose in QFT blocks, the defect is realized by a character inserted between two sets of flavor blocks as in the first line of Figure~\ref{fig:SQCD_WL}. In fact, the block decomposition of \eqref{eq:SQCD_WL_def} is \eqref{eq:SQCD_VL_step0} with $\VloopR{r}{N}(\vec{Z}^{(F_1+1)};m_A)$ replaced by $\Wloop_r^{(N)}(\vec{Z}^{(F_1+1)})$.
However, unlike vortex lines, a Wilson loop is only labeled by the representation of the group where it is inserted, thus we are allowed to place it between any number of flavor blocks on its left or right. From the partition function viewpoint this is manifest since the Wilson loop is just a character commuting with all multiplicative bulk factors in the matrix integral\footnote{This can also be seen from the brane picture, where the F1-strings are allowed to move past D5-branes \cite{Assel:2015oxa}.}.  

We now $\Scal$-dualize each block using \eqref{eq:Sdualisation_B10_SB01} and \eqref{eq:Sdualisation_B01_SB10}, as shown in the second line of Figure~\ref{fig:SQCD_WL}. Close to the defect, we find 
\begin{align}
    [\,\dots]
    &\times
    \Zcal_{\Bcal_{(+1,0)}}^{(N,N)}(\vec{Z}^{(\ell)};\vec{Z}^{(\ell+1)};X_{F_1}^{(1)};\widehat{m}_A)
    \Delta_{N}(\vec{Z}^{(\ell+1)})
    \nonumber\\
    &\times
    \Zcal_{\Scal^{-1}}^{(N,N)}(\vec{Z}^{(\ell+1)};\vec{Z}^{(\ell+2)};m_A) 
    \Delta_{N}(\vec{Z}^{(\ell+2)};m_A)
    \Wloop_r^{(N)}(\vec{Z}^{(\ell+2)})
    \label{eq:SQCD_WL_centered_step3}
    \\[3pt]
    &\times
    \Zcal_{\Scal}^{(N,N)}(\vec{Z}^{(\ell+2)};\vec{Z}^{(\ell+3)};m_A) 
    \Delta_{N}(\vec{Z}^{(\ell+3)})
    \Zcal_{\Bcal_{(+1,0)}}^{(N,N)}(\vec{Z}^{(\ell+3)};\vec{Z}^{(\ell+4)};X_{1}^{(2)};\widehat{m}_A)
    \times
    [\,\dots]
    \nonumber\,.
\end{align}
Using the crossing relation \eqref{subeq:loops_on_S_Wentry1}, we sweep the Wilson loop past the $\Scal$-wall on its right, trading it for a vortex loop acting from the right
\begin{align}
    [\,\dots]
    &\times
    \Zcal_{\Bcal_{(+1,0)}}^{(N,N)}(\vec{Z}^{(\ell)};\vec{Z}^{(\ell+1)};X_{F_1}^{(1)};\widehat{m}_A)
    \Delta_{N}(\vec{Z}^{(\ell+1)})
    \nonumber\\
    &\times
    \Zcal_{\Scal^{-1}}^{(N,N)}(\vec{Z}^{(\ell+1)};\vec{Z}^{(\ell+2)};m_A) 
    \Delta_{N}(\vec{Z}^{(\ell+2)};m_A)
    \Zcal_{\Scal}^{(N,N)}(\vec{Z}^{(\ell+2)};\vec{Z}^{(\ell+3)};m_A) 
    \label{eq:SQCD_WL_centered_step3_p2}
    \\[3pt]
    &\times
    \VloopL{r}{N}(-\vec{Z}^{(\ell+3)};m_A)
    \Delta_{N}(\vec{Z}^{(\ell+3)})
    \Zcal_{\Bcal_{(+1,0)}}^{(N,N)}(\vec{Z}^{(\ell+3)};\vec{Z}^{(\ell+4)};X_{1}^{(2)};\widehat{m}_A)
    \times
    [\,\dots]
    \nonumber\,,
\end{align}
consistently with $(0,1)=\Scal\,(1,0)$ and \eqref{eq:WL_VL_DL_charges_map}.
Integrating over $\vec{Z}^{(\ell+2)}$ fuses the adjacent duality walls into an Identity-wall,
which by definition \eqref{eq:def_Id_wall} contains $\Delta_N(\vec{Z}^{(\ell+1)};m_A)^{-1}$.
Integrating further over $\vec{Z}^{(\ell+3)}$ we get
\begin{align}
    [\,\dots]
    &\times
    \Zcal_{\Bcal_{(+1,0)}}^{(N,N)}(\vec{Z}^{(\ell)};\vec{Z}^{(\ell+1)};X_{F_1}^{(1)};\widehat{m}_A)
    A_N(\vec{Z}^{(\ell+1)};\widehat{m}_A)
    \VloopL{r}{N}(-\vec{Z}^{(\ell+1)};m_A)
    \Delta_N(\vec{Z}^{(\ell+1)})
    \nonumber\\
    &\times
    \Zcal_{\Bcal_{(+1,0)}}^{(N,N)}(\vec{Z}^{(\ell+1)};\vec{Z}^{(\ell+4)};X_{1}^{(2)};\widehat{m}_A)
    \times
    [\,\dots]
    \\
    =
    [\,\dots]
    &\times
    \Zcal_{\Bcal_{(+1,0)}}^{(N,N)}(\vec{Z}^{(\ell)};\vec{Z}^{(\ell+1)};X_{F_1}^{(1)};\widehat{m}_A)
    \VloopL{r}{N}(-\vec{Z}^{(\ell+1)};\widehat{m}_A)
    \Delta_N(\vec{Z}^{(\ell+1)};\widehat{m}_A)
    \nonumber\\
    &\times
    \Zcal_{\Bcal_{(+1,0)}}^{(N,N)}(\vec{Z}^{(\ell+1)};\vec{Z}^{(\ell+4)};X_{1}^{(2)};\widehat{m}_A)
    \times
    [\,\dots]
    \,,
    \label{eq:SQCD_WL_centered_step3_p4}
\end{align}
where we used the conjugation property \eqref{eq:conjugation-property-adjoint} of the vortex with respect to the $\Ncal=2$ adjoint chiral.
We thus obtain a vortex line with the appropriate twisted axial mass to act on the twisted bifundamental block, see the third line of Figure~\ref{fig:SQCD_WL}.

The asymmetric Identity-walls at the ends of the quiver are then implemented, and the sequential Higgsing proceeds exactly as in Section~\ref{subsec:VL_in_SQCD} until we reach the mirror dual configuration for the bulk.
Before the Higgsing, the vortex loop in \eqref{eq:SQCD_WL_centered_step3_p4} acts on the $F_1$-th gauge node from the left end.
If $F_1\geq N$ and $F_2\geq N$, this node belongs to the plateau and is untouched by the Higgsing. If instead we have either $F_1<N$ or $F_2<N$,\footnote{For a good theory the two cases are mutually exclusive.} the node would be reached by one of the two VEV propagations.
In such a case, we have two options:
\begin{enumerate}
     \item Avoid the collision by moving the vortex away from the VEV propagation region \emph{before} implementing the Higgsing. In fact, at that stage (fourth line of Figure~\ref{fig:SQCD_WL}) all the gauge nodes have rank $N$ meaning that all the bifundamental blocks composing them are symmetric. This way, using \eqref{eq:VL_past_bifund_block} and \eqref{eq:hopping_dyon} we can move the vortex past the blocks to place it at any node of the chain, in particular inside the plateau, which is a region out of reach of the Higgsings. 
     This freedom gives rise to a set of equivalent (IR dual) 1d/3d coupled descriptions of the dual vortex as an SQM coupled to any two adjacent nodes in the plateau. For example, we obtain the 1d/3d coupled description shown at the bottom line of Figure~\ref{fig:SQCD_WL}. We thus conclude that the expectation value of a $U(N)$ Wilson line in SQCD coincides with that of a $U(N)$ vortex loop inserted in a node of the plateau of the mirror theory
     \begin{align}
    \left\langle
    \Wloop_r^{(N)}
    \right\rangle_{\text{SQCD}}
    =
    \Zcal_{\text{SQCD}}(\vec{X};\vec{Y};m_A)\Big|_{\Wloop_r^{(N)}}
    =
    \Zcal_{\widehat{\text{SQCD}}}(\vec{Y};\vec{X};\widehat{m}_A)\Big|_{\Vloop_r^{(N)}}
    =
    \left\langle
    \Vloop_r^{(N)}
    \right\rangle_{\widehat{\text{SQCD}}}
    \,.
    \label{eq:SQCD_WL_result}
    \end{align}
     Again, our purely field-theoretic derivation reproduces the one found in \cite{Assel:2015oxa}. 
    \item Let the Higgsing affect the difference operator, which yields a mixed gauge-flavor difference operator. Take $F_1<N$ for definiteness and consider \eqref{eq:SQCD_WL_centered_step3_p4} where the vortex acts on the $F_1$-th node with Cartan $\vec{U}\equiv\vec{Z}^{(\ell+1)}$ of the block on its left. As discussed in Section~\ref{subsec:VL_in_SQCD}, the partition function of the Higgsed theory is obtained by taking the residues at the freezing conditions \eqref{eq:freezing_cond_jth_node}. At the end of the process, the fugacity $\vec{U}$ is specialized as
    \begin{equation}
    \vec{U}=\big(\vec{\widetilde{U}},\vec{P}\,\big)
    \quad\text{with}\quad
    \vec{P}\equiv\vec{P}_{N-F_1}(Y_1)
    \label{eq:freezing_cond_VL_tail}
    \end{equation}
    and we obtain
\begin{equation}
    \left\langle
    \Wloop_r^{(N)}
    \right\rangle_{\text{SQCD}}
    =
    \Zcal_{\widehat{\text{SQCD}}}(\vec{Y};\vec{X};\widehat{m}_A)\Big|_{\Vloop_r^{\,\text{spec}}}
    \quad\text{with}\quad
    \Vloop_r^{\,\text{spec}}
    \equiv
    \VloopL{r}{N}(-\vec{U};\widehat{m}_A)\Big|_{\vec{U}=(\vec{\widetilde{U}},\vec{P})}
    \,.
    \label{eq:SQCD_WL_vev_result}
\end{equation}
\end{enumerate}

Since either procedure is allowed, the local dualization construction yields equivalent descriptions of the mirror defect, whether the vortex loop is placed within the plateau or at a node along one of the tails, with the appropriate specialization. Indeed, for fixed $F=F_1+F_2$, different choices of $F_1$ (with $F_1<N$ or $F_2<N$) place the specialized vortex loop at different nodes along the tail. Nevertheless, the corresponding Wilson loop on the electric side is insensitive to the number of flavor blocks on either side of the insertion\footnote{This reflects the freedom of F1-strings to move past D5-branes.}. Hence, all these configurations describe the same IR defect, and their decorated partition functions, in particular their expectation values, coincide.

In the special case of balanced SQCD with $F_1=F_2=N$, the dualization proceeds as above and, after using hopping duality,  we are left with an unspecialized vortex loop acting both on the $U(N-1)\times U(N)$ bifundamental and on the fundamental hypermultiplet of $U(1)_{Y_2}$ (see Figure~\ref{fig:SQCD_balanced_WL_result}).

\begin{figure}[!htbp]
    \centering
    \includegraphics[width=0.8\textwidth]{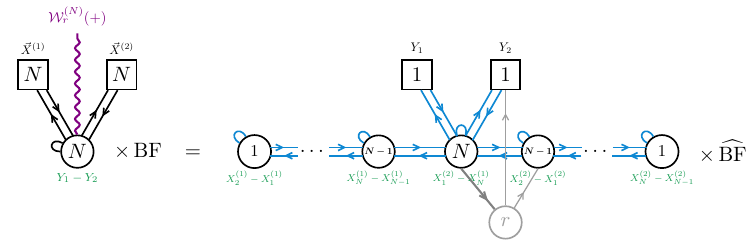}
    \caption{Mirror duality of balanced SQCD ($F_1=F_2=N$) with a gauge Wilson loop.
    }
    \label{fig:SQCD_balanced_WL_result}
\end{figure}


\subsection{Flavor defects}
\label{subsec:SQCD_flavor}
So far, we have discussed gauge defects. Similar techniques
allow us to determine the mirror images of flavor defects.
As we now show, these depend on the choice of flavor subgroup.

Consider again SQCD with $F=F_1+F_2\geq 2N$ flavors and
fugacities $\vec{X}=(\vec{X}^{(1)},\vec{X}^{(2)})$, as in
Section~\ref{subsec:VL_in_SQCD}.
The block decomposition of the undecorated bulk theory is
given by \eqref{eq:SQCD_VL_step0}, with the difference
operator omitted.
We now insert a Wilson loop in the rank-$r$ antisymmetric
representation of the $U(F_2)$ subgroup of the $U(F)$
flavor symmetry, with $1\leq r\leq F_2$.
This contributes the multiplicative factor
$\Wloop_r^{(F_2)}(\vec{X}^{(2)})$, which depends only on
background flavor parameters and which we initially keep
outside the individual QFT blocks.

We first dualize the bulk theory using the algorithm.
Assume $F_2\leq N$, which, for a good theory, implies
$F_1\geq N$.
The $F_1$-th gauge node of the mirror quiver, counted from
the left end (equivalently, the $F_2$-th node from the right
end), has rank $F_2$.
The nodes to its right have decreasing ranks $F_2-1,\dots,1$, with
FI parameters $X^{(2)}_{a+1}-X^{(2)}_a$.
Denoting the Cartan variables of the $F_1$-th node by
$\vec{Z}$, the terminal part of the quiver can be written
as a $T[U(F_2)](\vec{Z};\vec{X}^{(2)})$ tail with Higgs and Coulomb branch fugacities $\vec{Z}$ and $\vec{X}^{(2)}$, respectively, whose $U(F_2)$ Higgs branch symmetry is gauged.
We can then apply the crossing relation
\begin{equation}
    \Wloop_r^{(F_2)}(\vec{X}^{(2)})\,
    \Zcal_{T[U(F_2)]}(\vec{Z};\vec{X}^{(2)};m_A)
    =
    \VloopR{r}{F_2}(\vec{Z};\widehat{m}_A)\,
    \Zcal_{T[U(F_2)]}(\vec{Z};\vec{X}^{(2)};m_A)
    \,,
    \label{eq:SQCD_flavor_eigenvalue}
\end{equation}
which exchanges the flavor Wilson insertion for a gauge
vortex insertion at the $F_1$-th node, represented by a
difference operator acting on the tail to its right.

Recall that in our conventions the fields in $T[U(N)]$ \eqref{eq:TUN_pf} are twisted even though we denote its partition function with the $m_A$ argument rather than $\widehat{m}_A$. Therefore, this states that the flavor Wilson loop is traded for a vortex loop acting on the tail, with the twisted axial mass appropriate for the mirror theory. Since the Cartans $\vec{Z}$ are integrated over, we end up with a purely gauge $U(F_2)$ vortex loop, whose SQM couples (in the right-acting description) to the $U(F_2)$ node and to the $U(F_2-1)$ node of the tail, as shown at the top of Figure~\ref{fig:SQCD_flavor}.

The case $F_2=1$ is special, since there is no gauge node on the right of the $U(1)$ node to which the SQM can couple. Indeed, the $T[U(1)]$ tail is just a BF coupling, and the vortex operator reduces to
\begin{equation}
    e^{ib\vec{\partial}_{Z}} \,
    e^{2\pi i Z X^{(2)}_1} 
    =
    e^{-2\pi b X^{(2)}_1}\,
    e^{2\pi i Z X^{(2)}_1} 
    \,,
\end{equation}
which simply reproduces the original Wilson loop.
No coupling to an SQM arises in this description, while a genuine 1d/3d description is provided by the hopping dual frame in which the SQM couples to the fields on the left of the $U(1)$ node.

Let us now instead consider the case $F_2>N$ with $F_1\geq N$.
In this case, the $F_1$-th node sits inside the plateau of the mirror bulk theory. Crucially, the terminal part of this mirror quiver on the right of the $F_1$-th node can be recognized as a $T_\rho^\sigma[U(F_2)]$ quiver theory \cite{Gaiotto:2008ak} specified by a pair of partitions $\rho$ and $\sigma$ of $F_2$. Recall that this class of theories labeled by $\rho$ and $\sigma$ arises from $T[U(F_2)]$ upon turning on nilpotent VEVs for operators in the Higgs and/or Coulomb branch moment maps. For the case at hand, the $T[U(F_2)]$ theory flows to the terminal part of the quiver by breaking the flavor symmetry $U(F_2)$ to $U(N)\times U(1)$ while leaving the topological symmetry unbroken. This corresponds to taking the trivial partition $\rho=[1^{F_2}]$ and the Higgs branch partition $\sigma=[F_2-N,1^N]$ (see Figure~\ref{fig:SQCD_Nil_vev}). 

\begin{figure}[!ht]
    \centering
    \includegraphics[width=1\textwidth]{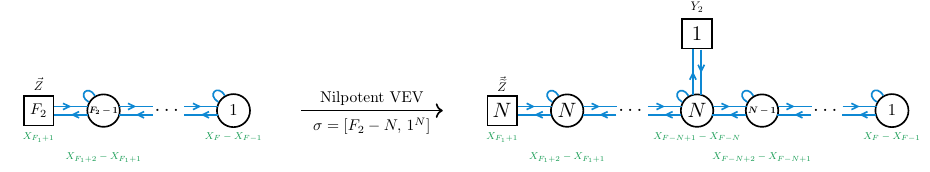}
    \caption{
    The $T[U(F_2)]$ theory (on the left) flows to the $T^{[F_2-N,1^N]}[U(F_2)]$ quiver (on the right) upon turning on a nilpotent VEV for the operators in the Higgs branch moment map. This VEV is initialized by the freezing conditions \eqref{eq:freezing_cond_SQCD_flavor1}.
    }
    \label{fig:SQCD_Nil_vev}
\end{figure}

It can be shown that the same VEV can be initialized by imposing freezing conditions on the $U(F_2)$ Cartans $\vec{Z}$, expressing them in terms of $U(N)$ fugacities $\vec{\Tilde{Z}}$ and $U(1)$ fugacity $Y_2$. These read
\begin{equation}
\vec{Z}_* :
\quad
\left\{
\begin{aligned}
    &Z_j = \widetilde{Z}_j
    && j=1,\dots,N\,, \\[3pt]
    &Z_{N+k} = \tfrac{F_2-N+1-2k}{2}(iQ-2m_A)+Y_2
    \qquad
    && k=1,\dots,F_2-N\,.
\end{aligned}
\right.
\label{eq:freezing_cond_SQCD_flavor1}
\end{equation}
The fact that the terminal part of the mirror quiver can be obtained from a $T[U(F_2)]$ tail upon setting \eqref{eq:freezing_cond_SQCD_flavor1} allows us to exploit the crossing relation \eqref{eq:SQCD_flavor_eigenvalue}, dualizing the flavor $U(F_2)$ Wilson loop into a $U(F_2)$ gauge vortex loop,  eventually subject to the freezing conditions \eqref{eq:freezing_cond_SQCD_flavor1}. 
This results in the mixed gauge-flavor vortex loop in the second line of Figure~\ref{fig:SQCD_flavor}.

Finally, notice that the arguments we just illustrated can be carried through if one starts with a $U(F_2)$ flavor vortex line in SQCD. 

\begin{figure}[!ht]
    \centering
    \includegraphics[width=1\textwidth]{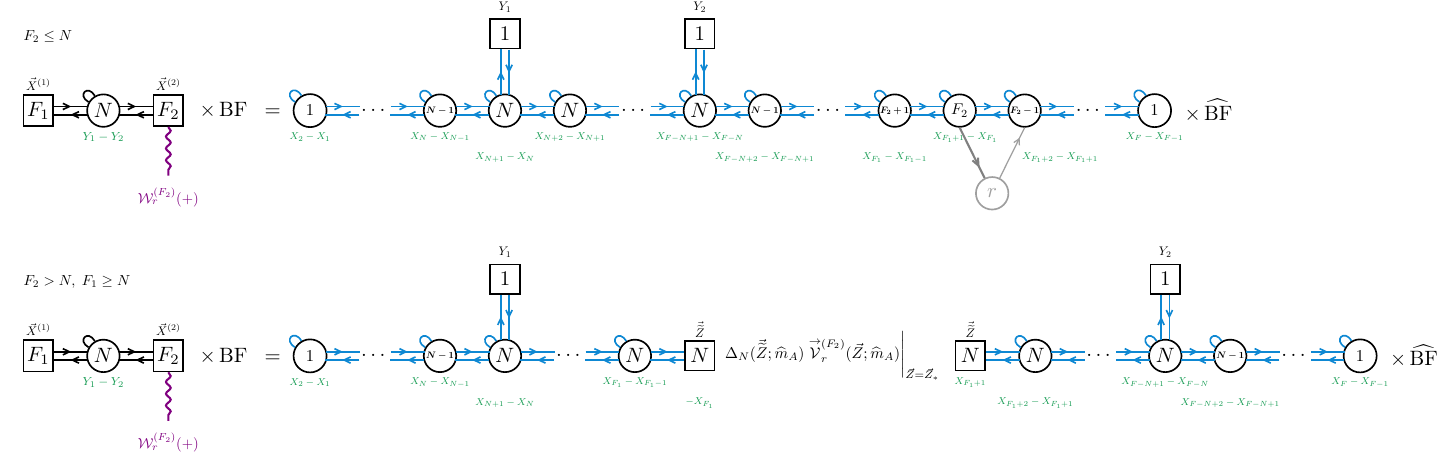}
    \caption{
    $\Scal$-dualization of $U(F_2)$ flavor Wilson loops in SQCD with $F=F_1+F_2$ flavors depending on the two cases $F_2\leq N$ (top) and $F_2>N$ with $F_1\geq N$ (bottom). In the latter case, the fugacities of the difference operator are specialized, after its action, to $\vec{Z}_*$ (see \eqref{eq:freezing_cond_SQCD_flavor1}).
    }
    \label{fig:SQCD_flavor}
\end{figure}

\section{\texorpdfstring{\boldmath Loops in $T[U(N)]$ under $\Scal$-duality}{Loops in T[U(N)] under S-duality}}
\label{sec:loops_in_TUN}
\addtocontents{toc}{\protect\setcounter{tocdepth}{2}}

We now apply the algorithmic dualization procedure with line defects to the self-mirror $T[U(N)]$ theory \cite{Gaiotto:2008ak}. While in \cite{Assel:2015oxa} the duality map between half-BPS line defects in this theory was derived from the brane picture and checked on the round $S^3$, here we prove it purely in field theory through direct manipulations of the $S^3_b$ partition function. 

Although we denote its partition function \eqref{eq:TUN_pf} with untwisted $m_A$ argument, recall that in our conventions the $T[U(N)]$ theory has twisted fields. For this reason, we rather choose to consider as the theory on the electric side of mirror duality the one with untwisted fields, whose partition function is $\Zcal_{T[U(N)]}(\vec{X};\vec{Y};\widehat{m}_A)$. Mirror duality for the bulk theory with no defect insertions is expressed as the identity
\begin{equation}
    \Zcal_{T[U(N)]}(\vec{X};\vec{Y};\widehat{m}_A)
    =
    \Zcal_{T[U(N)]}(\vec{Y};\vec{X};m_A)
    \,,
    \label{eq:TUN_self_mirror}
\end{equation}
stating the theory is self-dual upon exchanging Higgs and Coulomb branches and twisting the axial mass. 
We start for simplicity with vortex loops on the electric side and consider different defect insertions, showing the explicit computations in the case of $T[U(3)]$.

Throughout this section we display explicitly the BF couplings of the two frames:
\begin{equation}
    \text{BF}
    =
    e^{2\pi i Y_N\sum_{a=1}^{N}X_a}
    \,,
    \qquad
    \widehat{\text{BF}}
    =
    e^{2\pi i X_1\sum_{k=1}^{N}Y_k}
    \,,
    \label{eq:BF_TUN}
\end{equation}
where $\text{BF}$, $\widehat{\text{BF}}$ are associated respectively to the electric and magnetic frame. 

\subsection{\texorpdfstring{Gauge defects in the $U(p)$ node}{Gauge defects in the U(p) node}}
\label{subsec:TUN_gauge}

In this subsection we consider mirror duality of gauge line defects inserted in the $U(p)$ node of $T[U(N)]$, with $1\leq p\leq N-1$, starting with a vortex loop in the rank-$r$ antisymmetric representation. As already mentioned in Section~\ref{subsec:VL_in_SQCD}, the vortex defect depends on a splitting of the hypermultiplets to which the SQM theory couples. Here we consider vortices such that:
\begin{itemize}
    \item for $p\leq N-2$, the defect SQM couples to the $U(p)$ and $U(p+1)$ nodes;
    \item for $p=N-1$, we may consider splitting the $N$ flavors as $N=F_1+F_2$, so that the defect theory couples to the $U(N-1)$ node and the $U(F_2)$ flavor subgroup. We denote the corresponding expectation value by $\langle\Vloop_r^{(N-1)}\rangle_{T[U(N)]}^{[F_1]}$.
\end{itemize}
We now show that in the former case the dual defect is always a $U(p)$ flavor Wilson loop in the conjugate representation, while in the latter case the result depends on the splitting. Only in the special case $F_1=1$, $F_2=N-1$ that we are going to consider first, we end up with a purely gauge $U(N-1)$ Wilson loop.

\subsubsection{\texorpdfstring{$U(N-1)$ defects with $F_1=1$ and $F_2=N-1$}{U(N-1) defects with F1=1 and F2=N-1}}
\label{subsubsec:TUN_gauge_splitting_12}

Let us consider a $U(N-1)$ gauge vortex loop with splitting $F_1=1$ and $F_2=N-1$, whose 1d/3d coupled system realization is shown in Figure~\ref{fig:TUN_loops_gauge_hopping} in the two possible hopping dual descriptions.
\begin{figure}[!ht]
    \centering
    \includegraphics[width=0.85\textwidth]{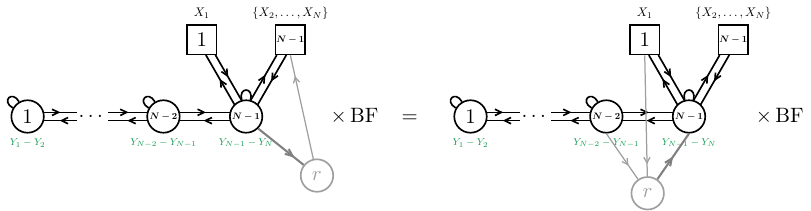}
    \caption{The two hopping-dual realizations of the $U(N-1)$ vortex loop with $F_1=1$.
    Both are mapped to the gauge Wilson loop of Figure~\ref{fig:TUN_loops_gauge}.
    }
    \label{fig:TUN_loops_gauge_hopping}
\end{figure}\\
We illustrate the computation for $T[U(3)]$, where we split $F_1=1$ and $F_2=2$ and the 1d/3d coupled system is the one in the first line of Figure~\ref{fig:TU3_loops1}.
Its expectation value on $S^3_b$ reads
\begin{align}
    &
    \left\langle
    \Vloop_r^{(2)}
    \right\rangle_{T[U(3)]}^{[1]}
    =
    \Zcal_{T[U(3)]}(\vec{X};\vec{Y};\widehat{m}_A)\Big|_{\Vloop_r^{(2)}}
    \nonumber\\
    &\quad
    =
    \text{BF}\times
    \int
    \prod_{j=1}^{2} \diff{\vec{Z}^{(j)}_j}\,\Delta_{j}(\vec{Z}^{(j)};m_A) 
    \,
    e^{2\pi i (Y_j-Y_{j+1})\sum_{n=1}^j Z^{(j)}_n}
    \prod_{n=1}^{2}
    \sbfunc{\tfrac{iQ}{2}-m_A\pm(Z^{(1)}-Z^{(2)}_n)}
    \nonumber\\
    &\qquad\times
    \prod_{a=1}^{3}\sbfunc{\tfrac{iQ}{2}-m_A\pm(Z^{(2)}_n-X_a)}
    \Ical_{\text{1d}}(\vec{Z}^{(2)};\{X_2,X_3\};m_A;r) 
    \,,
    \label{eq:TU3_VL_def}
\end{align}
whose QFT block decomposition (shown in second line of Figure~\ref{fig:TU3_loops1}) is given by
\begin{align}
    \left\langle
    \Vloop_r^{(2)}
    \right\rangle_{T[U(3)]}^{[1]}
    &= 
    \text{BF}\times
    \Zcal_{\Bcal_{(-1,0)}}^{(0,1)}(\vec{Z}^{(0)};\vec{Z}^{(1)};Y_1;m_A)
    \Delta_{1}(\vec{Z}^{(1)};m_A)
    \nonumber\\
    &\quad\times
    \Zcal_{\Bcal_{(-1,0)}}^{(1,2)}(\vec{Z}^{(1)};\vec{Z}^{(2)};Y_2;m_A)
    \Delta_{2}(\vec{Z}^{(2)};m_A)
    \nonumber\\
    &\quad\times
    \Zcal_{\Bcal_{(0,+1)}}^{(2,2)}(\vec{Z}^{(2)};\vec{Z}^{(3)};X_1;m_A)
    \Delta_{2}(\vec{Z}^{(3)};m_A)
    \VloopR{r}{2}(\vec{Z}^{(3)};m_A)
    \nonumber\\
    &\quad\times
    \prod_{a=2}^{3}
    \Zcal_{\Bcal_{(0,+1)}}^{(2,2)}(\vec{Z}^{(a+1)};\vec{Z}^{(a+2)};X_a;m_A)
    \Delta_{2}(\vec{Z}^{(a+2)};m_A)
    \nonumber\\
    &\quad\times
    \Zcal_{\Bcal_{(-1,0)}}^{(2,0)}(\vec{Z}^{(5)};\vec{Z}^{(6)};Y_3;m_A)
    \,,
    \label{eq:TU3_blocks}
\end{align}
where $\vec{Z}^{(0)}$ and $\vec{Z}^{(6)}$ are fictitious, zero-dimensional fugacity vectors.
As in Section~\ref{subsec:VL_in_SQCD}, the vortex difference operator acts on the hypermultiplets with $X_2$, $X_3$ and on the FI of the last block.

We now follow the algorithmic dualization already illustrated in Section~\ref{sec:loops_in_SQCD}. We $\Scal$-dualize each block using \eqref{eq:Sdualisation_B10_SB01} and \eqref{eq:Sdualisation_B01_SB10} generating the singlets $\sing{1}^2\,\sing{2}$ (defined in \eqref{eq:def_singlets}), and fuse adjacent walls into Identity-walls gluing the dual blocks together. 
Around the defect, the computation is similar to the one we did from \eqref{eq:SQCD_VL_step1} to \eqref{eq:SQCD_VL_step2}:
\begin{enumerate}
    \item[(i)] by \eqref{subeq:loops_on_S_Wentry2} the vortex crosses the $\Scal$-wall on the right turning into a Wilson loop;
    \item[(ii)] the opposite walls on the left of this Wilson line fuse into an Identity-wall whose $\Delta_2(\vec{U}^{(1)};m_A)^{-1}$ factor combines with the $\Ncal=2$ vector into a twisted measure.
\end{enumerate}
We thus find
\begin{align}
    [\,\dots]
    &\times
    \Zcal_{\Bcal_{(+1,0)}}^{(2,2)}(\vec{U}^{(0)};\vec{U}^{(1)};X_1;\widehat{m}_A)
    \Wloop_{r}^{(2)}(-\vec{U}^{(1)})
    \Delta_2(\vec{U}^{(1)};\widehat{m}_A)
    \nonumber\\
    &\times
    \Zcal_{\Bcal_{(+1,0)}}^{(2,2)}(\vec{U}^{(1)};\vec{U}^{(2)};X_2;\widehat{m}_A)
    \times
    [\,\dots]
    \,.
    \label{eq:TU3_WL_local}
\end{align}

It remains to implement the asymmetric Identity-walls at the two ends of the quiver. On the left end we have
\begin{align}
    &
    \Zcal_{\Bcal_{(0,+1)}}^{(0,1)}(\vec{V}^{(0)};\vec{V}^{(1)};Y_1;\widehat{m}_A)
    \Delta_{1}(\vec{V}^{(1)};m_A)
    \nonumber\\
    &\quad\times
    \Zcal_{\Bcal_{(0,+1)}}^{(1,2)}(\vec{V}^{(1)};\vec{U}^{(0)};Y_2;\widehat{m}_A)
    \Delta_{2}(\vec{U}^{(0)})
    \times
    [\,\dots]
    \,,
    \label{eq:TU3_left_end}
\end{align}
whose delta functions (recall definition \eqref{eq:B01_def}) have the effect of freezing
\begin{equation}
    V^{(1)}=Y_1\,,
    \qquad
    \vec{U}^{(0)}=(Y_1,Y_2)
    \,,
    \label{eq:TU3_left_freezing}
\end{equation}
which does not trigger any VEV. 
On the right, instead, the asymmetric block freezes $\vec{U}^{(3)}=\vec{P}_2(Y_3)$ (see \eqref{eq:geometric_specialisation}), generating on the $\vec{U}^{(2)}$-node a tower of two fundamental hypermultiplets with fugacity $Y_3$ and R-charge specialized in geometric progression, which trigger a VEV Higgsing the $\vec{U}^{(2)}$-node down to $U(1)$. At the end of the process all the singlets cancel and the $\widehat{\text{BF}}$ coupling is produced. The resulting quiver is the mirror $T[U(3)]$, see fourth line of Figure~\ref{fig:TU3_loops1}.
As the Higgsing never reaches the node $\vec{U}^{(1)}$ associated to the Wilson loop, we conclude that the expectation value \eqref{eq:TU3_VL_def} matches that of a gauge Wilson loop in the conjugate antisymmetric of $U(2)$ in the mirror frame of $T[U(3)]$
\begin{equation}
    \left\langle
    \Vloop_r^{(2)}
    \right\rangle_{T[U(3)]}^{[1]}
    =
    \Zcal_{T[U(3)]}(\vec{X};\vec{Y};\widehat{m}_A)\Big|_{\Vloop_r^{(2)}}
    =
    \Zcal_{T[U(3)]}(\vec{Y};\vec{X};m_A)\Big|_{\Wloop_{\bar{r}}^{(2)}}
    =
    \left\langle
    \Wloop_{\bar{r}}^{(2)}
    \right\rangle_{\widehat{T[U(3)]}}
    \,.
    \label{eq:TU3_loops1_result}
\end{equation}

\begin{figure}[!ht]
    \centering
    \includegraphics[width=\textwidth]{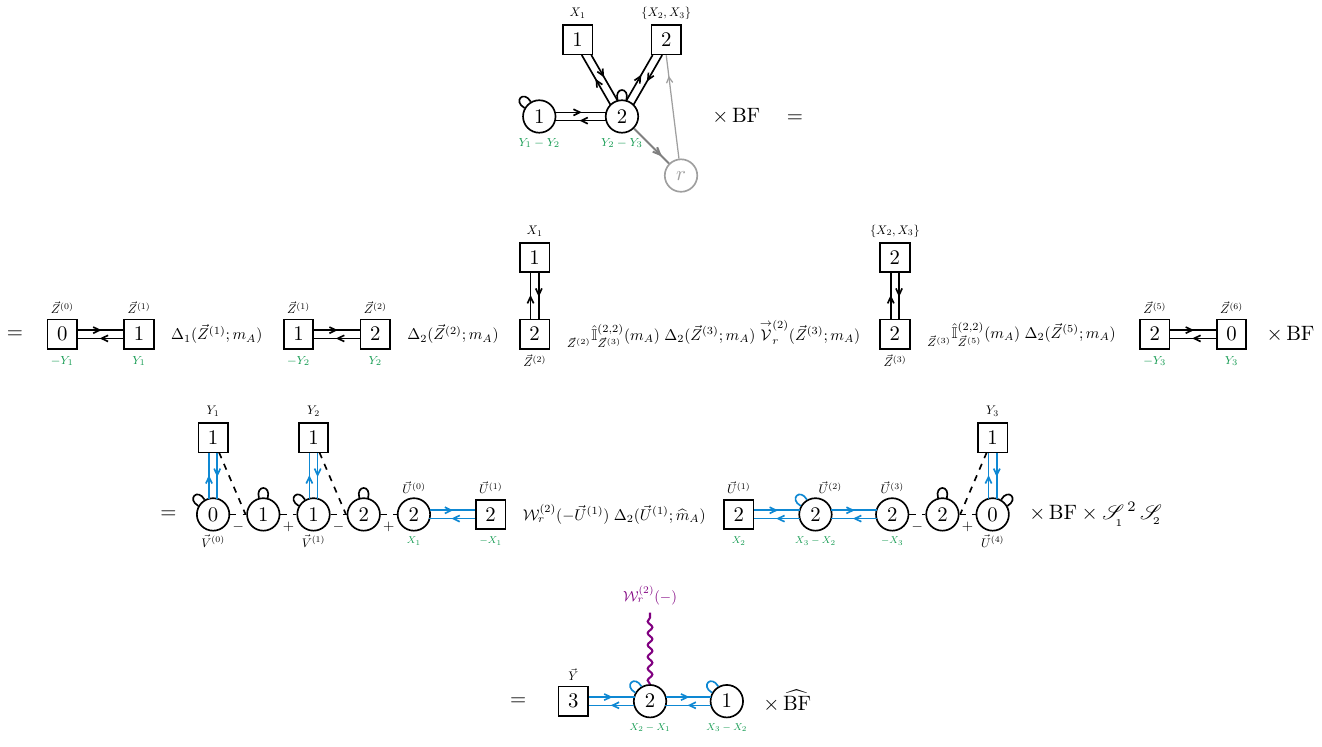}
    \caption{$\Scal$-dualization of the $T[U(3)]$ theory with a $U(2)$ gauge vortex loop, with $F_1=1$ and $F_2=2$. 
    The BF couplings are given in \eqref{eq:BF_TUN} with $N=3$. Next to the (violet) Wilson loop, the parenthesis contains the sign of its gauge Cartan.}
    \label{fig:TU3_loops1}
\end{figure}

The computation straightforwardly generalizes to the $U(N-1)$ vortex loop with $F_1=1$ splitting. 
The mirror dual defect is a Wilson loop for the same gauge node as on the electric side, in the conjugate representation. Namely, as shown in Figure~\ref{fig:TUN_loops_gauge}, we can show that
\begin{equation}
    \left\langle
    \Vloop_r^{(N-1)}
    \right\rangle_{T[U(N)]}^{[1]}
    =
    \left\langle
    \Wloop_{\bar{r}}^{(N-1)}
    \right\rangle_{\widehat{T[U(N)]}}
    \,.
    \label{eq:TUN_loops_gauge}
\end{equation}
\begin{figure}[!ht]
    \centering
    \includegraphics[width=0.8\textwidth]{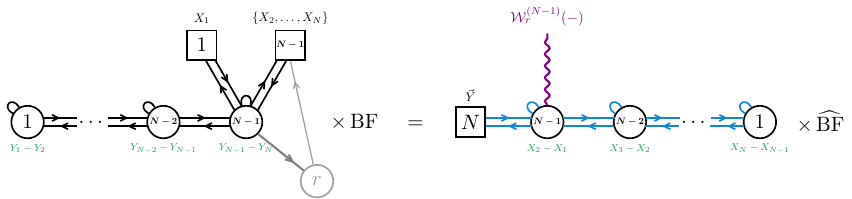}
    \caption{Mirror duality of $T[U(N)]$ with a $U(N-1)$ vortex loop with $F_1=1$.
    }
    \label{fig:TUN_loops_gauge}
\end{figure}

\subsubsection{\texorpdfstring{$U(N-1)$ defects with $F_1=0$ and $F_2=N$}{U(N-1) defects with F1=0 and F2=N}}
\label{subsubsec:TUN_gauge_splitting_03}

The same computation easily extends to the $U(N-1)$ vortex loop with $F_1=0$ and $F_2=N$, where the vortex is realized by a defect SQM coupling to all the $N$ flavors\footnote{
For the remaining cases, the dual Wilson loop lies on a node that is frozen by the Higgsing, partially for $F_1=2$ and completely for $F_1=3$, and it branches as in \eqref{eq:WL_decomposition} 
for $F_1=2$ into gauge Wilson loops of $U(1)$ dressed by flavor Wilson loops of $U(1)_{Y_3}$, while for $F_1=3$ only the purely flavor $U(1)_{Y_3}$ term survives.}.
Consider again the case of $T[U(3)]$, see Figure~\ref{fig:TU3_loops2}. Now in the block decomposition the difference operator acts on all the three flavors. We can then apply the basic $\Scal$-duality moves and follow steps (i) and (ii) of the previous subsection, the only difference being that the Wilson loop now carries $\vec{U}^{(0)}$:
\begin{align}
    [\,\dots]
    &\times
    \Zcal_{\Bcal_{(0,+1)}}^{(1,2)}(\vec{V}^{(1)};\vec{U}^{(0)};Y_2;\widehat{m}_A)
    \Wloop_{r}^{(2)}(-\vec{U}^{(0)})
    \Delta_{2}(\vec{U}^{(0)})
    \nonumber\\
    &\times
    \Zcal_{\Bcal_{(+1,0)}}^{(2,2)}(\vec{U}^{(0)};\vec{U}^{(1)};X_1;\widehat{m}_A)
    \times
    [\,\dots]
    \,.
\end{align}
This node is completely specialized by fugacities $Y_1$ and $Y_2$ according to \eqref{eq:TU3_left_freezing}, turning the Wilson loop into a $U(2)$ flavor Wilson loop. The rest of the computation is identical to that of Section~\ref{subsubsec:TUN_gauge_splitting_12} and yields
\begin{equation}
    \left\langle
    \Vloop_r^{(2)}
    \right\rangle_{T[U(3)]}^{[0]}
    =
    \Wloop_r^{(2)}\big(-\{Y_1,Y_2\}\big)\,
    \Zcal_{T[U(3)]}(\vec{Y};\vec{X};m_A)
    \,,
\end{equation}
thus showing that the expectation value of a vortex in the electric frame matches that of a flavor Wilson loop in the mirror dual, which is naturally factorized into the bulk $T[U(3)]$ partition function and the character of the $U(2)\subset U(3)$ flavor subgroup (see Figure~\ref{fig:TU3_loops2}).  

\begin{figure}[!ht]
    \centering
    \includegraphics[width=\textwidth]{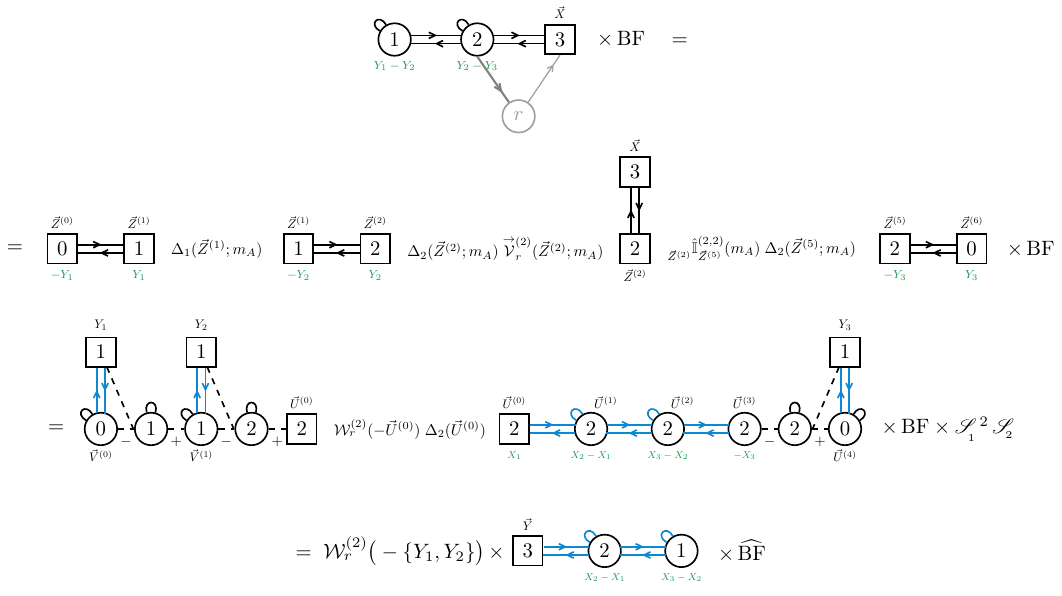}
    \caption{$\Scal$-dualization of the $T[U(3)]$ theory with a $U(2)$ vortex loop with $F_1=0$. 
    }
    \label{fig:TU3_loops2}
\end{figure}

\subsubsection{\texorpdfstring{$U(p)$ defects}{U(p) defects}}

We now turn to consider the case of a $U(p)$ gauge vortex with $p<N-1$. In the case of $T[U(3)]$, the same analysis applies equally well to the $U(1)$ gauge vortex loop where the SQM couples to the $U(1)$ and $U(2)$ gauge nodes. In the block decomposition \eqref{eq:TU3_blocks}, the difference operator now acts on the asymmetric bifundamental block $\Bcal_{(-1,0)}^{(1,2)}$. After the $\Scal$-dualization, we obtain a Wilson loop with fugacity $\vec{V}^{(1)}$, which is frozen to $Y_1$ by \eqref{eq:TU3_left_freezing}. The dual defect is therefore a flavor Wilson loop for $U(1)\subset U(3)$ (see Figure~\ref{fig:TU3_loops3}):
\begin{equation}
    \left\langle
    \Vloop_1^{(1)}
    \right\rangle_{T[U(3)]}
    =
    \Wloop_1^{(1)}(-Y_1)\,
    \Zcal_{T[U(3)]}(\vec{Y};\vec{X};m_A)
    \,.
\end{equation}
\begin{figure}[!ht]
    \centering
    \includegraphics[width=0.8\textwidth]{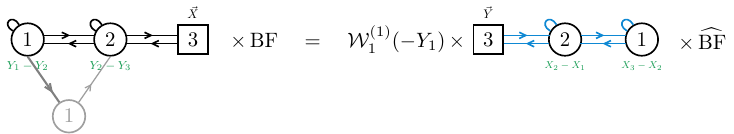}
    \caption{$\Scal$-dualization of the $T[U(3)]$ theory with a gauge vortex loop inserted in $U(1)$, whose SQM couples to the $U(1)$ and $U(2)$ nodes. The dual Wilson loop lands on a node frozen to $Y_1$, and the result is $T[U(3)]$ with a flavor Wilson loop of $U(1)\subset U(3)$. The BF couplings are given in \eqref{eq:BF_TUN} with $N=3$.}
    \label{fig:TU3_loops3}
\end{figure}

More generally, if we consider the $U(p)$ gauge vortex loop where
\begin{itemize}
    \item for $p\leq N-2$, its SQM couples to the $U(p)$ and $U(p+1)$ nodes,
    \item for $p=N-1$, its SQM couples to all the $N$ flavors ($F_1=0$),
\end{itemize}
its dual Wilson loop always lands on a rank-$p$ node frozen by the left end of the quiver to $(Y_1,\dots,Y_p)$. Under $\Scal$-duality it is therefore mapped to a Wilson loop of the flavor subgroup $U(p)\subset U(N)$, in the conjugate representation (see Figure~\ref{fig:TUN_loops_generic}):
\begin{equation}
    \left\langle
    \Vloop_r^{(p)}
    \right\rangle_{T[U(N)]}
    =
    \Wloop_r^{(p)}\big(-\{Y_1,\dots,Y_{p}\}\big)\,
    \Zcal_{T[U(N)]}(\vec{Y};\vec{X};m_A)
    \,.
    \label{eq:TUN_loops_generic}
\end{equation}

\begin{figure}[!ht]
    \centering
    \includegraphics[width=\textwidth]{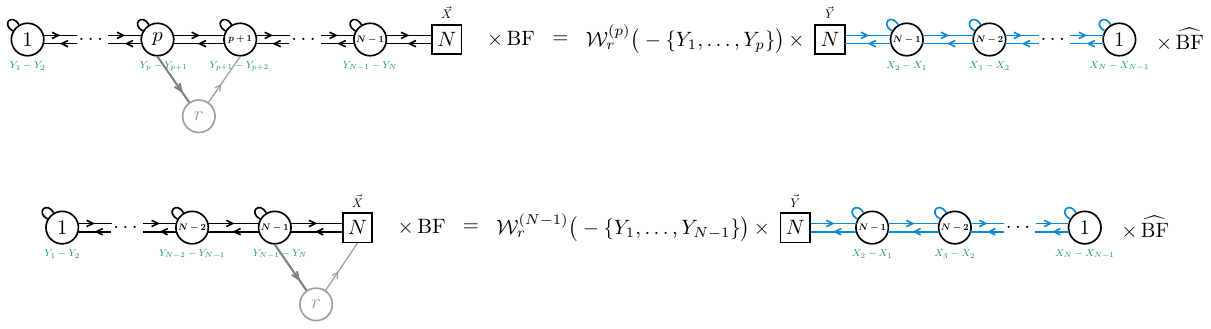}
    \caption{$\Scal$-dual of the $T[U(N)]$ theory with a $U(p)$ gauge vortex loop, with $1\leq p\leq N-1$. 
    At the top (bottom) we show the case $p\leq N-2$ ($p=N-1$).
    In both cases the result is $T[U(N)]$ with a flavor Wilson loop of $U(p)\subset U(N)$ in the conjugate representation, see \eqref{eq:TUN_loops_generic}.
    }
    \label{fig:TUN_loops_generic}
\end{figure}

\subsection{\texorpdfstring{Flavor defects in the $U(N)$ node}{Flavor defects in the U(N) node}}

Lastly, we consider purely flavor $U(N)$ vortex loops in $T[U(N)]$. For these defects the dualization algorithm provides no new information. After block dualization the fugacities $\vec{X}$ become FI parameters of the mirror quiver, so no duality wall carrying $\vec{X}$ is available for the vortex to cross. The mirror map of this defect is then just the crossing relation \eqref{eq:SQCD_flavor_eigenvalue}
with $m_A\to\widehat{m}_A$, namely one of the eigenvalue equations proven in \cite{Bullimore:2014awa}, 
combined with the self-mirror property \eqref{eq:TUN_self_mirror}
of the bulk theory:
\begin{equation}
    \VloopR{r}{N}(\vec{X};m_A)\,
    \Zcal_{T[U(N)]}(\vec{X};\vec{Y};\widehat{m}_A)
    =
    \Wloop_r^{(N)}(\vec{Y})\,
    \Zcal_{T[U(N)]}(\vec{Y};\vec{X};m_A)
    \,.
    \label{eq:TUN_flavor_vortex}
\end{equation}
Choosing the two entries of the partition function to represent the Higgs and Coulomb branch fugacities of the theory, this states that a $U(N)_X$ flavor vortex loop is mapped to a $U(N)_Y$ flavor Wilson loop in the same representation, in the mirror frame where Higgs and Coulomb branches are exchanged and the axial mass is twisted, in agreement with \cite{Assel:2015oxa}. An analogous statement holds for line defects of the emergent topological $U(N)$ symmetry.

\section{\texorpdfstring{\boldmath Loops in $\SLtwoZ$ duality webs}{Loops in SL(2,Z) duality webs}}
\label{sec:SL2Z_webs}
\addtocontents{toc}{\protect\setcounter{tocdepth}{3}}

In Sections~\ref{sec:loops_in_SQCD} and~\ref{sec:loops_in_TUN} we only considered $\Scal$-duality, which exchanges Wilson and vortex loops. We now apply the dualization algorithm to derive how line defects map across $\SLtwoZ$ webs of dualities, for the case of linear and circular quivers with $\Ncal=4$ (enhanced) supersymmetry. In particular, this provides a proof that the expectation values on $S^3_b$ of the line defects involved in each frame of the web match. 

As expected from Section~\ref{subsec:loops_and_dualitywalls}, going around an $\SLtwoZ$ closed orbit not only do we find duality frames\footnote{
We say that frame $Y$ is obtained from frame $X$ by $\Mcal$-dualization if each QFT block $\Bcal$ of $X$ is rewritten as $\Mcal\,\Bcal'\,\Mcal^{-1}$, with $\Bcal'$ a QFT block of $Y$, as in \eqref{eq:conjugation_move}. The 5-brane and 1-brane charges of the two frames are then related by $(p,q)_X=\Mcal\,(p',q')_Y$.
}
where dyon loops appear, but we also show that the starting line defect comes back to itself, providing a consistency check for our earlier results.

\subsection{\texorpdfstring{Linear $\SLtwoZ$ web}{Linear SL(2,Z) web}}
\label{subsec:linear_web}

We consider here a web of $\SLtwoZ$ dualities between linear quivers originating from $U(2)$ SQCD with four flavors, for which the bulk dualization was already worked out in \cite{Comi:2022aqo}. The web comprises 4 frames that we call $A,B,C,D$, related by the transformations: 
\begin{equation}
    \begin{tikzcd}[column sep=3.5em, row sep=2.5em]
        A \arrow[r, "\Scal"] 
        & B \arrow[d, "(\Ttcal)^{-1}"] \\
        D \arrow[u, "\Tcal^{-1}"] 
        & C \arrow[l, "\Scal^{-1}"]
    \end{tikzcd}
    \label{eq:linear_web_chain}
\end{equation}
which close the web because $\Scal\,(\Ttcal)^{-1}\,\Scal^{-1}\,\Tcal^{-1}=\bbone$ by \eqref{eq:SL2Z_operators_matrices}. 
Frames $A$ and $B$ are the SQCD and its mirror dual quiver;
frame $C$ is a Chern-Simons matter quiver with enhanced $\Ncal=4$ supersymmetry in the IR;
frame $D$ is again the starting SQCD, which indeed coincides with frame $A$ since it is self $\Tcal$-dual.

\subsubsection{Starting with a Wilson loop}
\label{subsubsec:linear_web_starting_W}

We first discuss the web in Figure~\ref{fig:web_linear_startW}, where frame $A$ is decorated by a gauge Wilson loop inserted between the first and last two flavors. The line expectation value reads as in \eqref{eq:SQCD_WL_def} with $N=2$ and $F_1=F_2=2$.
\begin{figure}[!ht]
    \centering
    \includegraphics[width=0.9\textwidth]{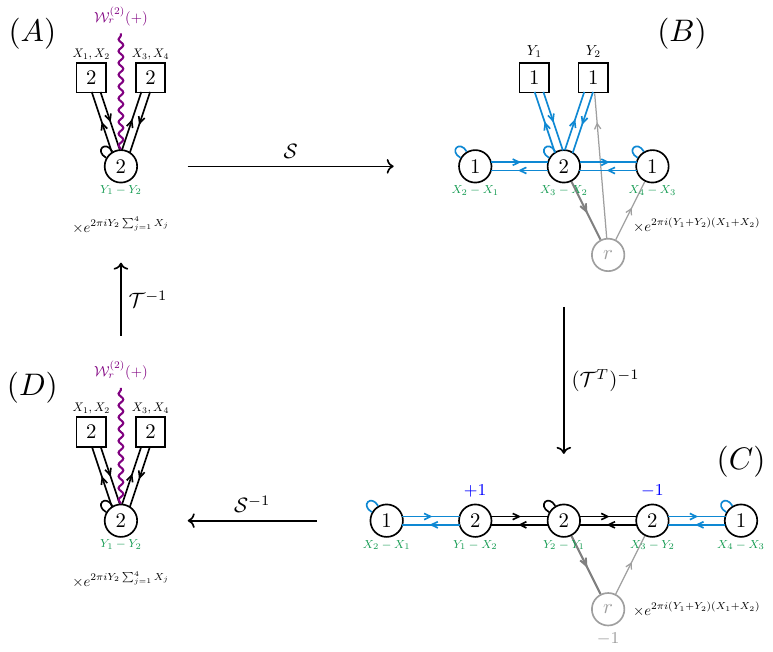}
    \caption{The linear $\SLtwoZ$ duality web with line defects, starting from a Wilson loop in $U(2)$ SQCD with 4 flavors (frame $A$).
    }
    \label{fig:web_linear_startW}
\end{figure}
\paragraph{From frame $A$ to $B$.}
The $\Scal$-dualization of frame $A$ in the presence of the Wilson loop was already computed in Section~\ref{subsec:WL_in_SQCD}: the expectation value matches that of a gauge vortex loop (recall Figure~\ref{fig:SQCD_balanced_WL_result}). 
In the hopping configuration where the vortex difference operator acts rightwards, frame $B$ reads
\begin{align}
    &
    \left\langle
    \Vloop_r^{(2)}
    \right\rangle_B
    =
    e^{2\pi i (Y_1+Y_2)(X_1+X_2)}
    \nonumber\\
    &\qquad\qquad\quad\times
    \Zcal_{\Bcal_{(+1,0)}}^{(0,1)}(\vec{Z}^{(0)};\vec{Z}^{(1)};X_1;\widehat{m}_A)
    \Delta_{1}(\vec{Z}^{(1)};\widehat{m}_A)
    \nonumber\\
    &\qquad\qquad\quad\times
    \Zcal_{\Bcal_{(+1,0)}}^{(1,2)}(\vec{Z}^{(1)};\vec{Z}^{(2)};X_2;\widehat{m}_A)
    \Delta_{2}(\vec{Z}^{(2)};\widehat{m}_A)
    \nonumber\\
    &\qquad\qquad\quad\times
    \Zcal_{\Bcal_{(0,+1)}}^{(2,2)}(\vec{Z}^{(2)};\vec{U}^{(1)};Y_1;\widehat{m}_A)
    \Delta_{2}(\vec{U}^{(1)};\widehat{m}_A)
    \VloopR{r}{2}(\vec{U}^{(1)};\widehat{m}_A)
    \nonumber\\
    &\qquad\qquad\quad\times
    \Zcal_{\Bcal_{(0,+1)}}^{(2,2)}(\vec{U}^{(1)};\vec{U}^{(2)};Y_2;\widehat{m}_A)
    \Delta_{2}(\vec{U}^{(2)};\widehat{m}_A)
    \nonumber\\
    &\qquad\qquad\quad\times
    \Zcal_{\Bcal_{(+1,0)}}^{(2,1)}(\vec{U}^{(2)};\vec{Z}^{(3)};X_3;\widehat{m}_A)
    \Delta_{1}(\vec{Z}^{(3)};\widehat{m}_A)
    \nonumber\\
    &\qquad\qquad\quad\times
    \Zcal_{\Bcal_{(+1,0)}}^{(1,0)}(\vec{Z}^{(3)};\vec{Z}^{(4)};X_4;\widehat{m}_A)
    \,.
    \label{eq:LinearWeb_theoryB_withVortex_PF}
\end{align}

In light of the discussion below \eqref{eq:pairing}, the vortex acts through the flavor block $\widehat{\Bcal}_{(0,1)}$ on the bifundamental block $\widehat{\Bcal}_{(1,0)}$, whose charge is parallel to that of the vortex, so that their pairing vanishes. The defect SQM coupled to the bulk, namely \eqref{eq:SQM_index_vortex_1dN=4} with $m_A\to\widehat{m}_A$ since the blocks are twisted, therefore carries zero CS level and exhibits manifest 1d $\Ncal=4$ supersymmetry.

\paragraph{From frame $B$ to $C$.}

To perform the $(\Ttcal)^{-1}$-dualization of frame $B$, we need to invert the basic duality moves \eqref{eq:Ttdualisation_B10_TB10} and \eqref{eq:Ttdualisation_B11_TB01}. This can be done in general using the flip-flip duality \cite{Aprile:2018oau} of the $T[U(N)]$ theory, which also twists the duality walls involved. 
Upon doing so, the twisted bifundamental blocks are left invariant, while the twisted flavor blocks are mapped to untwisted $\Bcal_{(1,1)}$ blocks: schematically we have $\widehat{\Bcal}_{(0,1)}=(\Ttcal)^{-1}\,\Bcal_{(1,1)}\,\Ttcal$.
After decomposing theory $B$ in QFT blocks and applying $(\Ttcal)^{-1}$-dualization, in the proximity of the defect we find
\begin{align}
    [\,\dots]
    &\times
    \Zcal_{\Bcal_{(+1,+1)}}^{(2,2)}(\vec{Z}^{(\ell)};\vec{Z}^{(\ell+1)};Y_1;m_A)
    \Delta_{2}(\vec{Z}^{(\ell+1)})
    \Zcal_{\Ttcal}^{(2,2)}(\vec{Z}^{(\ell+1)};\vec{Z}^{(\ell+2)};\widehat{m}_A)
    \Delta_{2}(\vec{Z}^{(\ell+2)};\widehat{m}_A)
    \nonumber\\
    &\times
    \VloopR{r}{2}(\vec{Z}^{(\ell+2)};\widehat{m}_A)
    \Zcal_{(\Ttcal)^{-1}}^{(2,2)}(\vec{Z}^{(\ell+2)};\vec{Z}^{(\ell+3)};\widehat{m}_A)
    \Delta_{2}(\vec{Z}^{(\ell+3)})
    \Zcal_{\Bcal_{(+1,+1)}}^{(2,2)}(\vec{Z}^{(\ell+3)};\vec{Z}^{(\ell+4)};Y_2;m_A)
    \nonumber\\
    &\times
    [\,\dots]
    \,.
\end{align}
The dual defect is then obtained by the usual steps:
\begin{enumerate}
    \item by \eqref{subeq:VortexTt_TtVortex} (with $m_A\to\widehat{m}_A$), the vortex crosses the $(\Ttcal)^{-1}$-wall as $\VloopL{r}{2}(-\vec{Z}^{(\ell+3)};\widehat{m}_A)$;
    \item the two walls fuse into a twisted Identity-wall, whose $\Delta_2(\vec{Z};\widehat{m}_A)^{-1}$ factor untwists the vortex via \eqref{eq:conjugation-property-adjoint} and completes the $\Ncal=4$ measure of the central node;
    \item hopping duality \eqref{eq:hopping_dyon} makes the operator act on the right.
\end{enumerate}
The result is the untwisted vortex $\VloopR{r}{2}(\vec{Z};m_A)$ acting on the right $\Bcal_{(1,1)}$ block. 
Frame $C$ thus reads
\begin{align}
    \left\langle
    \Vloop_r^{(2)}
    \right\rangle_C
    &=
    e^{2\pi i (Y_1+Y_2)(X_1+X_2)}
    \nonumber\\
    &\quad\times
    \Zcal_{\Bcal_{(+1,0)}}^{(0,1)}(\vec{Z}^{(0)};\vec{Z}^{(1)};X_1;\widehat{m}_A)
    \Delta_{1}(\vec{Z}^{(1)};\widehat{m}_A)
    \nonumber\\
    &\quad\times
    \Zcal_{\Bcal_{(+1,0)}}^{(1,2)}(\vec{Z}^{(1)};\vec{Z}^{(2)};X_2;\widehat{m}_A)
    \Delta_{2}(\vec{Z}^{(2)})
    \nonumber\\
    &\quad\times
    \Zcal_{\Bcal_{(+1,+1)}}^{(2,2)}(\vec{Z}^{(2)};\vec{Z}^{(3)};Y_1;m_A)
    \Delta_{2}(\vec{Z}^{(3)};m_A)
    \VloopR{r}{2}(\vec{Z}^{(3)};m_A)
    \nonumber\\
    &\quad\times
    \Zcal_{\Bcal_{(+1,+1)}}^{(2,2)}(\vec{Z}^{(3)};\vec{Z}^{(4)};Y_2;m_A)
    \Delta_{2}(\vec{Z}^{(4)})
    \nonumber\\
    &\quad\times
    \Zcal_{\Bcal_{(+1,0)}}^{(2,1)}(\vec{Z}^{(4)};\vec{Z}^{(5)};X_3;\widehat{m}_A)
    \Delta_{1}(\vec{Z}^{(5)};\widehat{m}_A)
    \nonumber\\
    &\quad\times
    \Zcal_{\Bcal_{(+1,0)}}^{(1,0)}(\vec{Z}^{(5)};\vec{Z}^{(6)};X_4;\widehat{m}_A)
    \,.
    \label{eq:LinearWeb_theoryC_withVortex_PF}
\end{align}
Gluing these blocks, note that the gauge nodes with fugacities $\vec{Z}^{(2)}$ and $\vec{Z}^{(4)}$ obtain non-zero CS level, and carry only the $\Ncal=2$ vector multiplet with no adjoint. 
The $(\Ttcal)^{-1}$-dualization thus maps the vortex loop of charge $(1,0)$ in frame $B$ into a vortex loop of charge $(1,0)$ in frame $C$, as dictated by the $\SLtwoZ$ action on the 1-brane charges: $(1,0)=(\Ttcal)^{-1}(1,0)$. This proves their expectation values exactly match.

The coupled 1d/3d description of this vortex line in frame $C$ features a defect theory with manifest 1d $\Ncal=2$ supersymmetry only, instead of $\Ncal=4$. As explained below \eqref{eq:pairing}, the CS level of the defect theory is not fixed by the bulk theory, nor by the charge of the line alone, but by the pairing between the charge of the line and that of the block on which it acts, here $-\langle(1,0),(1,1)\rangle=-1$. We can explicitly see the 1d $\Ncal=2$ SQM index arising in this frame by applying \eqref{eq:dyon_on_B1q}, which in this case reads
\begin{align}
    \VloopR{r}{2}(\vec{Z};m_A)\,
    \Zcal_{\Bcal_{(1,1)}}^{(2,2)}(\vec{Z};\vec{Z}';Y_2;m_A)
    &=
    e^{-\pi i\sum_{j}(Z_j^2-Z_j'^2)}\,
    \DloopR{r,(1,-1)}{2}(\vec{Z};m_A)\,
    \Zcal_{\Bcal_{(1,0)}}^{(2,2)}(\vec{Z};\vec{Z}';Y_2;m_A)
    \nonumber\\
    &=
    \Zcal_{\Bcal_{(1,1)}}^{(2,2)}(\vec{Z};\vec{Z}';Y_2;m_A)\,
    \Ical_{\text{1d}}^{(-1)}(\vec{Z};\vec{Z}';m_A;r)
    \,,
    \label{eq:LinearWeb_theoryC_withVortex_SQM}
\end{align}
where in the second step we used \eqref{eq:DL_difference_operator_SQM_equivalence}. 
The resulting 1d/3d coupled system, with a 1d $\Ncal=2$ SQM at CS level $-1$, is shown at the bottom-right corner of Figure~\ref{fig:web_linear_startW}. 
Since this defect is dual to the vortex line in frame $B$, where both the bulk and the defect theory have manifest $\Ncal=4$ supersymmetry, we expect supersymmetry enhancement to $\Ncal=4$ in the IR not only in the 3d bulk theory of frame $C$, but also in the full coupled 1d/3d system.

\paragraph{From frame $C$ to $D$.}
Performing $\Scal^{-1}$-dualization amounts to transforming the blocks of frame $C$ as:
\begin{itemize}
    \item $\Bcal_{(1,1)}=\Scal^{-1}\Bcal_{(-1,1)}\,\Scal$, obtained inverting \eqref{eq:Sdualisation_B11_SB11};
    \item $\widehat{\Bcal}_{(1,0)}=\Scal^{-1}\Bcal_{(0,1)}\,\Scal$, obtained inverting \eqref{eq:Sdualisation_B01_SB10}.
\end{itemize}
Around the defect we find the combination $\Scal\,\Vloop\,\Scal^{-1}$, all with untwisted axial mass. By \eqref{subeq:loops_on_S_Wentry2}, $\VloopR{r}{2}(\vec{Z};m_A)$ crosses the $\Scal^{-1}$-wall turning into the Wilson loop $\Wloop_r^{(2)}(\vec{Z}')$, consistently with $(1,0)=\Scal^{-1}(0,1)$. After fusing the walls, the Wilson loop is evaluated on the central $U(2)$ node. 
This yields frame $D$
\begin{align}
    \left\langle
    \Wloop_r^{(2)}
    \right\rangle_D
    &=
    e^{2\pi i Y_2 \sum_{a=1}^{4} X_a}
    \nonumber\\
    &\quad\times
    \Zcal_{\Bcal_{(-1,+1)}}^{(0,2)}(\vec{Z}^{(0)};\vec{Z}^{(1)};Y_1;m_A)
    \Delta_{2}(\vec{Z}^{(1)};m_A) 
    \nonumber\\
    &\quad\times
    \Zcal_{\Bcal_{(0,+1)}}^{(2,2)}(\vec{Z}^{(1)};\vec{Z}^{(2)};X_1;m_A)
    \Delta_{2}(\vec{Z}^{(2)};m_A) 
    \nonumber\\
    &\quad\times
    \Zcal_{\Bcal_{(0,+1)}}^{(2,2)}(\vec{Z}^{(2)};\vec{Z}^{(3)};X_2;m_A)
    \Delta_{2}(\vec{Z}^{(3)};m_A)   
    \Wloop_{r}^{(2)}(\vec{Z}^{(3)})
    \nonumber\\
    &\quad\times
    \Zcal_{\Bcal_{(0,+1)}}^{(2,2)}(\vec{Z}^{(3)};\vec{Z}^{(4)};X_3;m_A)
    \Delta_{2}(\vec{Z}^{(4)};m_A) 
    \nonumber\\
    &\quad\times
    \Zcal_{\Bcal_{(0,+1)}}^{(2,2)}(\vec{Z}^{(4)};\vec{Z}^{(5)};X_4;m_A)
    \Delta_{2}(\vec{Z}^{(5)};m_A)
    \nonumber\\
    &\quad\times
    \Zcal_{\Bcal_{(-1,+1)}}^{(2,0)}(\vec{Z}^{(5)};\vec{Z}^{(6)};Y_2;m_A)
    \,.
    \label{eq:LinearWeb_theoryD_withWilson_PF}
\end{align}
Note that the CS levels induced on the gauge node by the two outermost blocks of \eqref{eq:LinearWeb_theoryD_withWilson_PF} are $+1$ and $-1$, and cancel, so that frame $D$ is again $U(2)$ SQCD with four untwisted hypermultiplets. 

\paragraph{From frame $D$ to $A$.}
The $\Tcal^{-1}$-dualization of $D$ into $A$ proceeds as follows:
\begin{itemize}
    \item $\Bcal_{(-1,1)}=\Tcal^{-1}\Bcal_{(-1,0)}\,\Tcal$, by the inverse of \eqref{eq:Tdualisation_B10_TB11};
    \item the $\Bcal_{(0,1)}$ flavor blocks are invariant, by \eqref{eq:Tdualisation_B01_TB01};
    \item around the defect, $\Tcal\,\Wloop\,\Tcal^{-1}$ collapses to the same Wilson loop, since the latter is transparent to $\Tcal$-walls \eqref{subeq:WT_TW}, cf.~\eqref{eq:Tdualisation_Wilson}.
\end{itemize}
We thus recover frame $A$ with a gauge Wilson loop, which closes the web of Figure~\ref{fig:web_linear_startW}.

\subsubsection{Starting with a vortex loop}
\label{subsubsec:linear_web_starting_V}

We now examine the web in Figure~\ref{fig:web_linear_startV}, where frame $A$ is decorated by a gauge vortex loop whose SQM couples to the $U(2)$ node and to the last two flavors, \ie \eqref{eq:SQCD_VL_def} with $N=2$ and $F_1=F_2=2$. The bulk frames are those of Section~\ref{subsubsec:linear_web_starting_W}, so we only discuss the effect of the duality moves around the defect. Using the difference operator realization, frame $A$ reads
\begin{align}
    [\,\dots]
    &\times
    \VloopR{r}{2}(\vec{Z}^{(3)};m_A)
    \Zcal_{\Bcal_{(0,+1)}}^{(2,2)}(\vec{Z}^{(3)};\vec{Z}^{(4)};X_3;m_A)
    \Delta_{2}(\vec{Z}^{(4)};m_A) 
    \nonumber\\
    &\times
    \Zcal_{\Bcal_{(0,+1)}}^{(2,2)}(\vec{Z}^{(4)};\vec{Z}^{(5)};X_4;m_A)
    \Delta_{2}(\vec{Z}^{(5)};m_A) 
    \Zcal_{\Bcal_{(-1,0)}}^{(2,0)}(\vec{Z}^{(5)};\vec{Z}^{(6)};Y_2;m_A)
    \,.
    \label{eq:LinearWeb_theoryA_withVortex_PF}
\end{align}

\begin{figure}[!ht]
    \centering
    \includegraphics[width=0.9\textwidth]{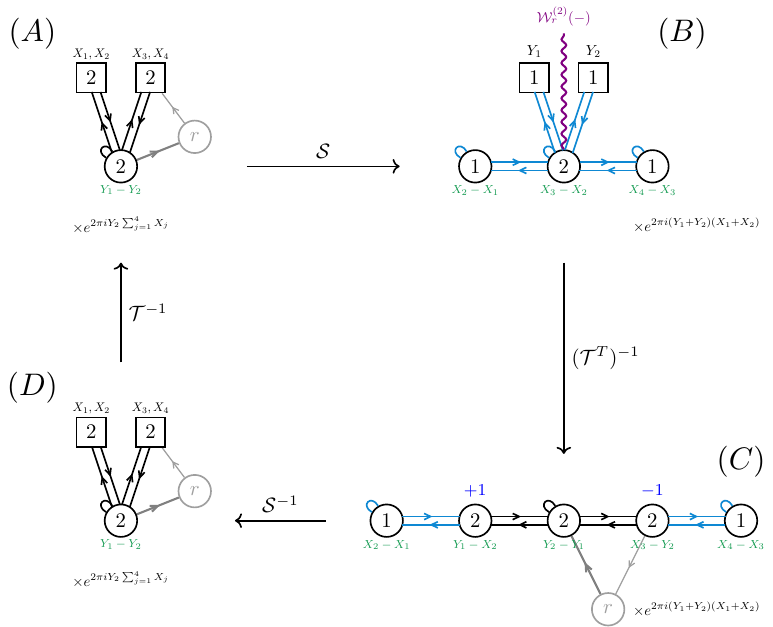}
    \caption{The linear $\SLtwoZ$ duality web with line defects, starting from a vortex loop in $U(2)$ SQCD with 4 flavors (frame $A$).
    }
    \label{fig:web_linear_startV}
\end{figure}

\paragraph{From frame $A$ to $B$.}
This is the balanced case of Section~\ref{subsec:VL_in_SQCD} with $N=2$. By \eqref{subeq:loops_on_S_Wentry2}, the vortex is mapped to a gauge Wilson loop in the conjugate representation on the central node
\begin{align}
    [\,\dots]
    &\times
    \Wloop_{r}^{(2)}(-\vec{U}^{(1)})  
    \Zcal_{\Bcal_{(0,+1)}}^{(2,2)}(\vec{U}^{(1)};\vec{U}^{(2)};Y_2;\widehat{m}_A)
    \Delta_{2}(\vec{U}^{(2)};\widehat{m}_A)
    \nonumber\\
    &\times
    \Zcal_{\Bcal_{(+1,0)}}^{(2,1)}(\vec{U}^{(2)};\vec{Z}^{(3)};X_3;\widehat{m}_A)
    \Delta_{1}(\vec{Z}^{(3)};\widehat{m}_A)
    \Zcal_{\Bcal_{(+1,0)}}^{(1,0)}(\vec{Z}^{(3)};\vec{Z}^{(4)};X_4;\widehat{m}_A)
    \,.
\end{align}

\paragraph{From frame $B$ to $C$.}
After the $(\Ttcal)^{-1}$-dualization, the Wilson loop sits between twisted $\Ttcal$- and $(\Ttcal)^{-1}$-walls. By \eqref{subeq:WTt_DtW}, leveraging the fact that the walls are invariant under $\vec{X}\to -\vec{X}$ and $\vec{Y}\to-\vec{Y}$, we get
\begin{equation}
    \Wloop_r^{(N)}(-\vec{X})
    \Zcal_{(\Ttcal)^{-1}}^{(N,N)}(\vec{X};\vec{Y};\widehat{m}_A)
    =
    \Zcal_{(\Ttcal)^{-1}}^{(N,N)}(\vec{X};\vec{Y};\widehat{m}_A)
    \DloopL{r,(1,-1)}{N}(\vec{Y};\widehat{m}_A) 
    \,.
    \label{eq:LinearWeb_startV_WtoD_equation}
\end{equation}
The blocks and walls involved in the bulk are the same as in the $B\to C$ step of Section~\ref{subsubsec:linear_web_starting_W}, hence the remaining steps coincide with steps 2 and 3 there, with the vortex replaced by the dyon.
Frame $C$ then contains
\begin{align}
    [\,\dots]
    &\times
    \DloopR{r,(1,1)}{2}(-\vec{Z}^{(3)};m_A)
    \Zcal_{\Bcal_{(+1,+1)}}^{(2,2)}(\vec{Z}^{(3)};\vec{Z}^{(4)};Y_2;m_A)
    \Delta_{2}(\vec{Z}^{(4)})
    \nonumber\\
    &\times
    \Zcal_{\Bcal_{(+1,0)}}^{(2,1)}(\vec{Z}^{(4)};\vec{Z}^{(5)};X_3;\widehat{m}_A)
    \Delta_{1}(\vec{Z}^{(5)};\widehat{m}_A)
    \Zcal_{\Bcal_{(+1,0)}}^{(1,0)}(\vec{Z}^{(5)};\vec{Z}^{(6)};X_4;\widehat{m}_A)
    \,,
    \label{eq:LinearWeb_theoryC_withDyon_PF}
\end{align}
namely a dyon loop of charge $(-1,-1)$, in agreement with $(0,-1)=(\Ttcal)^{-1}(-1,-1)$ and \eqref{eq:WL_VL_DL_charges_map}.
As for frame $C$ of Section~\ref{subsubsec:linear_web_starting_W}, we have a difference operator acting on a $\Bcal_{(1,1)}$ block. 

Since the dyon charge $(-1,-1)$ is parallel to the 5-brane charge of the $\Bcal_{(1,1)}$ block on which the defect operator acts, their pairing vanishes and the CS level of the corresponding SQM is zero, so that the defect theory possesses $\Ncal=4$ supersymmetry. This can also be seen explicitly from the analogue of \eqref{eq:dyon_on_B1q},
\begin{align}
    \DloopR{r,(1,1)}{2}(-\vec{Z};m_A)\,
    \Zcal_{\Bcal_{(1,1)}}^{(2,2)}(\vec{Z};\vec{Z}';Y_2;m_A)
    &=
    e^{-\pi i\sum_{j}(Z_j^2-Z_j'^2)}\,
    \VloopR{r}{2}(-\vec{Z};m_A)\,
    \Zcal_{\Bcal_{(1,0)}}^{(2,2)}(\vec{Z};\vec{Z}';Y_2;m_A)
    \nonumber\\
    &=
    \Zcal_{\Bcal_{(1,1)}}^{(2,2)}(\vec{Z};\vec{Z}';Y_2;m_A)\,
    \Ical_{\text{1d}}(\vec{Z};\vec{Z}';m_A;r)
    \,,
    \label{eq:LinearWeb_theoryC_withDyon_SQM}
\end{align}
where in the second step we used \eqref{negV}.
Using the difference operator/coupled system correspondence in Section~\ref{subsubsubsec:VortexLoop_as_diff_operators}, we see the dyon line defect is realized in frame $C$ by a 1d $\Ncal=4$ SQM with residues at the fundamentals, coupled to the hypermultiplet as in the bottom-right corner of Figure~\ref{fig:web_linear_startV}.

\paragraph{From frame $C$ to $D$.}
After the $\Scal^{-1}$-dualization, the dyon sits between an $\Scal$- and an $\Scal^{-1}$-wall. By \eqref{subeq:DS_SD_refl}, it crosses the $\Scal^{-1}$-wall as $\DloopL{r,(1,1)}{2}(-\vec{Z};m_A)$. We then fuse the walls and use hopping duality, which yields
\begin{align}
    [\,\dots]
    &\times
    \DloopR{r,(1,-1)}{2}(\vec{Z}^{(3)};m_A)
    \Zcal_{\Bcal_{(0,+1)}}^{(2,2)}(\vec{Z}^{(3)};\vec{Z}^{(4)};X_3;m_A)
    \Delta_{2}(\vec{Z}^{(4)};m_A) 
    \nonumber\\
    &\times
    \Zcal_{\Bcal_{(0,+1)}}^{(2,2)}(\vec{Z}^{(4)};\vec{Z}^{(5)};X_4;m_A)
    \Delta_{2}(\vec{Z}^{(5)};m_A) 
    \Zcal_{\Bcal_{(-1,+1)}}^{(2,0)}(\vec{Z}^{(5)};\vec{Z}^{(6)};Y_2;m_A)
    \,,
    \label{eq:LinearWeb_theoryD_withDyon_PF}
\end{align}
namely a gauge dyon loop of charge $(1,-1)=\Scal\,(-1,-1)$ in frame $D$.
Note that by the Identity-walls of the flavor blocks in \eqref{eq:LinearWeb_theoryD_withDyon_PF}, the dyon operator also acts on the rightmost block $\Bcal_{(-1,1)}$. Via considerations similar to the ones made around \eqref{eq:LinearWeb_theoryC_withVortex_SQM} and \eqref{eq:LinearWeb_theoryC_withDyon_SQM}, we find that the corresponding defect theory is realized by the same 1d $\Ncal=4$ SQM as in frame $A$.

\paragraph{From frame $D$ to $A$.}
After the $\Tcal^{-1}$-dualization, the dyon sits between a $\Tcal$- and a $\Tcal^{-1}$-wall. By \eqref{subeq:DT_TV}, $\DloopR{r,(1,-1)}{2}(\vec{Z};m_A)$ crosses the $\Tcal^{-1}$-wall turning into the vortex $\VloopL{r}{2}(-\vec{Z};m_A)$. Fusing the walls and using hopping we recover the vortex loop \eqref{eq:LinearWeb_theoryA_withVortex_PF} of frame $A$, as expected from $(1,-1)=\Tcal^{-1}(1,0)$.

\subsection{\texorpdfstring{Circular $\SLtwoZ$ web}{Circular SL(2,Z) web}}
\label{subsec:circular_web}

We now turn to examine the line defect map in a circular $\SLtwoZ$ web involving an ABJM-like quiver, for which the bulk dualizations were already established in \cite{Comi:2026lcj} using the dualization algorithm for circular quivers, see Appendix~\ref{app:algorithm_circular}. This web is a triality between three frames related by: 
\begin{equation}
    \begin{tikzcd}[column sep=1.5em, row sep=2.5em]
        A \arrow[rr, "\Scal"] \arrow[dr, "\Ttcal"'] 
        & & B \\
        & C \arrow[ur, "\Scal\Tcal"'] &
    \end{tikzcd}
    \label{eq:circular_web_chain}
\end{equation}
which close the web since $\Ttcal\Scal\Tcal=\Scal$ by \eqref{eq:propr_Swall} and \eqref{eq:def_Tt_as_operator}.
Frame $A$ is a circular quiver with three $U(N)$ gauge nodes, each with one fundamental hypermultiplet of fugacity $X_a$, FI parameters $Y_a-Y_{a+1}$, baryonic mass $B$\footnote{
This should not be confused with frame $B$; the distinction will be clear from the context.
} and diagonal FI parameter $E$. The latter two are encoded in the $\Bcal_{\text{bar}}$ and $\Bcal_{\text{top}}$ blocks (see Appendix~\ref{app:algorithm_circular}). Frames $B$ and $C$ are the $\Scal$- and $\Ttcal$-duals of frame $A$.
We  follow the triality with the insertion of a Wilson loop in frame $A$.

\subsubsection{Starting with a Wilson loop}
\label{subsubsec:circular_web_starting_W}

Consider the web in Figure~\ref{fig:web_circular_startW}. We consider a Wilson loop inserted in the gauge node $\vec{Z}^{(1)}$ of frame $A$, which reads
\begin{align}
	& 
    \left\langle
    \Wloop_r^{(N)}
    \right\rangle_A
    =
    \Zcal_{A}(\vec{X};\vec{Y};B;E;m_A;N)\Big|_{\Wloop_r^{(N)}}
    =
	\prod_{j=1}^{3}\prod_{k=j+1}^{3}e^{2\pi i X_j Y_k}
    \nonumber\\
    &\quad\times
    \Zcal_{\Bcal_{(0,1)}}^{(N,N)}(\vec{Z}^{(3)};\vec{V}^{(1)};X_3;m_A)
    \Delta_{N}(\vec{V}^{(1)};m_A)
    \Zcal_{\Bcal_{\text{top}}}^{(N,N)}(\vec{V}^{(1)};\vec{V}^{(2)};m_A;E) 
    \Delta_{N}(\vec{V}^{(2)};m_A)
    \nonumber\\
    &\quad\times
    \Zcal_{\Bcal_{\text{bar}}}^{(N,N)}(\vec{V}^{(2)};\smash[t]{\vec{\widetilde{Z}}}^{(3)};m_A;B) 
    \Delta_{N}(\smash[t]{\vec{\widetilde{Z}}}^{(3)};m_A)
    \Zcal_{\Bcal_{(-1,0)}}^{(N,N)}(\smash[t]{\vec{\widetilde{Z}}}^{(3)};\vec{Z}^{(1)};Y_1;m_A)
    \Delta_{N}(\vec{Z}^{(1)};m_A)
    \nonumber\\
    &\quad\times
    \Wloop_r^{(N)}(\vec{Z}^{(1)})
    \nonumber\\
    &\quad\times
    \Zcal_{\Bcal_{(0,1)}}^{(N,N)}(\vec{Z}^{(1)};\smash[t]{\vec{\widetilde{Z}}}^{(1)};X_1;m_A)
    \Delta_{N}(\smash[t]{\vec{\widetilde{Z}}}^{(1)};m_A)
    \Zcal_{\Bcal_{(-1,0)}}^{(N,N)}(\smash[t]{\vec{\widetilde{Z}}}^{(1)};\vec{Z}^{(2)};Y_2;m_A)
    \Delta_{N}(\vec{Z}^{(2)};m_A)
    \nonumber\\
    &\quad\times
    \Zcal_{\Bcal_{(0,1)}}^{(N,N)}(\vec{Z}^{(2)};\smash[t]{\vec{\widetilde{Z}}}^{(2)};X_2;m_A)
    \Delta_{N}(\smash[t]{\vec{\widetilde{Z}}}^{(2)};m_A)
    \Zcal_{\Bcal_{(-1,0)}}^{(N,N)}(\smash[t]{\vec{\widetilde{Z}}}^{(2)};\vec{Z}^{(3)};Y_3;m_A)
    \Delta_{N}(\vec{Z}^{(3)};m_A)
    \,.
    \label{eq:CircularWeb_theoryA_withWilson_PF}
\end{align}

\begin{figure}[!ht]
    \centering
    \includegraphics[width=0.9\textwidth]{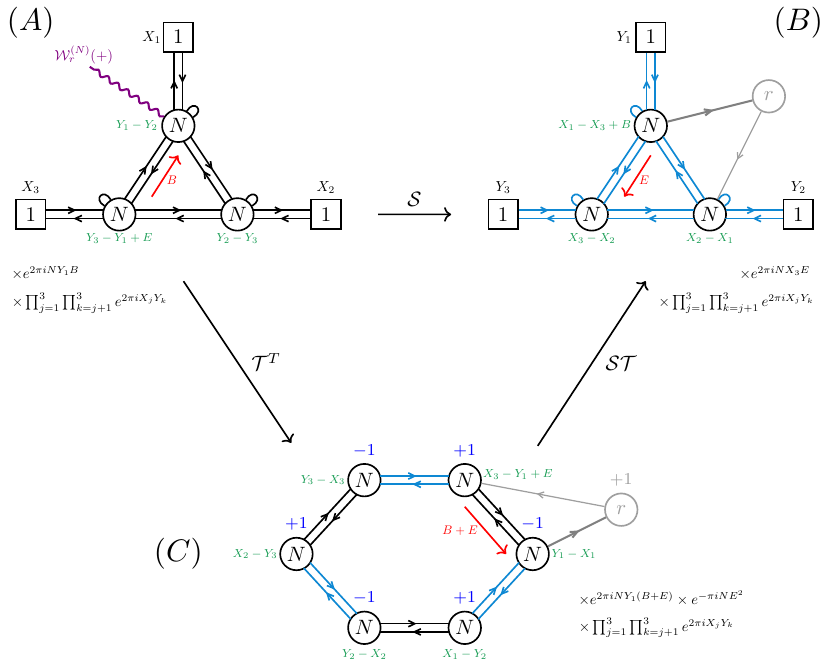}
    \caption{The circular $\SLtwoZ$ duality web with line defects, starting from a Wilson loop in frame $A$.}
    \label{fig:web_circular_startW}
\end{figure}

\paragraph{From frame $A$ to $B$.}
The QFT blocks of frame $A$ are $\Scal$-dualized as follows:
\begin{itemize}
    \item $\Bcal_{(-1,0)}$ and $\Bcal_{(0,+1)}$ blocks by \eqref{eq:Sdualisation_B10_SB01} and \eqref{eq:Sdualisation_B01_SB10};
    \item $\Bcal_{\text{bar}}$ and $\Bcal_{\text{top}}$ blocks by \eqref{eq:Bbar_Sdualized} and \eqref{eq:Btop_Sdualized}.
\end{itemize}
Around the defect we find the combination $\Scal^{-1}\,\Wloop\,\Scal$, where we can bring the Wilson loop past the wall turning it into a vortex, by \eqref{subeq:loops_on_S_Wentry2}. Following the steps we already illustrated several times, we thus end up with a vortex loop expectation value in the mirror bulk theory, which in the proximity of the defect reads
\begin{align}
    [\,\dots]
    &\times 
    \VloopR{r}{N}(\vec{Z}^{(1)};\widehat{m}_A)
    \nonumber\\
    &\times
    \Zcal_{\Bcal_{(1,0)}}^{(N,N)}(\vec{Z}^{(1)};\smash[t]{\vec{\widetilde{Z}}}^{(2)};X_1;\widehat{m}_A)
    \Delta_{N}(\smash[t]{\vec{\widetilde{Z}}}^{(2)};\widehat{m}_A)
    \Zcal_{\Bcal_{(0,1)}}^{(N,N)}(\smash[t]{\vec{\widetilde{Z}}}^{(2)};\vec{Z}^{(2)};Y_2;\widehat{m}_A)
    \Delta_{N}(\vec{Z}^{(2)};\widehat{m}_A)
    \nonumber\\
    &\times 
    \Zcal_{\Bcal_{(1,0)}}^{(N,N)}(\vec{Z}^{(2)};\smash[t]{\vec{\widetilde{Z}}}^{(3)};X_2;\widehat{m}_A) 
    \Delta_{N}(\smash[t]{\vec{\widetilde{Z}}}^{(3)};\widehat{m}_A)
    \Zcal_{\Bcal_{(0,1)}}^{(N,N)}(\smash[t]{\vec{\widetilde{Z}}}^{(3)};\vec{Z}^{(3)};Y_3;\widehat{m}_A)
    \Delta_{N}(\vec{Z}^{(3)};\widehat{m}_A)    
    \,.
    \label{eq:CircularWeb_theoryB_withVortex_PF}
\end{align}

In light of the discussion below \eqref{eq:pairing}, the vortex acts on the bifundamental block $\widehat{\Bcal}_{(1,0)}$, whose charge is parallel to that of the vortex, so that their pairing vanishes and the defect theory has zero CS level. The associated 1d $\Ncal=4$ SQM, namely \eqref{eq:SQM_index_vortex_1dN=4} with $m_A\to\widehat{m}_A$ since the block is twisted, is shown at the top-right corner of Figure~\ref{fig:web_circular_startW}.

\paragraph{From frame $A$ to $C$.}
The blocks are $\Ttcal$-dualized as follows:
\begin{itemize}
    \item the $\Bcal_{(-1,0)}$ blocks are invariant, by \eqref{eq:Ttdualisation_B10_TB10};
    \item the $\Bcal_{(0,+1)}$ blocks are mapped to twisted $\widehat{\Bcal}_{(-1,+1)}$ blocks, by \eqref{eq:Ttdualisation_B01_TB11};
    \item $\Bcal_{\text{bar}}$ and $\Bcal_{\text{top}}$ are dualized as in \eqref{eq:Bbar_Ttdualized} and \eqref{eq:Btop_Ttdualized}.
\end{itemize}
Close to the Wilson loop we find the structure $(\Ttcal)^{-1}\,\Wloop\,\Ttcal$ allowing us to trade the Wilson loop for a dyon loop of charge $(-1,1)=(\Ttcal)^{-1}(0,1)$, see \eqref{eq:WL_VL_DL_charges_map}. 
Upon fusing the duality walls, we see that no $\Ncal=4$ integration measure is left, the gluing between blocks being realized only via $\Ncal=2$ vector multiplet measures. We thus obtain the expectation value of the dyon in an ABJM-like quiver theory, whose expression contains
\begin{align}
	[\,\dots]
    &\times
    \Zcal_{\Bcal_{(-1,0)}}^{(N,N)}(\vec{Z}^{(1)};\vec{Z}^{(2)};Y_1;m_A)
    \DloopL{r,(1,1)}{N}(\vec{Z}^{(2)};m_A)
    \Delta_{N}(\vec{Z}^{(2)})
    \nonumber\\
    &\times
    \Zcal_{\Bcal_{(-1,1)}}^{(N,N)}(\vec{Z}^{(2)};\vec{Z}^{(3)};X_1;\widehat{m}_A)
    \Delta_{N}(\vec{Z}^{(3)})
    \Zcal_{\Bcal_{(-1,0)}}^{(N,N)}(\vec{Z}^{(3)};\vec{Z}^{(4)};Y_2;m_A)
    \Delta_{N}(\vec{Z}^{(4)})
    \nonumber\\
    &\times
    \Zcal_{\Bcal_{(-1,1)}}^{(N,N)}(\vec{Z}^{(4)};\vec{Z}^{(5)};X_2;\widehat{m}_A)
    \Delta_{N}(\vec{Z}^{(5)})
    \Zcal_{\Bcal_{(-1,0)}}^{(N,N)}(\vec{Z}^{(5)};\vec{Z}^{(6)};Y_3;m_A)
    \Delta_{N}(\vec{Z}^{(6)})
    \,.
    \label{eq:CircularWeb_theoryC_withDyon_PF}
\end{align}
Note that, upon gluing, the gauge nodes carry alternating CS level $\pm1$.

In frame $B$ the defect is a vortex acting on a $\widehat{\Bcal}_{(1,0)}$ block, with vanishing pairing: in both frames $A$ and $B$ its 1d/3d realization thus has manifest 1d $\Ncal=4$ supersymmetry. In frame $C$, instead, the $(-1,1)$ dyon acts on a $\Bcal_{(-1,0)}$ block, whose charge we take as $(1,0)$ (see the discussion below \eqref{eq:pairing}). Since $-\langle(-1,1),(1,0)\rangle=+1$, the defect theory is a 1d $\Ncal=2$ SQM with CS level $+1$, as can be checked directly from the bottom-right equality of Figure~\ref{fig:DL_sx}, 
the sign of the FI of the block playing no role. This 1d/3d realization of the $(-1,1)$ dyon loop is shown at the bottom of Figure~\ref{fig:web_circular_startW}.
Since frame $C$ is dual to frames $A$ and $B$, we expect that not only the bulk circular quiver, but also the full 1d/3d coupled system enjoys supersymmetry enhancement to $\Ncal=4$ at low energies.

The node on which the dyon sits carries only an $\Ncal=2$ vector multiplet measure, with the untwisted block $\Bcal_{(-1,0)}$ on its left and the twisted block $\widehat{\Bcal}_{(-1,1)}$ on its right. Combining the transpose relation \eqref{eq:hopping_dyon}
with the conjugation property \eqref{eq:conjugation-property-adjoint-dyons}
the dyon can be hopped onto $\widehat{\Bcal}_{(-1,1)}$, on which it acts as a twisted difference operator. Since the charge of this block is parallel to that of the dyon, this hopping-dual realization has zero CS level, namely it is the 1d $\Ncal=4$ SQM \eqref{eq:SQM_index_vortex_1dN=4} with $m_A\to\widehat{m}_A$. In frame $C$ the two hopping-dual descriptions of the defect therefore have different 1d CS levels, $+1$ and $0$.

\paragraph{From frame $C$ to $B$.}
Frame $B$ is obtained from frame $C$ upon $\Scal\Tcal$-dualizing its QFT blocks and using the appropriate crossing relations. One can proceed in steps, performing first $\Scal$-duality and then $\Tcal$-duality. We shall now only sketchily illustrate the computation, using a simplified notation where we suppress the fugacities, node ranks and representations, keeping explicit only the difference operator action, their D1-F1 charge and sign of the shifted Cartan. We distinguish twisted walls and QFT blocks by a hat, while the difference operators are understood to be twisted whenever they act on twisted walls or blocks. 

Focusing in the neighborhood of the dyon in \eqref{eq:CircularWeb_theoryC_withDyon_PF}, we get 
\begin{align}
    &[\,\dots]
    \times
    \Bcal_{(-1,0)}\,
    \DloopLCharge{(1,1)}(+)
    \times
    [\,\dots]
    = 
    [\,\dots]
    \times
    \Scal\,
    \widehat{\Bcal}_{(0,1)}\,
    \Scal^{-1}\,
    \DloopLCharge{(1,1)}(+)
    \times
    [\,\dots]
    \nonumber\\
     =
     & [\,\dots]
    \times
    \Scal\,
    \widehat{\Bcal}_{(0,1)}\,
    \DloopRCharge{(1,1)}(+)\,
    \Scal^{-1}\,
     \times
    [\,\dots]
    =
    [\,\dots]
    \times
    \Scal\,
    \widehat{\Bcal}_{(0,1)}\,
    \DloopLCharge{(1,-1)}(-)\,
    \Scal^{-1}\,  
     \times
    [\,\dots]
    \nonumber\\
    =
     & [\,\dots]
    \times
    \Scal\,
    \widehat{\Tcal} \, 
    \widehat{\Bcal}_{(0,1)}\,
    \widehat{\Tcal}^{-1} \,
    \DloopLCharge{(1,-1)}(-)
    \Scal^{-1}\, 
     \times
    [\,\dots]
    \nonumber\\
    =
    &[\,\dots]
    \times
    \Scal\,
    \widehat{\Tcal} \,
    \widehat{\Bcal}_{(0,1)}\,
    \VloopRnoArg(+)\,
    \widehat{\Tcal}^{-1} \,
    \Scal^{-1}\,    
     \times
    [\,\dots]
    \,.
    \label{eq:CircularWeb_startW_CtoB}
\end{align}
In the first, second and third step we respectively $\Scal$-dualized the block, swept the dyon across the wall by \eqref{subeq:DS_SD_refl} and used hopping duality. In the fourth and fifth step instead we $\Tcal$-dualized the block $\widehat{\Bcal}_{(0,1)}$ (which is $\Tcal$-invariant) and traded the dyon for a right-acting vortex by crossing the $\Tcal^{-1}$-wall \eqref{subeq:VortexT_TD}.  
Upon gluing this string of partition functions with the rest of the dualized quiver we find that the vortex eventually acts on the block $\widehat{\Bcal}_{(1,0)}$, thus recovering the 1d/3d bulk-defect system in frame $B$, shown at the top-right corner of Figure~\ref{fig:web_circular_startW}.

\section*{Acknowledgements}
We are grateful to Vittorio Cagioni, Riccardo Comi, Sebastiano Garavaglia and Simone Rota for useful discussions and for collaboration on related projects.
The work of FM is supported by the Austrian Science Fund (FWF), START project ``Phases of quantum field theories: symmetries and vacua'' STA 73-N [grant DOI: 10.55776/STA73]. FM also acknowledges support from the Faculty of Physics, University of Vienna. 

\appendix
\section{\texorpdfstring{\boldmath Partition function and conventions}{Partition function and conventions}}
\label{app:conventions}

\subsection{\texorpdfstring{3d $\Ncal=2^*$ partition function on $S^3_b$}{3d N=2* partition function on S3b}}
\label{app:conventions_3dN2PF}

In this paper, we work with 3d $\Ncal=4$ theories in the $\Ncal=2$ formalism, where the R-symmetry $SU(2)_C\times SU(2)_H$ can be regarded as $U(1)_R\times U(1)_A$ with generators
\footnote{
The choice~\eqref{eq:RA_generators} is not the usual one: one recovers the canonical assignment, in which hypermultiplets have R-charge $\frac12$, by setting
$R'=R+\tfrac{A}{2}=\tfrac{H+C}{2}$. Trading $R$ for $R'$ amounts to shifting $m_A\to m_A+\tfrac{iQ}{4}$ in the $S^3_b$ partition function, with $Q=b+b^{-1}$ and $b$ the squashing parameter.
}
\begin{equation}
    R=C\,, \qquad 
    A=H-C\,,
    \label{eq:RA_generators}
\end{equation}
given in terms of $C$ and $H$, being respectively the generator of the Cartan subgroup $U(1)_C\subset SU(2)_C$ and $U(1)_H\subset SU(2)_H$ and are normalized to be integers. The $U(1)_R$ factor can be understood as the abelian R-symmetry of the $\Ncal=4$ theory in the $\Ncal=2$ setup, while the $U(1)_A$ factor manifests itself as a global symmetry rotating the matter fields, which we call axial symmetry. By turning on a real mass $m_A$ for this $U(1)_A$, we explicitly break $\Ncal = 4$
supersymmetry to $\Ncal = 2^*$ \cite{Tong:2000ky}.  

From representation theory, we have that an $\Ncal=4$ vector multiplet splits into an $\Ncal=2$ vector together with an $\Ncal=2$ adjoint chiral $\Phi$, and a hypermultiplet splits into a pair of $\Ncal=2$ chiral multiplets $Q$, $\Tilde{Q}$ in conjugate representations, coupled to $\Phi$ via the superpotential $W=Q\Phi\Tilde{Q}$.

\paragraph{The $S^3_b$ partition function. }
We now introduce the notation for the 3d $\Ncal=2^*$ partition function on $S^3_b$ \cite{Kapustin:2009kz,Jafferis:2010un,Hama:2011ea}.
Consider a theory with gauge group $G$ and flavor symmetry group $F$, containing a chiral multiplet of R-charge $r$, in the representations $R_G$ and $R_F$ of the gauge and
flavor symmetry groups. The $S^3_b$ partition function is given by the matrix integral
\begin{align}
	\Zcal (\vec{X};Y;k) 
    = 
    \frac{1}{|W_G|} \int \prod_{j=1}^{\operatorname{rk} G} \diff{Z_j} 
    \times  
    & 
    \Zcal_{\text{cl}}(\vec{Z};Y;k) 
	\frac{
    \prod_{\vec{w}_G \in R_G} \prod_{\vec{w}_F \in R_F} s_b \left( \tfrac{iQ}{2}(1-r) - \vec{w}_G(\vec{Z}) - \vec{w}_F(\vec{X}) \right)
    }{
    \prod_{\vec{\rho} \in G} s_b \big( \tfrac{iQ}{2} - \vec{\rho}(\vec{Z}) \big) 
    }\,,
    \label{eq:PF_S3b}
\end{align}
where $s_b(x)$ is the double sine function (see below), $\vec{\rho}$ are the roots of $G$, $\vec{w}_G$ and $\vec{w}_F$ are the weights of the representations $R_G$ and $R_F$, $|W_G|$ is the order of the Weyl group of the gauge group $G$ while $\operatorname{rk} G$ is its rank, $\vec{Z}$ and $\vec{X}$ are the fugacities parametrizing respectively the maximal torus Cartan subalgebra of the gauge and flavor groups, $Q=b+b^{-1}$ with $b$ the squashing parameter of $S^3_b$, and $r$ is the trial R-charge
\footnote{
The value of $r$ corresponding to the IR superconformal R-symmetry can be fixed by F-extremization \cite{Jafferis:2010un}. 
}. 
While the numerator in \eqref{eq:PF_S3b} represents the chiral multiplet of R-charge $r$ in the representations $R_G$ and $R_F$, the denominator is the vector multiplet contribution. We also have a classical term including possible contributions of the FI parameter $Y$ and Chern-Simons level $k\in\mathbb{Z}$
\begin{align}
	\Zcal_{\text{cl}}(\vec{Z};Y;k) = \exp \left[ 2\pi i Y \sum_{j=1}^{\mathrm{rk} G} Z_j - \pi i k \sum_{j=1}^{\mathrm{rk} G} Z_j^2 \right] 
    \,.
\end{align}

Let us now consider the case of unitary groups, which are the unique focus of this paper. For 3d $\Ncal=4$ theories in the $\Ncal=2^*$ setup we introduce the real mass parameter $m_A$ which accounts for the charge under the $U(1)_A$ axial symmetry. Throughout this work, we take:
\begin{itemize}
    \item $\Ncal=2$ bifundamental chiral fields with trial R-charge $r=0$ and axial charge $+1$,
    \item $\Ncal=2$ adjoint chiral fields with R-charge $2$ and axial charge $-2$,
    \item $\Ncal=2$ vector fields charged $+1$ under $U(1)_R$ and uncharged under the axial $U(1)_A$.
\end{itemize}
With these charges, the partition function contributions of a $U(N)_Z\times U(M)_X$ $\Ncal=4$ bifundamental hypermultiplet, a $U(N)_Z$ $\Ncal=2$ adjoint chiral, and an $\Ncal=2$ vector field are respectively
\begin{subequations}
\begin{equation}
    \prod_{j=1}^N\prod_{k=1}^M \sbfunc{\tfrac{iQ}{2}-m_A\pm(Z_j-X_k)}\,,
\end{equation}
\begin{equation}
    A_N(\vec{Z};m_A)
    =\sbfunc{-\tfrac{iQ}{2}+2m_A}^N\prod_{\substack{j<k\\j,k=1}}^N\sbfunc{-\tfrac{iQ}{2}+2m_A\pm(Z_j-Z_k)}
    \label{eq:def_AdjChir}
    \,,
\end{equation}
\begin{equation}
	   \Delta_N\big(\vec Z\big)=\frac{1}{\prod_{j<k}^{N}s_b\left(\tfrac{iQ}{2}\pm(Z_j-Z_k)\right)}
       \,.
\end{equation}
\end{subequations}
We also define a Haar integration measure including the Weyl group order for the $U(N)$ group
\begin{equation}
	\diff{\vec{Z}_{N}}=\frac{1}{N!}\prod_{j=1}^{N}\diff{Z_j} \,,
    \label{eq:U_integration_measure}
\end{equation}
and the $\Ncal=4$ vector multiplet measure comprising both the $\Ncal=2$ vector and adjoint chiral
\begin{align}
\Delta_N(\vec{Z};m_A) =\Delta_N(\vec{Z}) A_N(\vec{Z};m_A)
\,.
\label{eq:def_DeltaN_3d}
\end{align}

While the above choice of the $U(1)_R$ and $U(1)_A$ mixing is the one we will always employ on the electric side of a duality, the dualization procedure may twist it depending on which $SL(2,\Zbb)$ transformation we perform (see Appendix~\ref{app:dualization_algorithm}). The twisted fields are obtained from those defined above by sending $m_A\to \widehat{m}_A= \tfrac{iQ}{2}-m_A$. A twisted hypermultiplet and a twisted adjoint thus read
\begin{subequations}
\begin{equation}
\prod_{j=1}^N\prod_{k=1}^M \sbfunc{m_A\pm(Z_j-X_k)}
    \label{eq:def_Chir_twisted} 
    \,,
\end{equation}
\begin{equation}
    A_N\left(\vec{Z};\widehat{m}_A\right)
    =
    \sbfunc{\tfrac{iQ}{2}-2m_A}^N\prod_ {\substack{j<k\\j,k=1}}^N\sbfunc{\tfrac{iQ}{2}-2m_A\pm(Z_j-Z_k)}
    \,.
    \label{eq:def_AdjChir_twisted}
\end{equation}
\end{subequations}
\paragraph{Properties of the double sine $s_b(x)$.} 
The double sine function $s_b(x)$
\footnote{
The localization double sine $s_b(x)$ that we use is related to the Barnes double sine $S_2(z\,|\,\omega_1,\omega_2)$, with real positive parameters $\omega_1$, $\omega_2$ and $z\in\mathbb{C}$ (see \cite{Narukawa:2003ltf} for a definition) by
\begin{equation}
  s_b(x)
  :=
  S_2\!\left(\tfrac{Q}{2}-i x \,\big|\, b, b^{-1}\right)\,,
  \label{eq:sb_S2_relation}
\end{equation}
where we set  $\omega_1 = b$, $\omega_2 = b^{-1}$ and $Q=b+b^{-1}$.
} 
enjoys two properties that turn crucial for the present work. First, denoting by $b^\pm$ the two cases $b$ and $b^{-1}$, we have that the double sine obeys the shift relations
 \begin{subequations}
    \begin{align}
        s_b(x+ib^{\pm})&=\left[2\sin\left(\pi b^{\pm}\left(\tfrac{Q}{2}-ix\right)\right)\right]^{-1}s_b(x)
        \label{eq:sb_shif_plus} \,,\\
        s_b(x-ib^{\pm})
        &=2\sin\left(\pi b^{\pm}\left(\tfrac{Q}{2}+ix\right)\right)s_b(x)
        \label{eq:sb_shift_minus} \,.
    \end{align}
    \label{eq:sb_shift}%
    \end{subequations}
Second, it admits the inversion property
\begin{equation}
         s_b(-x)=\left[s_b(x)\right]^{-1} \,.
         \label{eq:sb_inversion}
    \end{equation}
Notice that from this property it follows that
\begin{equation}
    A_N\left(\vec{Z};\widehat{m}_A\right) = \left[A_N\left(\vec{Z};m_A\right)\right]^{-1}
    \,.
    \label{eq:inversion_N2_adjont_chiral}
\end{equation}

\subsection{Quiver notation}
\label{app:quiver_notation}

We depict 3d $\Ncal=4$ unitary theories by means of 3d $\Ncal=2$ quiver diagrams, with the following notation.
A \emph{circle node} labeled by $N$ denotes a $U(N)$ gauge symmetry, to which a 3d $\Ncal=2$ vector multiplet is associated. To form a 3d $\Ncal=4$ vector, an \emph{arc} on top of the circle is added, representing an $\Ncal=2$ adjoint chiral.
Conversely, a \emph{square node} labeled by $N$ denotes a $U(N)$ global flavor symmetry. 
A \emph{double edge} drawn as two opposite arrows connecting two nodes denotes a 3d $\Ncal=4$ hypermultiplet in the bifundamental representation of the two symmetries. 
A double edge connecting a circular and a square node, therefore, describes a fundamental hypermultiplet for that gauge node.

Close to each node we display in black, \textcolor{ForestGreen}{green} and \textcolor{blue}{blue} the corresponding Cartan fugacity vector, the associated FI parameter and its CS level (if any), respectively\footnote{
When a CS interaction is present for a gauge node, manifest supersymmetry is reduced as the adjoint chiral on that node is integrated out, leaving only a 3d $\Ncal=2$ vector multiplet.
}.
Double edges are drawn in black when the corresponding fields are \emph{untwisted} (i.e.~have R-charge 0), and in \textcolor{brightblue}{cyan} when they are \emph{twisted} (i.e.~when they carry R-charge 1). 

On the other hand, dashed lines are reserved for the $\Scal$-duality walls introduced in Appendix~\ref{app:dualization_algorithm}, and are decorated by a $\pm$ sign specifying whether the wall or its inverse is inserted. 

Finally, the 1d $\Ncal=4$ (or $\Ncal=2$) SQM realizing a line defect, and its coupling to the bulk, will be drawn in \textcolor{gray}{gray}, in order to distinguish it from the 3d theory it is coupled to, as in Figure~\ref{fig:VL_coupled}.

As a last remark, let us mention here that, as will be clearer in the next appendix, gauging a diagonal $U(N)$ symmetry among two $U(N)$ flavor symmetry factors with the same Cartan $\vec{Z}$ amounts to inserting
\begin{equation}
\int \mathrm{d}\vec{Z}_N\;\Delta_N(\vec{Z};m_A)
\end{equation}
in the $S^3_b$ partition function.
In order to avoid cluttering the formulas, \emph{throughout the paper the integration over repeated Cartan fugacities is understood whenever we employ the quiver block notation} (see Appendix~\ref{app:dualization_algorithm}): if a Cartan $\vec{Z}$ appears twice in a product of blocks and walls, the corresponding Haar integration $\int \mathrm{d}\vec{Z}_N$ is implied, and only the $\Ncal=4$ vector multiplet contribution $\Delta_N(\vec{Z};m_A)$ is explicitly written.

\section{\texorpdfstring{\boldmath $\SLtwoZ$ dualization algorithm}{SL(2,Z) dualization algorithm}} 
\label{app:dualization_algorithm}
\addtocontents{toc}{\protect\setcounter{tocdepth}{2}}

In this appendix we review the ingredients of the $SL(2,\Zbb)$ dualization algorithm \cite{Hwang:2021ulb,Comi:2022aqo} and collect here the corresponding $S^3_b$ partition function statements. 
First, we define the QFT realizations of $SL(2,\Zbb)$ operators, namely the duality walls $\Scal$, $\Tcal$ and $\Ttcal$, together with the $(F)T[U(N)]$ theory they are built from and with the Identity-wall arising from fusing a duality wall with its inverse.
Second, we list the QFT blocks into which a quiver is decomposed, namely the counterparts of $(\pm1,0)$, $(0,\pm1)$ and $(\pm1,q)$ 5-branes. 
Third, we spell out the basic duality moves that locally dualize each block, which are obtained by conjugating it with a pair of duality walls. 

We use throughout the quiver conventions of Appendix~\ref{app:quiver_notation}. 
In particular, as in the main text, whenever a Cartan fugacity vector appears twice in a product of blocks and walls, the corresponding Haar integration $\int \mathrm{d}\vec{Z}_N$ is understood and only the $\Ncal=4$ vector multiplet contribution $\Delta_N(\vec{Z};m_A)$ is explicitly written.

\subsection{\texorpdfstring{$\SLtwoZ$ operators}{SL(2,Z) operators}}
\label{subsec:operators}

The $SL(2,\Zbb)$ generators are realized in field theory as duality walls, i.e.~as 3d theories with two $U(N)$ global symmetries, one for each side of the wall, which get gauged upon gluing the wall to a quiver. In particular, we consider the canonical generators $\Scal$ and $\Tcal$, together with the additional combination $\Ttcal=\Tcal\Scal^{-1}\Tcal$ (see Section~\ref{sec:preliminaries} for their matrix representation). They are all built out of the $T[U(N)]$ theory \cite{Gaiotto:2008ak}, which we recall first. 

\paragraph{The $(F)T[U(N)]$ theory.}

The $T[U(N)]$ theory \cite{Gaiotto:2008ak} is the product of the $T[SU(N)]$ theory and the $T[U(1)]$ theory, where the latter is just a $U(1)\times U(1)$ mixed background CS theory. 
Its partition function reads
\begin{align}
    \Zcal_{T[U(N)]}(\vec{X};\vec{Y};m_A)
    &=
    e^{2\pi iY_N\sum_{k=1}^NX_k}
    \int\diff{\vec{Z}^{(N-1)}_{N-1}}  
    \Delta_{N-1}\left(\vec Z^{(N-1)};\tfrac{iQ}{2}-m_A\right) 
    e^{-2\pi i Y_N\sum_{j=1}^{N-1}Z_j^{(N-1)}} \nonumber\\
    &\quad\times
    \prod_{j=1}^{N-1}\prod_{k=1}^Ns_b\left(m_A\pm(Z_j^{(N-1)}-X_k)\right)\nonumber\\
    &\quad\times\Zcal_{T[U(N-1)]}\left(Z_1^{(N-1)},\cdots,Z_{N-1}^{(N-1)};Y_1,\cdots,Y_{N-1};m_A\right)
    \,.
    \label{eq:TUN_pf}
\end{align}
Note that we take its fields to be twisted (\ie, for instance, hypers carry R-charge 1 and not 0) even though we use the untwisted $m_A$ argument to denote the partition function of this theory.
The recursion is initialized by the $T[U(1)]$ theory, which is the pure mixed background CS term
\begin{equation}
    \Zcal_{T[U(1)]}(X;Y) = e^{2\pi i XY}
    \,.
\end{equation}
The $T[U(N)]$ theory enjoys an emergent $SU(N)_X\times SU(N)_Y\times U(1)_{A}$ global symmetry\footnote{
Since it is immaterial for the purpose of this paper, we neglect here the global form of the theory, which would rather have $PSU(N)_X$ and $PSU(N)_Y$ as faithful Higgs and Coulomb branch isometries.
}.
By adding a set of singlet chiral fields in the adjoint representation of the manifest $U(N)_X$ flavor symmetry, one gets the $FT[U(N)]$ theory, which is shown in Figure~\ref{fig:FTUN} and whose partition function is
\begin{align}
    \Zcal_{FT[U(N)]}(\vec{X};\vec{Y};m_A)
    &=A_N(\vec{X};\widehat{m}_A) \Zcal_{T[U(N)]}(\vec{X};\vec{Y};m_A)
    \nonumber\\
    &=e^{2\pi iY_N\sum_{k=1}^NX_k}\prod_{a,b=1}^N\sbfunc{\tfrac{iQ}{2}-2m_A+(X_a-X_b)}\nonumber\\
    &\quad\times\int\diff{\vec{Z}^{(N-1)}_{N-1}}  
    \Delta_{N-1}\left(\vec Z^{(N-1)}\right) 
    e^{-2\pi i Y_N\sum_{j=1}^{N-1}Z_j^{(N-1)}} \nonumber\\
    &\quad\qquad\times
    \prod_{j=1}^{N-1}\prod_{k=1}^Ns_b\left(m_A\pm(Z_j^{(N-1)}-X_k)\right)\nonumber\\
    &\quad\qquad\times\Zcal_{FT[U(N-1)]}\left(Z_1^{(N-1)},\cdots,Z_{N-1}^{(N-1)};Y_1,\cdots,Y_{N-1};m_A\right)
    \,.
    \label{eq:FTUN_pf}
\end{align}

\begin{figure}[!ht]
    \centering
    \includegraphics[width=.55\textwidth]{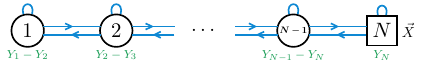}
    \caption{The $FT[U(N)]$ theory.}
    \label{fig:FTUN}
\end{figure}

\subsubsection{\texorpdfstring{The $\Scal$-wall}{The S-wall}}
\label{app:S_wall}

The $SL(2,\Zbb)$ operator $\Scal$, also known as $\Scal$-wall in the field theory context, is defined by
\begin{equation}
    \Zcal_{\Scal}^{(N,N)}(\vec{X};\vec{Y};m_A) 
    = 
    \Zcal_{FT[U(N)]}(-\vec{X};\vec{Y};m_A) 
    = 
    \Zcal_{FT[U(N)]}(\vec{X};-\vec{Y};m_A) \,,
\end{equation}
where in the parenthesis we explicitly wrote the Cartan vectors $\vec{X}$ and $\vec{Y}$ of the emergent global symmetries $SU(N)_X \times SU(N)_Y$, as well as the axial mass $m_A$. As for the $T[U(N)]$, note that although the $FT[U(N)]$ theory \eqref{eq:FTUN_pf} carries twisted fields in our conventions, we choose to denote its partition function and that of the $\Scal$-wall with the $m_A$ argument rather than $\widehat{m}_A$. 
The inverse wall is given by 
\begin{equation}
    \Zcal_{\Scal^{-1}}^{(N,N)}(\vec{X};\vec{Y};m_A) 
    = \Zcal_{\Scal}^{(N,N)}(-\vec{X};\vec{Y};m_A) 
    = \Zcal_{\Scal}^{(N,N)}(\vec{X};-\vec{Y};m_A) \,.
\end{equation}
The $\Scal^{\pm1}$-wall is graphically represented in Figure~\ref{fig:S_operator}, where we also depicted its asymmetric version, which can be obtained by suitably deforming the $\Scal$-wall such that one of the $U(N)$ symmetries is broken to $U(M)\times U(1)$ with $M < N$ \cite{Bottini:2021vms,Hwang:2020wpd}. This asymmetric wall is defined by
\begin{equation}
    \Zcal_{\Scal}^{(N,M<N)}(\vec{X};\vec{Y};V;m_A) 
    =
    \Zcal_{\Scal}^{(N,N)}(\vec{X};\vec{Y};m_A)\bigg|_{\subalign{&Y_{M+j}=\frac{N-M+1-2j}{2}(iQ-2m_A)+V \\ &\scalebox{.7}{\footnotesize${(j=1,\dots,N-M)}$} }}
     \,,
\end{equation}
in which the $N-M$ Cartans $Y_{M+j}$ ($j=1,\dots,N-M$) are no longer independent and are fixed in terms of $V$.
\begin{figure}[!ht]
    \centering
    \includegraphics[width=.42\textwidth]{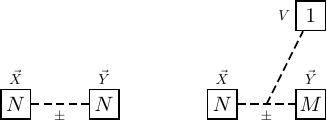}
    \caption{The symmetric $\Scal^{\pm 1}$-wall and its asymmetric version. The $\pm$ sign close indicates whether we have $\Scal$ or $\Scal^{-1}$.}
    \label{fig:S_operator}
\end{figure}

\subsubsection{The Identity-wall}
\label{app:Id_wall}

We define \emph{gluing} as the operation of gauging a diagonal combination of two $U(N)$ flavor nodes, together with adding an adjoint chiral which couples with the moment map operators of the glued blocks. 
Performing such a gluing between two $\Scal$-walls of opposite sign results in what we call an Identity-wall \cite{Bottini:2021vms,Comi:2022aqo}, 
whose effect is to identify the two $U(N)$ symmetries left ungauged at the outer ends of the $\Scal$-walls.
It can be shown this is consistent with the $\Scal^2=-1$ property of the $\Scal$ generator.
In the partition function notation, with integration over repeated Cartans intended, this gluing reads
\begin{align}
    \Idwall{X}{Y}{N}{N}
    & =
    \Zcal_{\Scal^{\pm1}}^{(N,N)}(\vec{X};\vec{Z};m_A)
    \Delta_N(\vec{Z};m_A) 
    \Zcal_{\Scal^{\mp1}}^{(N,N)}(\vec{Z};\vec{Y};m_A)   
    \nonumber\\
    & = \frac{1}{\Delta_N(\vec{X};m_A)} \sum_{\sigma\in S_N}\prod_{j=1}^{N}\delta\left(X_j-Y_{\sigma(j)}\right) \,,
    \label{eq:def_Id_wall}
\end{align}
where $S_N$ is the symmetric group of $N$ elements and $\Delta_N(\vec{X};m_A)$ is the $\Ncal=4$ vector \eqref{eq:def_DeltaN_3d}.
In Figure~\ref{fig:Id_wall} we graphically represented this Identity-wall together with its asymmetric version, which arises from gluing a symmetric $\Scal$-wall with an asymmetric one.
In particular, considering $M<N$, this is defined as
\begin{align}
    \IdwallAsymmRight{X}{Y}{V}{N}{M}
    & =
    \Zcal_{\Scal^{\pm1}}^{(N,N)}(\vec{X};\vec{Z};m_A)
    \Delta_N(\vec{Z};m_A)
    \Zcal_{\Scal^{\mp1}}^{(N,M)}(\vec{Z};\vec{Y};V;m_A) 
    \nonumber\\
    & = \frac{1}{\Delta_N(\vec{X};m_A)} \sum_{\sigma\in S_N}\prod_{j=1}^{N} \delta\left(X_j-Y_{\sigma(j)}\right) 
    \bigg|_{\subalign{&Y_{M+k}=\frac{N-M+1-2k}{2}(iQ-2m_A)+V \\ &\text{\scalebox{.7}{$(k=1,\dots,N-M)$}}}}
    \,,
    \label{eq:def_asymm_Id_wall}
\end{align}
where $M$ of the $\vec{X}$ Cartans are identified with the $\vec{Y}$ Cartans, while the remaining $N-M$ Cartans $\vec{X}$ are identified with a specialization of the fugacity $V$. 
\begin{figure}[!ht]
    \centering
    \includegraphics[width=.64\textwidth]{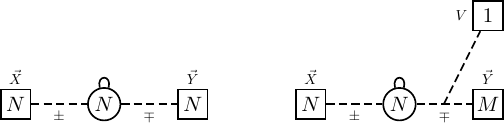}
    \caption{The symmetric Identity-wall and its asymmetric version.}
    \label{fig:Id_wall}
\end{figure}

\subsubsection{\texorpdfstring{The $\Tcal$-wall}{The T-wall}}
\label{app:T_wall}

The $SL(2,\Zbb)$ operator $\Tcal$ is associated with a background CS level $+1$ for a $U(N)$ symmetry. In order for it to reflect the structure of a duality wall with two Cartans, we endow it with a symmetric Identity-wall (times a constant phase). Its partition function is
\begin{equation}
    \Zcal_{\Tcal}^{(N,N)}(\vec{X};\vec{Y};m_A) 
    =
    e^{-i \pi \sum_{j=1}^N X_j^2}
    \Idwall{X}{Y}{N}{N}\times
    e^{\frac{i \pi N}{24} \left( 8 m_A^2 (N-1) - 4 i m_A Q (N-1) + Q^2 \right)} 
    \,,
    \label{eq:T_operator_PF}
\end{equation}
and its graphical representation is shown in Figure~\ref{fig:T_operator}.
Obviously, one can build an asymmetric $\Tcal$ operator by using an asymmetric Identity-wall in its definition.

The inverse $\Tcal^{-1}$-wall is defined by using the relation $(\Scal\Tcal)^3 = \bbone$ to write $\Tcal^{-1}=\Scal\Tcal\Scal\Tcal\Scal$, which turns into an equation for the partition function with the walls on the r.h.s.~glued together. This implies in particular that, as for opposite $\Scal$-walls, gluing two opposite $\Tcal$-walls together yields an Identity-wall.
\begin{figure}[!ht]
    \centering
    \includegraphics[width=.33\textwidth]{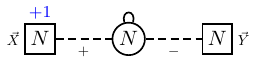}
    \caption{The $\Tcal$-wall.}
    \label{fig:T_operator}
\end{figure}

\subsubsection{\texorpdfstring{The $\Ttcal$-wall}{the Tt-wall}}
\label{app:Tt_wall}

The $SL(2,\Zbb)$ operator $\Ttcal$ is defined in terms of $\Scal$ and $\Tcal$ as 
\begin{align}
    \Tcal^{T} = \Tcal\Scal^{-1}\Tcal = \Scal^{\pm1}\Tcal^{-1}\Scal^{\mp1} \,,
    \label{eq:def_Tt}
\end{align}
where the property $(\Scal\Tcal)^3 = \bbone$ has been used.
Its graphical representation is provided in Figure~\ref{fig:Tt_operator}, while its partition function is defined by gluing the walls as
\begin{align}
    &
    \Zcal_{\Ttcal}^{(N,N)}(\vec{X};\vec{Y};m_A) 
    =
    \label{eq:Tt_operator_PF}\\
    &\quad=
    \Zcal_{\Tcal}^{(N,N)}(\vec{X};\vec{Z};m_A)
    \Delta_N(\vec{Z};m_A) 
    \Zcal_{\Scal^{-1}}^{(N,N)}(\vec{Z};\vec{W};m_A)
    \Delta_N(\vec{W};m_A) 
    \Zcal_{\Tcal}^{(N,N)}(\vec{W};\vec{Y};m_A) 
    \,.\nonumber
\end{align}
Obviously, one can build an asymmetric $\Ttcal$ operator by plugging an asymmetric $\Scal$-wall in its definition.
\begin{figure}[!ht]
    \centering
    \includegraphics[width=.6\textwidth]{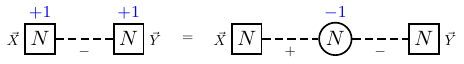}
    \caption{The $\Ttcal$-wall, represented as $\Tcal\Scal^{-1}\Tcal$ on the left and as $\Scal\Tcal^{-1}\Scal^{-1}$ on the right.}
    \label{fig:Tt_operator}
\end{figure}

\subsection{QFT blocks}
\label{app:QFTblocks}

Linear and circular quivers can be assembled from a small set of elementary building blocks, which we call QFT blocks. Introducing $\alpha=\pm 1$, we define the following.
\begin{itemize}
    \item 
    The $\Bcal_{(\alpha,0)}$ block consists of a $U(N)_X\times U(M)_Y$ bifundamental hypermultiplet, together with background FI couplings $\alpha V$ for $U(N)_X$ and $-\alpha V$ for $U(M)_Y$.
   It is represented as the first quiver of Figure~\ref{fig:QFTblocks} whose partition function reads
    \begin{equation}
        \Zcal_{\Bcal_{(\alpha,0)}}^{(N,M)}(\vec{X};\vec{Y};V;m_A) 
        =
        e^{\alpha2\pi iV\left(\sum_{j=1}^NX_j-\sum_{k=1}^MY_k\right)}
        \prod_{j=1}^N\prod_{k=1}^M \sbfunc{\tfrac{iQ}{2}-m_A\pm(X_j-Y_k)}   
        \,.
        \label{eq:B10_def}
    \end{equation}
    \item 
    The $\Bcal_{(0,\alpha)}$ block is a hypermultiplet in the bifundamental representation of $U(M)_Y \times U(1)_{\alpha V}$, together with an Identity-wall. It is represented as the second quiver of Figure~\ref{fig:QFTblocks} whose partition function is
    \begin{equation}
        \Zcal_{\Bcal_{(0,\alpha)}}^{(N,M)} (\vec{X};\vec{Y};V;\ell) 
        = \prod_{j=1}^M \sbfunc{\tfrac{iQ}{2}-\ell(N-M+1)\pm(Y_j-\alpha V)}
        \IdwallAsymmRight{X}{Y}{\alpha V}{N}{M}\,,
        \label{eq:B01_def}
    \end{equation}
    where $\ell$ can be either $m_A$ or $\widehat{m}_A=\tfrac{iQ}{2}-m_A$. 
    \item 
    The $\Bcal_{(\alpha,q)}$ block (with $q\in\mathbb{Z}$) is a $\Bcal_{(\alpha,0)}$ block with the insertion of a CS level $\alpha q$ on the first node and $-\alpha q$ on the second.
    It is represented as the third quiver of Figure~\ref{fig:QFTblocks} whose partition function is
    \begin{align}
        \Zcal_{\Bcal_{(\alpha,q)}}^{(N,M)}(\vec{X};\vec{Y};V;m_A) &=e^{-\alpha \pi i q\left(\sum_{j=1}^NX_j^2-\sum_{k=1}^MY_k^2\right)}e^{\alpha2\pi iV\left(\sum_{j=1}^NX_j-\sum_{k=1}^MY_k\right)} \nonumber\\
        &\quad\times\prod_{j=1}^N\prod_{k=1}^M \sbfunc{\tfrac{iQ}{2}-m_A\pm(X_j-Y_k)}\,.
        \label{eq:B1q_def}
    \end{align}
\end{itemize}

\begin{figure}[!ht]
    \centering
    \includegraphics[width=0.9\textwidth]{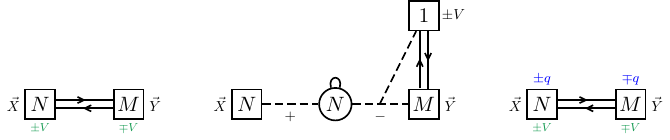}
    \caption{The QFT blocks $\Bcal_{(\pm1,0)}$, $\Bcal_{(0,\pm1)}$ and $\Bcal_{(\pm1,q)}$ (from left to right). 
    The edges are colored in black (\textcolor{brightblue}{cyan}) if the hypermultiplets are untwisted, i.e.~carry $m_A$ (twisted, i.e.~carry $\widehat{m}_A=\tfrac{iQ}{2}-m_A$). Note that in the $\Bcal_{(0,\pm1)}$ block, the flavor charge is in general neither untwisted nor twisted, being given by $\ell(N-M+1)$ (see \eqref{eq:B01_def}). For this reason, the flavor's color encodes only whether $\ell$ is $m_A$ (black) or $\widehat{m}_A$ (cyan).}
    \label{fig:QFTblocks}
\end{figure}

\subsection{\texorpdfstring{Basic duality moves}{Basic duality moves}}
\label{subsec:basic_moves_QFTblocks}

We now write the $\Scal$, $\Tcal$ and $\Ttcal$ basic duality moves for the QFT blocks presented above. These are field theory dualities whose proof can be found in \cite{Comi:2022aqo}, which are expressed by partition function identities and are summarized in Figure~\ref{fig:basic_duality_moves_all}. Note that whenever a duality move involves a $\Tcal^{-1}$- or a $(\Ttcal)^{\pm 1}$-wall, this can be further rewritten using the relations $\Tcal^{-1}=\Scal\Tcal\Scal\Tcal\Scal$ and \eqref{eq:def_Tt}, respectively.

\subsubsection{\texorpdfstring{$\Scal$-dualization}{S-dualization}}
\label{subsubsec:S_dualisation_QFTblocks}

The basic $\Scal$-duality moves, shown in the first column of Figure~\ref{fig:basic_duality_moves_all}, are schematically given by
\begin{subequations}
\begin{align}
    \Bcal_{(\pm1,0)} &= \Scal\,\widehat{\Bcal}_{(0,\mp1)}\,\Scal^{-1} \,,\\
    \Bcal_{(0,\pm1)} &= \Scal\,\widehat{\Bcal}_{(\pm1,0)}\,\Scal^{-1} \,,\\
    \Bcal_{(\pm1,1)} &= \Scal\,\Bcal_{(1,\mp1)}\,\Scal^{-1} \,,
\end{align}
\label{eq:Sdualisation_blocks_schematic}%
\end{subequations}
where $\widehat{\Bcal}$ indicates the block ${\Bcal}$ with twisted axial mass (emphasized through the \textcolor{brightblue}{cyan} color in the figure).
The corresponding partition function statements are
\begin{align}
    &
    \Zcal_{\Bcal_{(\pm1,0)}}^{(N,M)}(\vec{X};\vec{Y};V;m_A)
    = 
    \nonumber\\
    &\quad =
    \prod_{j=1}^{N-M} s_b\left(\tfrac{iQ}{2}-j(iQ-2m_A) \right)
    \times
    \label{eq:Sdualisation_B10_SB01}\\
    &\qquad\times
    \Zcal_{\Scal}^{(N,N)}(\vec{X};\vec{Z};m_A)
    \Delta_N(\vec{Z};m_A) 
    \Zcal_{\Bcal_{(0,\mp1)}}^{(N,M)}(\vec{Z};\vec{W};V;\widehat{m}_A)
    \Delta_M(\vec{W};m_A) 
    \Zcal_{\Scal^{-1}}^{(M,M)}(\vec{W};\vec{Y};m_A) 
    \,,\nonumber\\[8pt]
    &
    \Zcal_{\Bcal_{(0,\pm1)}}^{(N,N)}(\vec{X};\vec{Y};V;m_A)
    = 
    \nonumber\\
    &\quad =
    \Zcal_{\Scal}^{(N,N)}(\vec{X};\vec{Z};m_A)
    \Delta_N(\vec{Z}) 
    \Zcal_{\Bcal_{(\pm1,0)}}^{(N,N)}(\vec{Z};\vec{W};V;\widehat{m}_A)
    \Delta_N(\vec{W}) 
    \Zcal_{\Scal^{-1}}^{(N,N)}(\vec{W};\vec{Y};m_A) 
    \,,\label{eq:Sdualisation_B01_SB10}\\[8pt]
    &
    \Zcal_{\Bcal_{(\pm1,1)}}^{(N,M)}(\vec{X};\vec{Y};V;m_A)
    = 
    \nonumber\\
    &\quad =
    e^{i\pi(N-M)V^2+i\pi\Theta(N,M)}
    \times
    \label{eq:Sdualisation_B11_SB11}\\
    &\qquad\times
    \Zcal_{\Scal}^{(N,N)}(\vec{X};\vec{Z};m_A)
    \Delta_N(\vec{Z};m_A)
    \Zcal_{\Bcal_{(1,\mp1)}}^{(N,M)}(\vec{Z};\vec{W};V;m_A)
    \Delta_M(\vec{W};m_A) 
    \Zcal_{\Scal^{-1}}^{(M,M)}(\vec{W};\vec{Y};m_A) 
    \nonumber
    \,,
\end{align}
where $\Theta(N,M)$ is a phase (non-vanishing only for $N \neq M$) which can be found in \cite{Comi:2022aqo}. 

\subsubsection{\texorpdfstring{$\Tcal$-dualization}{T-dualization}}
\label{subsubsec:T_dualisation_QFTblocks}

The basic $\Tcal$-duality moves, shown in the second column of Figure~\ref{fig:basic_duality_moves_all}, are schematically
\begin{subequations}
\begin{align}
    \Bcal_{(\pm1,0)} &= \Tcal\,\Bcal_{(\pm1,\mp1)}\,\Tcal^{-1} \,,\\
    \Bcal_{(0,\pm1)} &= \Tcal\,\Bcal_{(0,\pm1)}\,\Tcal^{-1} \,,\\
    \Bcal_{(\pm1,\pm1)} &= \Tcal\,\Bcal_{(\pm1,0)}\,\Tcal^{-1} \,.
\end{align}
\label{eq:Tdualisation_blocks_schematic}%
\end{subequations}
The corresponding partition function statements are 
\begin{align}
    &
    \Zcal_{\Bcal_{(\pm1,0)}}^{(N,M)} (\vec{X};\vec{Y};V;m_A)
    =
    \label{eq:Tdualisation_B10_TB11}\\
    &\quad=
    \Zcal_{\Tcal}^{(N,N)}(\vec{X};\vec{Z}^{(1)};m_A)
    \Delta_N(\vec{Z}^{(1)};m_A)
    \Zcal_{\Bcal_{(\pm1,\mp1)}}^{(N,M)}(\vec{Z}^{(1)};\vec{Z}^{(2)};V;m_A)
    \Delta_M(\vec{Z}^{(2)};m_A)
    \nonumber\\
    &\qquad\times
    \Zcal_{\Tcal^{-1}}^{(M,M)}(\vec{Z}^{(2)};\vec{Y};m_A)
    \,,\nonumber\\[10pt]
    &
    \Zcal_{\Bcal_{(0,\pm1)}}^{(N,N)} (\vec{X};\vec{Y};V;m_A)
    =
    \label{eq:Tdualisation_B01_TB01}\\
    &\quad=
    \Zcal_{\Tcal}^{(N,N)}(\vec{X};\vec{Z}^{(1)};m_A)
    \Delta_N(\vec{Z}^{(1)};m_A)
    \Zcal_{\Bcal_{(0,\pm1)}}^{(N,N)}(\vec{Z}^{(1)};\vec{Z}^{(2)};V;m_A)
    \Delta_N(\vec{Z}^{(2)};m_A)
    \nonumber\\
    &\qquad\times
    \Zcal_{\Tcal^{-1}}^{(N,N)}(\vec{Z}^{(2)};\vec{Y};m_A)
    \,,\nonumber\\[10pt]
    &
    \Zcal_{\Bcal_{(\pm1,\pm1)}}^{(N,M)}(\vec{X};\vec{Y};V;m_A)
    =
    \label{eq:Tdualisation_B11_TB10}\\
    &\quad=
    \Zcal_{\Tcal}^{(N,N)}(\vec{X};\vec{Z}^{(1)};m_A)
    \Delta_N(\vec{Z}^{(1)};m_A)
    \Zcal_{\Bcal_{(\pm1,0)}}^{(N,M)}(\vec{Z}^{(1)};\vec{Z}^{(2)};V;m_A)
    \Delta_M(\vec{Z}^{(2)};m_A)
    \nonumber\\
    &\qquad\times
    \Zcal_{\Tcal^{-1}}^{(M,M)}(\vec{Z}^{(2)};\vec{Y};m_A)
    \,.\nonumber
\end{align}

\subsubsection{\texorpdfstring{$\Ttcal$-dualization}{Tt-dualization}}
\label{subsubsec:Tt_dualisation_QFTblocks}

The basic $\Ttcal$-duality moves, shown in the third column of Figure~\ref{fig:basic_duality_moves_all}, are schematically 
\begin{subequations}
\begin{align}
    \Bcal_{(\pm1,0)} &= \Ttcal\,\Bcal_{(\pm1,0)}\,(\Ttcal)^{-1} \,,\\
    \Bcal_{(0,\pm1)} &= \Ttcal\,\widehat{\Bcal}_{(\mp1,\pm1)}\,(\Ttcal)^{-1} \,,\\
    \Bcal_{(\pm1,\pm1)} &= \Ttcal\,\widehat{\Bcal}_{(0,\pm1)}\,(\Ttcal)^{-1} \,,
\end{align}
\label{eq:Ttdualisation_blocks_schematic}%
\end{subequations}
where $\widehat{\Bcal}$ indicates the block ${\Bcal}$ with twisted axial mass.
The corresponding partition function statements are
\begin{align}
    &
    \Zcal_{\Bcal_{(\pm1,0)}}^{(N,M)}(\vec{X};\vec{Y};V;m_A)
    =
    \label{eq:Ttdualisation_B10_TB10}\\
    &\quad=
    e^{-i\pi(N-M)V^2-i\pi\Theta^\prime(N,M)}
    \nonumber\\
    &\qquad\times
    \Zcal_{\Ttcal}^{(N,N)}(\vec{X};\vec{Z}^{(1)};m_A)
    \Delta_N(\vec{Z}^{(1)};m_A)
    \Zcal_{\Bcal_{(\pm1,0)}}^{(N,M)}(\vec{Z}^{(1)};\vec{Z}^{(2)};V;m_A)
    \Delta_M(\vec{Z}^{(2)};m_A)
    \nonumber\\
    &\qquad\times
    \Zcal_{(\Ttcal)^{-1}}^{(M,M)}(\vec{Z}^{(2)};\vec{Y};m_A)
    \,,\nonumber\\[10pt]
    &
    \Zcal_{\Bcal_{(0,\pm1)}}^{(N,N)}(\vec{X};\vec{Y};V;m_A)
    =
    \label{eq:Ttdualisation_B01_TB11}\\
    &\quad=
    \Zcal_{\Ttcal}^{(N,N)}(\vec{X};\vec{Z}^{(1)};m_A)
    \Delta_N(\vec{Z}^{(1)})
    \Zcal_{\Bcal_{(\mp1,\pm1)}}^{(N,N)}(\vec{Z}^{(1)};\vec{Z}^{(2)};V;\tfrac{iQ}{2}-m_A) 
    \Delta_N(\vec{Z}^{(2)})
    \nonumber\\
    &\qquad\times 
    \Zcal_{(\Ttcal)^{-1}}^{(N,N)}(\vec{Z}^{(2)};\vec{Y};m_A)
    \,,\nonumber\\[10pt]
    &
    \Zcal_{\Bcal_{(\pm1,\pm1)}}^{(N,M)} (\vec{X};\vec{Y};V;m_A)
    =
    \label{eq:Ttdualisation_B11_TB01}\\
    &\quad=
    e^{i\pi(N-M)V^2-i\pi\Theta(N,M)}
    \prod_{j=1}^{N-M} s_b\left(\tfrac{iQ}{2}-j(iQ-2m_A)\right)
    \nonumber\\
    &\qquad\times
    \Zcal_{\Ttcal}^{(N,N)}(\vec{X};\vec{Z}^{(1)};m_A)
    \Delta_N(\vec{Z}^{(1)};m_A)
    \Zcal_{\Bcal_{(0,\pm1)}}^{(N,M)}(\vec{Z}^{(1)};\vec{Z}^{(2)};V;\tfrac{iQ}{2}-m_A)
    \Delta_M(\vec{Z}^{(2)};m_A)
    \nonumber\\
    &\qquad\times
    \Zcal_{(\Ttcal)^{-1}}^{(M,M)}(\vec{Z}^{(2)};\vec{Y};m_A)
    \,.\nonumber
\end{align}
The phases $\Theta(N,M)$ and $\Theta^\prime(N,M)$ are non-vanishing only for $N \neq M$ and can be found in \cite{Comi:2022aqo}.

\afterpage{%
\begin{landscape}
\setlength{\dualcolw}{0.33\linewidth} 
\setlength{\dualrowH}{0.25\textheight}
\begin{figure}[p]
    \centering
    \noindent
    \begin{minipage}[t]{\dualcolw}
        \centering
        \textbf{$\Scal$-duality moves}\\[1em]
        \dualslot{0.8}{B10_SB01}{$\Bcal_{(\pm1,0)} = \Scal\,\widehat{\Bcal}_{(0,\mp1)}\,\Scal^{-1}$}{fig:B10_SB01}\\[1em]
        \dualslot{0.8}{B01_SB10}{$\Bcal_{(0,\pm1)} = \Scal\,\widehat{\Bcal}_{(\pm1,0)}\,\Scal^{-1}$}{fig:B01_SB10}\\[1em]
        \dualslot{0.8}{B11_SB11}{$\Bcal_{(\pm1,1)} = \Scal\,\Bcal_{(1,\mp1)}\,\Scal^{-1}$}{fig:B11_SB11}
    \end{minipage}%
    \hfill
    \begin{minipage}[t]{\dualcolw}
        \centering
        \textbf{$\Tcal$-duality moves}\\[1em]
        \dualslot{0.8}{B10_TB11}{$\Bcal_{(\pm1,0)} = \Tcal\,\Bcal_{(\pm1,\mp1)}\,\Tcal^{-1}$}{fig:B10_TB11}\\[1em]
        \dualslot{0.8}{B01_TB01}{$\Bcal_{(0,\pm1)} = \Tcal\,\Bcal_{(0,\pm1)}\,\Tcal^{-1}$}{fig:B01_TB01}\\[1em]
        \dualslot{0.8}{B11_TB10}{$\Bcal_{(\pm1,\pm1)} = \Tcal\,\Bcal_{(\pm1,0)}\,\Tcal^{-1}$}{fig:B11_TB10}
    \end{minipage}%
    \hfill
    \begin{minipage}[t]{\dualcolw}
        \centering
        \textbf{$\Ttcal$-duality moves}\\[1em]
        \dualslot{0.8}{B10_TtB10}{$\Bcal_{(\pm1,0)} = \Ttcal\,\Bcal_{(\pm1,0)}\,(\Ttcal)^{-1}$}{fig:B10_TtB10}\\[1em]
        \dualslot{0.8}{B01_TtB11}{$\Bcal_{(0,\pm1)} = \Ttcal\,\widehat{\Bcal}_{(\mp1,\pm1)}\,(\Ttcal)^{-1}$}{fig:B01_TtB11}\\[1em]
        \dualslot{0.8}{B11_TtB01}{$\Bcal_{(\pm1,\pm1)} = \Ttcal\,\widehat{\Bcal}_{(0,\pm1)}\,(\Ttcal)^{-1}$}{fig:B11_TtB01}
    \end{minipage}
    \vspace{1.5em}
    \caption{The $\Scal$, $\Tcal$ and $\Ttcal$ basic duality moves ($M\leq N$ is always assumed).}
    \label{fig:basic_duality_moves_all}
\end{figure}
\end{landscape}
}

\subsection{Extension to circular quivers}
\label{app:algorithm_circular}

The extension of the dualization algorithm to circular unitary quivers has been developed in \cite{Comi:2026lcj}. 
Circular quivers require two additional QFT blocks, which encode their baryonic mass and their diagonal FI parameter.
They are called, respectively, baryonic and topological blocks, and their definition reads
\begin{align}
    \Zcal_{\Bcal_{\text{bar}}}^{(N,N)}(\vec{X};\vec{Y};m_A;B) 
    &= 
    {}_{\vec{X}}\hat{\Ibb}_{\vec{Y}+B} (m_A)
    \times
    e^{-\pi i N B^2}
    \,,\\
    \Zcal_{\Bcal_{\text{top}}}^{(N,N)}(\vec{X};\vec{Y};m_A;E) 
    &= 
    {}_{\vec{X}}\hat{\Ibb}_{\vec{Y}} (m_A)
    \times
    e^{2\pi i E \sum_{j=1}^{N} Y_j}
    \times
    e^{-\pi i N E^2}
    \,,
\end{align}
where we defined the shifted Identity-wall as
\begin{align}
    {}_{\vec{X}}\hat{\mathbb{I}}_{\vec{Y}+B} (m_A)
    &=
    \int\diff{\vec{Z}_N}\Delta_N(\vec{Z};m_A) 
    \Zcal_{\Scal^{\pm1}}^{(N,N)}(\vec{X};\vec{Z};m_A)
    \Zcal_{\Scal^{\mp1}}^{(N,N)}(\vec{Z};\vec{Y}+B;m_A)
    =
    \nonumber\\
    &=
    {}_{\vec{X}-B}\hat{\mathbb{I}}_{\vec{Y}} (m_A)
    \,.
    \label{eq:shifted_Id_wall} 
\end{align}
The $\Bcal_{\text{bar}}$ and $\Bcal_{\text{top}}$ blocks satisfy the properties
\begin{align}
    \Zcal_{\Bcal_{\text{bar}}}^{(N,N)}(\vec{X};\vec{Y};m_A;B)
    &=
    \Zcal_{\Bcal_{\text{bar}}}^{(N,N)}(\vec{Y};\vec{X};m_A;-B)
    \,,\\
    \Zcal_{\Bcal_{\text{top}}}^{(N,N)}(\vec{X};\vec{Y};m_A;E)
    &=
    \Zcal_{\Bcal_{\text{top}}}^{(N,N)}(\vec{Y};\vec{X};m_A;E)
    \,.
\end{align}
Their $\Scal$-duality basic moves are 
\begin{align}
    &
    \Zcal_{\Bcal_{\text{bar}}}^{(N,N)}(\vec{X};\vec{Y};m_A;B)
    =
    \label{eq:Bbar_Sdualized}
    \\
    &\quad=
    \Zcal_{\Scal}^{(N,N)}(\vec{X};\vec{Z};m_A)
    \Delta_N(\vec{Z};m_A) 
    \Zcal_{\Bcal_{\text{top}}}^{(N,N)}(\vec{Z};\vec{W};m_A;B)
    \Delta_N(\vec{W};m_A) 
    \Zcal_{\Scal^{-1}}^{(N,N)}(\vec{W};\vec{Y};m_A) 
    \nonumber\,,
    \\[5pt]
    &
    \Zcal_{\Bcal_{\text{top}}}^{(N,N)}(\vec{X};\vec{Y};m_A;E)
    =
    \label{eq:Btop_Sdualized}
    \\
    &\quad=
    \Zcal_{\Scal}^{(N,N)}(\vec{X};\vec{Z};m_A)
    \Delta_N(\vec{Z};m_A) 
    \Zcal_{\Bcal_{\text{bar}}}^{(N,N)}(\vec{Z};\vec{W};m_A;-E)
    \Delta_N(\vec{W};m_A) 
    \Zcal_{\Scal^{-1}}^{(N,N)}(\vec{W};\vec{Y};m_A) 
    \nonumber\,.
\end{align}
Their $\Tcal$-duality basic moves are 
\begin{align}
    &
    \Zcal_{\Bcal_{\text{bar}}}^{(N,N)}(\vec{X};\vec{Y};m_A;B)
    =
    \label{eq:Bbar_Tdualized}
    \\
    &\quad= 
    \Zcal_{\Tcal}^{(N,N)}(\vec{X};\vec{Z};m_A) 
    \Delta_N(\vec{Z};m_A) 
    \Zcal_{\Bcal_{\text{top}}}^{(N,N)}(\vec{Z};\vec{V};m_A;B)
    \Delta_N(\vec{V};m_A) 
    \Zcal_{\Bcal_{\text{bar}}}^{(N,N)}(\vec{V};\vec{W};m_A;B)
    \nonumber\\
    &\qquad\times
    \Delta_N(\vec{W};m_A)
    \Zcal_{\Tcal^{-1}}^{(N,N)}(\vec{W};\vec{Y};m_A) 
    \,, 
    \nonumber \\[5pt]
    &
    \Zcal_{\Bcal_{\text{top}}}^{(N,N)}(\vec{X};\vec{Y};m_A;E)
    = 
    \label{eq:Btop_Tdualized} 
    \\
    &\quad= 
    \Zcal_{\Tcal}^{(N,N)}(\vec{X};\vec{Z};m_A) 
    \Delta_N(\vec{Z};m_A) 
    \Zcal_{\Bcal_{\text{top}}}^{(N,N)}(\vec{Z};\vec{W};m_A;E)
    \Delta_N(\vec{W};m_A)
    \Zcal_{\Tcal^{-1}}^{(N,N)}(\vec{W};\vec{Y};m_A) 
    \,.\nonumber
\end{align}
Their $\Ttcal$-duality basic moves are 
\begin{align}
    &
    \Zcal_{\Bcal_{\text{bar}}}^{(N,N)}(\vec{X};\vec{Y};m_A;B)
    =
    \label{eq:Bbar_Ttdualized} 
    \\
    &\quad= 
    \Zcal_{\Ttcal}^{(N,N)}(\vec{X};\vec{Z};m_A) 
    \Delta_N(\vec{Z};m_A) 
    \Zcal_{\Bcal_{\text{bar}}}^{(N,N)}(\vec{Z};\vec{W};m_A;B)
    \Delta_N(\vec{W};m_A)
    \Zcal_{(\Ttcal)^{-1}}^{(N,N)}(\vec{W};\vec{Y};m_A) 
    \,, \nonumber\\[5pt]
    &
    \Zcal_{\Bcal_{\text{top}}}^{(N,N)}(\vec{X};\vec{Y};m_A;E)
    =
    \label{eq:Btop_Ttdualized}
    \\ 
    &\quad= 
    \Zcal_{\Ttcal}^{(N,N)}(\vec{X};\vec{Z};m_A) 
    \Delta_N(\vec{Z};m_A) 
    \Zcal_{\Bcal_{\text{top}}}^{(N,N)}(\vec{Z};\vec{V};m_A;E)
    \Delta_N(\vec{V};m_A) 
    \Zcal_{\Bcal_{\text{bar}}}^{(N,N)}(\vec{V};\vec{W};m_A;E)
    \nonumber \\
    &\qquad\times 
    \Delta_N(\vec{W};m_A)
    \Zcal_{(\Ttcal)^{-1}}^{(N,N)}(\vec{W};\vec{Y};m_A) 
    \,. \nonumber
\end{align}
All of these duality moves are proven in \cite{Comi:2026lcj}.

\section{Bulk-defect coupling}
\label{app:coupling_bulk-defect_1d-3d}

In this appendix, we briefly review the coupling procedure between the 3d bulk and the 1d defect theory realizing a vortex loop, and discuss its implementation on the $S^3_b$ partition function and SQM index.
In particular, we will discuss the appearance of the sphere deformation parameter $b$ in the 1d $\Ncal=4$ chiral multiplets in \eqref{eq:SQM_index_vortex_1dN=4}. 

To this end, we consider the higher-dimensional setup of \cite{Gadde:2013dda}, where a half-BPS surface defect in the 4d $\Ncal=2$ gauge theory is realized by coupling to the bulk theory the 2d $(2,2)$ gauge theory living on the support of the defect. We then dimensionally reduce the result to recover the 1d/3d coupled description employed in this paper.

\subsection{Embedding and superpotential coupling}
First, one needs to define the embedding of the 2d $(2,2)$ superconformal algebra into the 4d $\Ncal=2$ one. In fact, the insertion of a surface defect preserves only half of the supercharges, breaking the 4d $\Ncal=2$ superconformal algebra down to the 2d $(2,2)$ superconformal algebra, with an extra factor $U(1)_{\ell}$, which is the commutant of the embedding. By comparing the commutation relations of the preserved algebra with the ones obeyed by the supercharges of the 2d $(2,2)$ superconformal algebra, one can identify the unbroken 4d supercharges with the 2d ones, as well as the 4d and 2d bosonic generators. In the conventions of \cite{Gadde:2013dda} we get the following bosonic charges relations
\begin{subequations}
\begin{align}
    H_L+H_R=E\,, \qquad & H_L-H_R=h_{01}\,,
    \\
    J_A\equiv J_L-J_R=2r\,,\qquad & J_V\equiv J_L+J_R=4R+2h_{23}\,,
\end{align}
\label{eq:2d-4d_generators_relations}%
\end{subequations}
relating conformal dimension $E$, $SU(2)_R$ symmetry generator $R$, $U(1)_r$ charge $r$, and $01$ and $23$ planes rotations generators $h_{01}$, $h_{23}$ in 4d to the left/right moving scaling operators $H_{L,R}$ and R-symmetry generators $J_{L,R}$ in the 2d theory.  

In addition to \eqref{eq:2d-4d_generators_relations}, we have that $\ell\equiv R+h_{23}$ generates the $U(1)_{\ell}$ commutant. From the 2d theory viewpoint, this is a flavor symmetry under which the matter fields of the defect theory are charged after the embedding. 

The generators map \eqref{eq:2d-4d_generators_relations} induces a fugacity map between the 4d $\Ncal=2$ superconformal index on $S^3\times S^1$ and the 2d $(2,2)$ superconformal index on $T^2\simeq S^1\times S^1$, a.k.a.~flavored elliptic genus. We now review how to derive this map. 
These two observables can be defined as Witten indices refined by the fugacities keeping track of the maximal set of quantum numbers commuting with a given supercharge. In particular, we can define the $\Ncal=2$ superconformal index as
\begin{equation}
    \Ical_{\text{4d}} = \operatorname{Tr}\, (-1)^F \pfrak^{h_{23}-r} \qfrak^{h_{01}-r} \tfrak^{R+r} 
    \,,
    \label{eq:4d_index}
\end{equation}
where the trace runs over the Hilbert space of the theory on $S^3$, $(-1)^F$ is the fermion parity, and $\pfrak$, $\qfrak$, $\tfrak$ are fugacities for combinations of Cartan generators that commute with the chosen supercharge.
By the usual Witten argument, only the states satisfying the BPS condition $E- h_{01} - h_{23}-2R+r=0$ contribute to the index. 
We can define the 2d $(2,2)$ flavored elliptic genus as
\begin{align}
    \Ical_{\text{2d}} 
    &= 
    \operatorname{Tr}\,(-1)^F q^{H_L + \frac{J_L}{2}} t^{-J_L} \prod_j a_j^{f_j} 
    \nonumber\\
    &=
    \operatorname{Tr}\,(-1)^F q^{H_L + \frac{J_L}{2}} t^{-J_L} \, (a_{\ell})^{\ell} \, \prod_j \Tilde{a}_j^{\Tilde{f}_j} 
    \,,
    \label{eq:2d_index}
\end{align}
with $a_j$ and $f_j$ being respectively the Cartan fugacities and generators for the flavor symmetries of the 2d theory. In the second equality we singled out the Cartan fugacity $a_{\ell}$ and the generator $\ell$ for the flavor symmetry $U(1)_{\ell}$ coming from the embedding, while $\Tilde{a}_j$ and $\Tilde{f}_j$ are associated to the remaining flavor symmetries. The BPS condition for the states counted by the 2d index is $2H_R-J_R=0$. 
Note that the relations \eqref{eq:2d-4d_generators_relations} are indeed consistent with both the 4d and the 2d BPS condition.

We can now review how the embedding relations \eqref{eq:2d-4d_generators_relations} fix the 2d fugacities $q,t$ in terms of the 4d fugacities $\pfrak,\qfrak,\tfrak$, as discussed in \cite{Gadde:2013dda}. To do so, we express each exponent in \eqref{eq:4d_index} as a linear combination of 2d generators. Starting with $\qfrak$, we have:
\begin{align}
    h_{01}-r=H_L-H_R-\frac{J_L-J_R}{2}=H_L-\frac{J_L}{2}
    \,,
\end{align}
where in the first step we used \eqref{eq:2d-4d_generators_relations} and in the second one we employed the BPS condition. 
The $\pfrak$-exponent instead can be rewritten as
\begin{equation}
    h_{23}-r = 2\ell-J_L
    \,,
\end{equation}
which follows from the fact that
\begin{align}
    r = J_L-2R-h_{23} = J_L-2\ell+h_{23}
    \,,
\end{align}
where we used \eqref{eq:2d-4d_generators_relations} together with $\ell=R+h_{23}$. Lastly, we have
\begin{equation}
    R+r = J_L-R-h_{23}=J_L-\ell
    \,.
\end{equation}
This implies that upon embedding we have
\begin{align}
    \Ical_{\text{4d}}
    &=
    \operatorname{Tr}\,(-1)^F
    \qfrak^{H_L-\frac{J_L}{2}}\pfrak^{2\ell-J_L}\tfrak^{J_L-\ell}
    =
    \operatorname{Tr}\,(-1)^F
    \qfrak^{H_L} 
    \left(\qfrak^{-1/2}\pfrak^{-1}\tfrak\right)^{J_L} 
    \left(\frac{\pfrak^2}{\tfrak}\right)^{\ell}
    \,.
\end{align}
By comparing this form of the 4d index with \eqref{eq:2d_index}, we find that the embedding induces the 2d-4d fugacity map:
\begin{align}
    q=\qfrak\,,
    \qquad
    t=\frac{\pfrak \qfrak}{\tfrak}\,,
    \qquad
    a_{\ell}=\frac{\pfrak^2}{\tfrak}\,.
    \label{eq:2d-4d_fugacity_map}
\end{align}

We now turn to the second step of the procedure, which consists in turning on a cubic superpotential between the 2d chirals and the components of the 4d hypermultiplet that are projected onto the surface defect. This superpotential resembles the one we give in \eqref{eq:1d3d_coupling_cubic_superpotential}.

Consider a 2d $(2,2)$ $U(r)$ gauge theory with $N$ antifundamental chirals and $M$ fundamentals. This theory exhibits a $U(N)\times U(M)$ flavor symmetry which can be regarded as $SU(N)\times SU(M)\times U(1)_c$, where $U(1)_c$ is the relative (axial) factor between the two non-abelian ones\footnote{We are here neglecting the global form of the flavor symmetry, which would involve the quotient by discrete symmetry factors.}. It follows that all the chiral fields carry the same charge $c$ under $U(1)_c$. We now want to couple this gauge theory to a 4d $\Ncal=2$ free theory given by a $U(N)\times U(M)$ bifundamental hypermultiplet. If we work with canonical R-charges, we assign charge $\frac{1}{2}$ to the hypermultiplet under $SU(2)_R$. Moreover, since the field restricted to the defect is uncharged under rotations in the 23 plane, we have that the projection of the hyper down to 2d carries charge $\frac{1}{2}$ under the embedding commutant $U(1)_{\ell}$ symmetry. On the other hand, it is obviously uncharged under $U(1)_c$. Since we need the cubic superpotential coupling bulk and defect theory to be uncharged under any of the flavor symmetries, it follows that the $U(1)_c$ charge of the 2d chirals has to be fixed by the $U(1)_{\ell}$ charge of the projected hypermultiplet. In particular, we require
\begin{equation}
    2c + \frac{1}{2} = 0\,,
\end{equation}
which can be interpreted as the 2d chirals carrying charge $-\frac{1}{4}$ under $U(1)_{\ell}$. In other words, given $a_c$ the Cartan fugacity for $U(1)_c$, we reach the identification 
\begin{equation}
    (a_c)^2 = (a_{\ell})^{-1/2}
     = \frac{\sqrt{\tfrak}}{\pfrak}
     \,,
     \label{eq:superpotential_constraint_2d-4d}
\end{equation}
where we also employed \eqref{eq:2d-4d_fugacity_map}.

\subsection{Dimensional reduction}
The dimensional reduction of this argument down to 3d is straightforward. It has been shown \cite{Gadde:2011ia, Dolan:2011rp, Imamura:2011uw} that upon circle compactification the 4d superconformal index can be reduced to the 3d partition function on  $S^3_b$. This limit is taken by parametrizing the fugacities as
\begin{align}
    \qfrak = e^{-\rho b^{-1}}\,,\qquad 
    \pfrak = e^{-\rho b}\,,\qquad
    \tfrak = e^{-\rho \varepsilon}\,,
    \label{eq:parametrization_for_dimensional_reduction}
\end{align}
with $\rho>0$ proportional to the ratio between the radii of $S^1$ and $S^3$, and taking the limit $\rho\to 0^+$. Here $\varepsilon=\frac{Q}{2} + im_A$, with $Q=b+b^{-1}$. In this limit, the surface defects become codimension-two defects in the 3d theory wrapping an $S^1\subset S^3_b$, namely one of the two circles of $S^3_b$ on which the orbits of its $U(1)\times U(1)$ isometry degenerate, whose lengths are proportional to $b$ and $b^{-1}$.

The 2d superconformal index admits a finite-dimensional matrix integral representation in terms of theta-functions $\theta(x,q)\equiv(x;q)_\infty\,(q\,x^{-1};q)_\infty$, with $(x;q)_\infty\equiv\prod_{k=0}^{\infty}(1-x\,q^k)$. 
By means of the fugacity map \eqref{eq:2d-4d_fugacity_map}, we can leverage \eqref{eq:parametrization_for_dimensional_reduction} to dimensionally reduce the elliptic genus on $S^1\times S^1$ to a 1d $\Ncal=4$ supersymmetric gauged quantum mechanics (SQM) partition function on $S^1$, also referred to as SQM index. This SQM index, in turn, depends either on $b$ or on $b^{-1}$, representing which circle is wrapped by the defect.   
The limit can be evaluated using the limit
\begin{equation}
    \frac{\theta\left(e^{\alpha\rho},e^{\beta\rho} \right)}{\theta\left(e^{\gamma\rho},e^{\beta\rho}\right)}
    \;
    \xrightarrow[]{\,\, \rho\to 0^+ \,\,}
    \;
    \frac{\sin{\left(\frac{\pi\alpha}{\beta}\right)}}{\sin{\left(\frac{\pi\gamma}{\beta}\right)}}
    \,,
\end{equation}
where $\operatorname{Re}\beta<0$ so that $|e^{\beta\rho}|<1$.
By setting $a_c=e^{-i\rho\xi}$, the dimensionally reduced version of \eqref{eq:superpotential_constraint_2d-4d} reads
\begin{equation}
    \xi = \frac{ib}{2}-\frac{i\varepsilon}{4}\,,
\end{equation}
which can be mapped to the charge assignment conventions for the untwisted (i.e.~carrying R-charge 0) 3d $\Ncal=4$ hypermultiplet used in our paper by redefining
\begin{equation}
    m_A \to \frac{iQ}{2}-2m_A
    \,.
\end{equation}
This yields the identification
\begin{equation}
    \xi = \frac{ib}{2}-\frac{m_A}{2}\,.
    \label{eq:superpotential_constraint_1d-3d}
\end{equation}
In fact, if one performs the dimensional reduction of the 2d $(2,2)$ index in the original fugacities $q,t$, and then implements the relation \eqref{eq:superpotential_constraint_1d-3d} (together with the first and second of \eqref{eq:2d-4d_fugacity_map} and \eqref{eq:parametrization_for_dimensional_reduction} upon mapping $m_A \to \frac{iQ}{2}-2m_A$), the result turns out to be the SQM index in \eqref{eq:SQM_index_vortex_1dN=4}.

From the discussion above, we conclude that the presence of the squashing factor $b$ (or $b^{-1}$) inside the SQM index \eqref{eq:SQM_index_vortex_1dN=4} realizing the defect is ultimately due to the embedding of the 1d $\Ncal=4$ superconformal algebra preserved by the defect into the 3d $\Ncal=4$ setup. This is obviously combined with the presence of a cubic superpotential \eqref{eq:1d3d_coupling_cubic_superpotential} coupling the defect theory to the bulk, which fixes the charges under the commutant of the embedding of both the 1d chiral multiplets and the projection of the 3d hypermultiplet onto the defect support.

\section{Conjugation of vortex and dyon loops}
\label{app:conjugation}

In this appendix we show that the vortex loop difference operator, and more generally the dyon loop operator, enjoy the conjugation properties \eqref{eq:conjugation-property-adjoint}, \eqref{eq:conjugation-property-adjoint-dyons} with respect to the $\Ncal=2$ adjoint chiral field. In the computations involving the dualization of line defects, this is crucial in trading an untwisted vortex operator (suitable for acting on chirals with R-charge 0) for a twisted vortex operator (which acts correctly on twisted chirals with R-charge 1). 

We first consider the action on the adjoint chiral of the exponential shift operator only. Since all Cartans $Z_j$ with $j\in\Jcal$ are shifted by the same amount, the differences $Z_j-Z_k$ with both indices $j,k\in\Jcal$ or both in $j,k\in\overline{\Jcal}$ are left invariant, while only the pairs with one index in $\Jcal$ and the other in $\overline{\Jcal}$ contribute. Recalling \eqref{eq:inversion_N2_adjont_chiral}, we find
\begin{align}
    A_N(\vec{Z};\widehat{m}_A)\prod_{j\in\Jcal}e^{ib\vec{\partial}_{Z_{j}}}A_N(\vec{Z};m_A)
    &=
    \prod_{\substack{j\in\Jcal\\ k\in\overline{\Jcal}}}
    \frac{\sbfunc{-\tfrac{iQ}{2}+2m_A\pm(Z_j-Z_k+ib)}}{\sbfunc{-\tfrac{iQ}{2}+2m_A\pm(Z_j-Z_k)}}
    \nonumber\\
    &=
    \prod_{\substack{j\in\Jcal\\ k\in\overline{\Jcal}}}
    \frac{
    \sin\left(\pi b \left(Q+2im_A-i(Z_j-Z_k)\right)\right)
    }{
    \sin\left(\pi b \left(-2im_A-i(Z_j-Z_k)\right)\right)
    }
    \,,
    \label{eq:shift_sandwich_adj}
\end{align}
where in the second step we used the shift property \eqref{eq:sb_shift}. Now, instead of the shift operator only as we did above, consider enclosing the twisted operator $\Vloop_r^{(N)}(\vec{Z};\widehat{m}_A)$ between the two adjoints. Then we have a sum of terms over $\mathcal{J}\subset\{1,\dots,N\}$ with  $|\Jcal|=r$, and each term in the sum participates in a cancellation with some sine factors produced by the shift exponential \eqref{eq:shift_sandwich_adj}: 
\begin{align}
     &
     \prod_{\substack{j\in \Jcal \\ k\in \overline{\Jcal}}} 
     \frac{\sin \pi b\left(-2im_A-i(Z_j-Z_k)\right)}{\sin \pi b\left(-i(Z_j-Z_k)\right)} 
     \,
     \frac{\sin\pi b \left(Q+2im_A-i(Z_j-Z_k)\right)}{\sin\pi b \left(-2im_A-i(Z_j-Z_k)\right)}
     =
     \nonumber\\
     &=
     \prod_{\substack{j\in \Jcal \\ k\in \overline{\Jcal}}}\; \frac{\sin \pi b\left(Q+2im_A-i(Z_j-Z_k)\right)}{\sin \pi b\left(-i(Z_j-Z_k)\right)}
     \,.
\end{align}
Here the first factor on the l.h.s.~is the sine factor inside the definition of $\Vloop_r(\vec{Z};\widehat{m}_A)$, while the r.h.s.~we find reconstructs the sine factor of each term inside $\Vloop_r(\vec{Z};m_A)$.
This equality holds term by term in the sum, thus implying that the operator $\Vloop_r(\vec{Z};\widehat{m}_A)$ enjoys the conjugation property
\begin{align}
A_N(\vec{Z};\widehat{m}_A)
\VloopR{r}{N}(\vec{Z};\widehat{m}_A)
A_N(\vec{Z};m_A)
=
\VloopR{r}{N}(\vec{Z};m_A)
\,.
\end{align}
Repeating the same steps, one can also prove the following more general identity for dyons
\begin{align}
A_N(\vec{Z};\widehat{m}_A)
\DloopR{r,(1,q)}{N}(\pm\vec{Z};\widehat{m}_A) 
A_N(\vec{Z};m_A)
=
\DloopR{r,(1,q)}{N}(\pm\vec{Z};m_A)
\,.
\label{eq:general-conjugation-property}
\end{align}
Using \eqref{eq:inversion_N2_adjont_chiral}, the above result can also be conveniently rewritten as
\begin{subequations}
\begin{align}
    \DloopR{r,(1,q)}{N}(\vec{Z};\widehat{m}_A) A_N(\vec{Z};m_A) &= A_N(\vec{Z};m_A) \DloopR{r,(1,q)}{N}(\vec{Z};m_A)
    \,,\\
    \DloopR{r,(1,q)}{N}(\vec{Z};m_A) A_N(\vec{Z};\widehat{m}_A) &= A_N(\vec{Z};\widehat{m}_A) \DloopR{r,(1,q)}{N}(\vec{Z};\widehat{m}_A)
    \,.
\end{align}%
\label{eq:vortex_adj_conjugation}%
\end{subequations}

\section{Proof of crossing relations} 
\label{app:proofs}

In this appendix we collect the proofs of some crossing relations stated in the main text.

\subsection{\texorpdfstring{Dyon loops and the $\Scal$-wall}{Dyon loops and the S-wall}} 
\label{app:proof_loops_on_S}

Here we prove the crossing relations \eqref{eq:Dloops_on_S} between the dyon loop and the $\Scal^{\pm 1}$-wall. For definiteness, we illustrate the proof for \eqref{subeq:DS_SD_refl}, since \eqref{subeq:DS_SD} can be proven in full similarity. 

Consider the action of the $(1,+1)$-charged dyon loop on the $\Scal^{-1}$-wall.
Using the property $(\Scal\Tcal)^3=\bbone$, together with the relations \eqref{eq:loops_on_S} and \eqref{eq:loops_on_T}, we find
\begin{align}
    &
    \textcolor{redhot}{\DloopR{r,(1,+1)}{N}(\vec{X};m_A)}
    \Zcal_{\Scal^{-1}}^{(N,N)}(\vec{X};\vec{Y};m_A) 
    =
    \nonumber\\[5pt]
    &\quad=
    \textcolor{redhot}{\DloopR{r,(1,+1)}{N}(\vec{X};m_A)}
    \Zcal_{\Tcal}^{(N,N)}(\vec{X};\vec{Z}^{(1)};m_A) 
    \Delta_N(\vec{Z}^{(1)};m_A) 
    \Zcal_{\Scal}^{(N,N)}(\vec{Z}^{(1)};\vec{Z}^{(2)};m_A) 
    \nonumber\\
    &\qquad
    \times
    \Delta_N(\vec{Z}^{(2)};m_A) 
    \Zcal_{\Tcal}^{(N,N)}(\vec{Z}^{(2)};\vec{Z}^{(3)};m_A) 
    \Delta_N(\vec{Z}^{(3)};m_A) 
    \nonumber\\
    &\qquad
    \times
    \Zcal_{\Scal}^{(N,N)}(\vec{Z}^{(3)};\vec{Z}^{(4)};m_A) 
    \Delta_N(\vec{Z}^{(4)};m_A) 
    \Zcal_{\Tcal}^{(N,N)}(\vec{Z}^{(4)};\vec{Y};m_A) 
    \nonumber\\[5pt]
    &\quad=
    \Zcal_{\Tcal}^{(N,N)}(\vec{X};\vec{Z}^{(1)};m_A) 
    \textcolor{redhot}{\VloopL{r}{N}(-\vec{Z}^{(1)};m_A)}
    \Delta_N(\vec{Z}^{(1)};m_A) 
    \Zcal_{\Scal}^{(N,N)}(\vec{Z}^{(1)};\vec{Z}^{(2)};m_A) 
    \nonumber\\
    &\qquad
    \times
    \Delta_N(\vec{Z}^{(2)};m_A) 
    \Zcal_{\Tcal}^{(N,N)}(\vec{Z}^{(2)};\vec{Z}^{(3)};m_A) 
    \Delta_N(\vec{Z}^{(3)};m_A) 
    \nonumber\\
    &\qquad
    \times
    \Zcal_{\Scal}^{(N,N)}(\vec{Z}^{(3)};\vec{Z}^{(4)};m_A) 
    \Delta_N(\vec{Z}^{(4)};m_A) 
    \Zcal_{\Tcal}^{(N,N)}(\vec{Z}^{(4)};\vec{Y};m_A) 
    \nonumber\\[5pt]
    &\quad=
    \Zcal_{\Tcal}^{(N,N)}(\vec{X};\vec{Z}^{(1)};m_A) 
    \Delta_N(\vec{Z}^{(1)};m_A) 
    \textcolor{redhot}{\VloopR{r}{N}(\vec{Z}^{(1)};m_A)}
    \Zcal_{\Scal}^{(N,N)}(\vec{Z}^{(1)};\vec{Z}^{(2)};m_A) 
    \nonumber\\
    &\qquad
    \times
    \Delta_N(\vec{Z}^{(2)};m_A) 
    \Zcal_{\Tcal}^{(N,N)}(\vec{Z}^{(2)};\vec{Z}^{(3)};m_A) 
    \Delta_N(\vec{Z}^{(3)};m_A) 
    \nonumber\\
    &\qquad
    \times
    \Zcal_{\Scal}^{(N,N)}(\vec{Z}^{(3)};\vec{Z}^{(4)};m_A) 
    \Delta_N(\vec{Z}^{(4)};m_A) 
    \Zcal_{\Tcal}^{(N,N)}(\vec{Z}^{(4)};\vec{Y};m_A) 
    \nonumber\\[5pt]
    &\quad=
    \Zcal_{\Tcal}^{(N,N)}(\vec{X};\vec{Z}^{(1)};m_A) 
    \Delta_N(\vec{Z}^{(1)};m_A) 
    \Zcal_{\Scal}^{(N,N)}(\vec{Z}^{(1)};\vec{Z}^{(2)};m_A) 
    \textcolor{redhot}{\Wloop_r^{(N)}(-\vec{Z}^{(2)})}
    \nonumber\\
    &\qquad
    \times
    \Delta_N(\vec{Z}^{(2)};m_A) 
    \Zcal_{\Tcal}^{(N,N)}(\vec{Z}^{(2)};\vec{Z}^{(3)};m_A) 
    \Delta_N(\vec{Z}^{(3)};m_A) 
    \nonumber\\
    &\qquad
    \times
    \Zcal_{\Scal}^{(N,N)}(\vec{Z}^{(3)};\vec{Z}^{(4)};m_A) 
    \Delta_N(\vec{Z}^{(4)};m_A) 
    \Zcal_{\Tcal}^{(N,N)}(\vec{Z}^{(4)};\vec{Y};m_A) 
    \nonumber\\[5pt]
    &\quad=
    \Zcal_{\Tcal}^{(N,N)}(\vec{X};\vec{Z}^{(1)};m_A) 
    \Delta_N(\vec{Z}^{(1)};m_A) 
    \Zcal_{\Scal}^{(N,N)}(\vec{Z}^{(1)};\vec{Z}^{(2)};m_A) 
    \nonumber\\
    &\qquad
    \times
    \Delta_N(\vec{Z}^{(2)};m_A) 
    \Zcal_{\Tcal}^{(N,N)}(\vec{Z}^{(2)};\vec{Z}^{(3)};m_A) 
    \Delta_N(\vec{Z}^{(3)};m_A) 
    \nonumber\\
    &\qquad
    \times
    \textcolor{redhot}{\Wloop_r^{(N)}(-\vec{Z}^{(3)})}
    \Zcal_{\Scal}^{(N,N)}(\vec{Z}^{(3)};\vec{Z}^{(4)};m_A) 
    \Delta_N(\vec{Z}^{(4)};m_A) 
    \Zcal_{\Tcal}^{(N,N)}(\vec{Z}^{(4)};\vec{Y};m_A) 
    \nonumber\\[5pt]
    &\quad=
    \Zcal_{\Tcal}^{(N,N)}(\vec{X};\vec{Z}^{(1)};m_A) 
    \Delta_N(\vec{Z}^{(1)};m_A) 
    \Zcal_{\Scal}^{(N,N)}(\vec{Z}^{(1)};\vec{Z}^{(2)};m_A) 
    \nonumber\\
    &\qquad
    \times
    \Delta_N(\vec{Z}^{(2)};m_A) 
    \Zcal_{\Tcal}^{(N,N)}(\vec{Z}^{(2)};\vec{Z}^{(3)};m_A) 
    \Delta_N(\vec{Z}^{(3)};m_A) 
    \nonumber\\
    &\qquad
    \times
    \Zcal_{\Scal}^{(N,N)}(\vec{Z}^{(3)};\vec{Z}^{(4)};m_A) 
    \textcolor{redhot}{\VloopL{r}{N}(\vec{Z}^{(4)};m_A)}
    \Delta_N(\vec{Z}^{(4)};m_A) 
    \Zcal_{\Tcal}^{(N,N)}(\vec{Z}^{(4)};\vec{Y};m_A) 
    \nonumber\\[5pt]
    &\quad=
    \Zcal_{\Tcal}^{(N,N)}(\vec{X};\vec{Z}^{(1)};m_A) 
    \Delta_N(\vec{Z}^{(1)};m_A) 
    \Zcal_{\Scal}^{(N,N)}(\vec{Z}^{(1)};\vec{Z}^{(2)};m_A) 
    \nonumber\\
    &\qquad
    \times
    \Delta_N(\vec{Z}^{(2)};m_A) 
    \Zcal_{\Tcal}^{(N,N)}(\vec{Z}^{(2)};\vec{Z}^{(3)};m_A) 
    \Delta_N(\vec{Z}^{(3)};m_A) 
    \nonumber\\
    &\qquad
    \times
    \Zcal_{\Scal}^{(N,N)}(\vec{Z}^{(3)};\vec{Z}^{(4)};m_A) 
    \Delta_N(\vec{Z}^{(4)};m_A) 
    \textcolor{redhot}{\VloopR{r}{N}(-\vec{Z}^{(4)};m_A)}
    \Zcal_{\Tcal}^{(N,N)}(\vec{Z}^{(4)};\vec{Y};m_A) 
    \nonumber\\[5pt]
    &\quad=
    \Zcal_{\Tcal}^{(N,N)}(\vec{X};\vec{Z}^{(1)};m_A) 
    \Delta_N(\vec{Z}^{(1)};m_A) 
    \Zcal_{\Scal}^{(N,N)}(\vec{Z}^{(1)};\vec{Z}^{(2)};m_A) 
    \nonumber\\
    &\qquad
    \times
    \Delta_N(\vec{Z}^{(2)};m_A) 
    \Zcal_{\Tcal}^{(N,N)}(\vec{Z}^{(2)};\vec{Z}^{(3)};m_A) 
    \Delta_N(\vec{Z}^{(3)};m_A) 
    \nonumber\\
    &\qquad
    \times
    \Zcal_{\Scal}^{(N,N)}(\vec{Z}^{(3)};\vec{Z}^{(4)};m_A) 
    \Delta_N(\vec{Z}^{(4)};m_A) 
    \Zcal_{\Tcal}^{(N,N)}(\vec{Z}^{(4)};\vec{Y};m_A) 
    \textcolor{redhot}{\DloopL{r,(1,+1)}{N}(\vec{Z}^{(4)};m_A)}
    \nonumber\\[5pt]
    &\quad=
    \Zcal_{\Scal^{-1}}^{(N,N)}(\vec{X};\vec{Y};m_A) 
    \textcolor{redhot}{\DloopL{r,(1,+1)}{N}(\vec{Y};m_A)}
    \,,
    \label{eq:proof_DS_SD}
\end{align}
where we employed the hopping duality \eqref{eq:hopping_dyon} multiple times.
The loop operators have been colored in \textcolor{redhot}{red} in order to follow the computation more easily.

The relation \eqref{subeq:DS_SD_refl} on the $\Scal$-wall can be obtained from the equation above by reflection. 
In fact, setting $\vec{Y}=-\vec{Y}'$ and using the relation \eqref{subeq:relation_S_Sinv} between $\Scal$- and $\Scal^{-1}$-wall, \eqref{eq:proof_DS_SD} becomes
\begin{equation}
 \DloopR{r,(1,+1)}{N}(\vec{X};m_A)
    \Zcal_{\Scal}^{(N,N)}(\vec{X};\vec{Y}';m_A) 
    =
    \Zcal_{\Scal}^{(N,N)}(\vec{X};\vec{Y}';m_A) 
    \DloopL{r,(1,+1)}{N}(-\vec{Y}';m_A)
    \,.
\end{equation}

\subsection{\texorpdfstring{Loop operators and the $\Ttcal$-wall}{Loop operators and the Tt-wall}} 
\label{app:proof_loops_on_Tt}

In this appendix we prove the relations \eqref{eq:loops_on_Tt} between the loop operators and the $\Ttcal$-wall.
The strategy is always the same: we write $\Ttcal$ in one of the two equivalent forms \eqref{eq:def_Tt} and we let the loop operator cross one wall at a time, using the relations \eqref{eq:loops_on_S} and \eqref{eq:loops_on_T} together with the hopping duality \eqref{eq:hopping_dyon}.
We shall color in \textcolor{redhot}{red} the loop operators in order to improve the readability.\\

We start with the Wilson loop, using the representation $\Ttcal=\Tcal\Scal^{-1}\Tcal$: the loop is transparent to the first $\Tcal$-wall, it is traded for a vortex at the $\Scal$-wall and finally for a dyon at the last $\Tcal$-wall, thus proving \eqref{subeq:WTt_DtW}:
\begin{align}
    &
    \textcolor{redhot}{\Wloop_r^{(N)}(\vec{X})}
    \Zcal_{(\Ttcal)^{\pm1}}^{(N,N)}(\vec{X};\vec{Y};m_A)
    =
    \nonumber\\[5pt]
    &\quad=
    \textcolor{redhot}{\Wloop_r^{(N)}(\vec{X})}
    \Zcal_{\Tcal^{\pm1}}^{(N,N)}(\vec{X};\vec{Z}^{(1)};m_A) 
    \Delta_N(\vec{Z}^{(1)};m_A) 
    \Zcal_{\Scal^{\mp1}}^{(N,N)}(\vec{Z}^{(1)};\vec{Z}^{(2)};m_A) 
    \nonumber\\
    &\qquad
    \times
    \Delta_N(\vec{Z}^{(2)};m_A) 
    \Zcal_{\Tcal^{\pm1}}^{(N,N)}(\vec{Z}^{(2)};\vec{Y};m_A) 
    \nonumber\\[5pt]
    &\quad=
    \Zcal_{\Tcal^{\pm1}}^{(N,N)}(\vec{X};\vec{Z}^{(1)};m_A) 
    \Delta_N(\vec{Z}^{(1)};m_A) 
    \textcolor{redhot}{\Wloop_r^{(N)}(\vec{Z}^{(1)})}
    \Zcal_{\Scal^{\mp1}}^{(N,N)}(\vec{Z}^{(1)};\vec{Z}^{(2)};m_A) 
    \nonumber\\
    &\qquad
    \times
    \Delta_N(\vec{Z}^{(2)};m_A) 
    \Zcal_{\Tcal^{\pm1}}^{(N,N)}(\vec{Z}^{(2)};\vec{Y};m_A) 
    \nonumber\\[5pt]
    &\quad=
    \Zcal_{\Tcal^{\pm1}}^{(N,N)}(\vec{X};\vec{Z}^{(1)};m_A) 
    \Delta_N(\vec{Z}^{(1)};m_A) 
    \Zcal_{\Scal^{\mp1}}^{(N,N)}(\vec{Z}^{(1)};\vec{Z}^{(2)};m_A) 
    \textcolor{redhot}{\VloopL{r}{N}(\pm\vec{Z}^{(2)};m_A)} 
    \nonumber\\
    &\qquad
    \times
    \Delta_N(\vec{Z}^{(2)};m_A) 
    \Zcal_{\Tcal^{\pm1}}^{(N,N)}(\vec{Z}^{(2)};\vec{Y};m_A) 
    \nonumber\\[5pt]
    &\quad=
    \Zcal_{\Tcal^{\pm1}}^{(N,N)}(\vec{X};\vec{Z}^{(1)};m_A) 
    \Delta_N(\vec{Z}^{(1)};m_A) 
    \Zcal_{\Scal^{\mp1}}^{(N,N)}(\vec{Z}^{(1)};\vec{Z}^{(2)};m_A) 
    \nonumber\\
    &\qquad
    \times
    \Delta_N(\vec{Z}^{(2)};m_A) 
    \textcolor{redhot}{\VloopR{r}{N}(\mp\vec{Z}^{(2)};m_A)} 
    \Zcal_{\Tcal^{\pm1}}^{(N,N)}(\vec{Z}^{(2)};\vec{Y};m_A) 
    \nonumber\\[5pt]
    &\quad=
    \Zcal_{\Tcal^{\pm1}}^{(N,N)}(\vec{X};\vec{Z}^{(1)};m_A) 
    \Delta_N(\vec{Z}^{(1)};m_A) 
    \Zcal_{\Scal^{\mp1}}^{(N,N)}(\vec{Z}^{(1)};\vec{Z}^{(2)};m_A) 
    \nonumber\\
    &\qquad
    \times
    \Delta_N(\vec{Z}^{(2)};m_A) 
    \Zcal_{\Tcal^{\pm1}}^{(N,N)}(\vec{Z}^{(2)};\vec{Y};m_A) 
    \textcolor{redhot}{\DloopL{r,(1,\pm1)}{N}(\pm\vec{Y};m_A)} 
    \nonumber\\[5pt]
    &\quad=
    \Zcal_{(\Ttcal)^{\pm1}}^{(N,N)}(\vec{X};\vec{Y};m_A)
    \textcolor{redhot}{\DloopL{r,(1,\pm1)}{N}(\pm\vec{Y};m_A)} 
    \,.
    \label{eq:proof_Wloop_on_Tt}
\end{align}

For the vortex loop it is instead convenient to employ the representation $\Ttcal=\Scal^{\pm1}\Tcal^{-1}\Scal^{\mp1}$, so that the operator first meets an $\Scal$-wall.
The vortex is then traded for a Wilson loop, which is transparent to the $\Tcal$-wall, and turned back into a vortex at the last $\Scal$-wall.
This proves \eqref{subeq:VortexTt_TtVortex}:
\begin{align}
    &
    \textcolor{redhot}{\VloopR{r}{N}(\vec{X};m_A)}
    \Zcal_{(\Ttcal)^{\pm1}}^{(N,N)}(\vec{X};\vec{Y};m_A)
    =
    \nonumber\\[5pt]
    &\quad=
    \textcolor{redhot}{\VloopR{r}{N}(\vec{X};m_A)}
    \Zcal_{\Scal^{\mp1}}^{(N,N)}(\vec{X};\vec{Z}^{(1)};m_A)
    \Delta_N(\vec{Z}^{(1)};m_A) 
    \Zcal_{\Tcal^{\mp1}}^{(N,N)}(\vec{Z}^{(1)};\vec{Z}^{(2)};m_A)
    \nonumber\\
    &\qquad
    \times
    \Delta_N(\vec{Z}^{(2)};m_A) 
    \Zcal_{\Scal^{\pm1}}^{(N,N)}(\vec{Z}^{(2)};\vec{Y};m_A)
    \nonumber\\[5pt]
    &\quad=
    \Zcal_{\Scal^{\mp1}}^{(N,N)}(\vec{X};\vec{Z}^{(1)};m_A)
    \Delta_N(\vec{Z}^{(1)};m_A) 
    \textcolor{redhot}{\Wloop_r^{(N)}(\pm\vec{Z}^{(1)})}
    \Zcal_{\Tcal^{\mp1}}^{(N,N)}(\vec{Z}^{(1)};\vec{Z}^{(2)};m_A)
    \nonumber\\
    &\qquad
    \times
    \Delta_N(\vec{Z}^{(2)};m_A) 
    \Zcal_{\Scal^{\pm1}}^{(N,N)}(\vec{Z}^{(2)};\vec{Y};m_A)
    \nonumber\\[5pt]
    &\quad=
    \Zcal_{\Scal^{\mp1}}^{(N,N)}(\vec{X};\vec{Z}^{(1)};m_A)
    \Delta_N(\vec{Z}^{(1)};m_A) 
    \Zcal_{\Tcal^{\mp1}}^{(N,N)}(\vec{Z}^{(1)};\vec{Z}^{(2)};m_A)
    \Delta_N(\vec{Z}^{(2)};m_A) 
    \nonumber\\
    &\qquad
    \times
    \textcolor{redhot}{\Wloop_r^{(N)}(\pm\vec{Z}^{(2)})}
    \Zcal_{\Scal^{\pm1}}^{(N,N)}(\vec{Z}^{(2)};\vec{Y};m_A)
    \nonumber\\[5pt]
    &\quad=
    \Zcal_{\Scal^{\mp1}}^{(N,N)}(\vec{X};\vec{Z}^{(1)};m_A)
    \Delta_N(\vec{Z}^{(1)};m_A) 
    \Zcal_{\Tcal^{\mp1}}^{(N,N)}(\vec{Z}^{(1)};\vec{Z}^{(2)};m_A)
    \Delta_N(\vec{Z}^{(2)};m_A) 
    \nonumber\\
    &\qquad
    \times
    \Zcal_{\Scal^{\pm1}}^{(N,N)}(\vec{Z}^{(2)};\vec{Y};m_A)
    \textcolor{redhot}{\VloopL{r}{N}(-\vec{Y};m_A)}
    \nonumber\\[5pt]
    &\quad=
    \Zcal_{(\Ttcal)^{\pm1}}^{(N,N)}(\vec{X};\vec{Y};m_A)
    \textcolor{redhot}{\VloopL{r}{N}(-\vec{Y};m_A)}
    \,.
    \label{eq:proof_Vloop_on_Tt}
\end{align}

Finally, the same representation of $\Ttcal$ allows one to prove \eqref{subeq:DTt_TtW}: 
\begin{align}
    &
    \textcolor{redhot}{\DloopR{r,(1,\pm1)}{N}(\vec{X};m_A)} 
    \Zcal_{(\Ttcal)^{\pm1}}^{(N,N)}(\vec{X};\vec{Y};m_A)  
    =
    \nonumber\\[5pt]
    &\quad=
    \textcolor{redhot}{\DloopR{r,(1,\pm1)}{N}(\vec{X};m_A)} 
    \Zcal_{\Scal^{\mp1}}^{(N,N)}(\vec{X};\vec{Z}^{(1)};m_A) 
    \Delta_N(\vec{Z}^{(1)};m_A) 
    \Zcal_{\Tcal^{\mp1}}^{(N,N)}(\vec{Z}^{(1)};\vec{Z}^{(2)};m_A) 
    \nonumber\\
    &\qquad
    \times
    \Delta_N(\vec{Z}^{(2)};m_A) 
    \Zcal_{\Scal^{\pm1}}^{(N,N)}(\vec{Z}^{(2)};\vec{Y};m_A) 
    \nonumber\\[5pt]
    &\quad=
    \Zcal_{\Scal^{\mp1}}^{(N,N)}(\vec{X};\vec{Z}^{(1)};m_A) 
    \textcolor{redhot}{\DloopL{r,(1,\pm1)}{N}(\vec{Z}^{(1)};m_A)} 
    \Delta_N(\vec{Z}^{(1)};m_A) 
    \Zcal_{\Tcal^{\mp1}}^{(N,N)}(\vec{Z}^{(1)};\vec{Z}^{(2)};m_A) 
    \nonumber\\
    &\qquad
    \times
    \Delta_N(\vec{Z}^{(2)};m_A) 
    \Zcal_{\Scal^{\pm1}}^{(N,N)}(\vec{Z}^{(2)};\vec{Y};m_A) 
    \nonumber\\[5pt]
    &\quad=
    \Zcal_{\Scal^{\mp1}}^{(N,N)}(\vec{X};\vec{Z}^{(1)};m_A) 
    \Delta_N(\vec{Z}^{(1)};m_A) 
    \textcolor{redhot}{\DloopR{r,(1,\mp1)}{N}(-\vec{Z}^{(1)};m_A)} 
    \Zcal_{\Tcal^{\mp1}}^{(N,N)}(\vec{Z}^{(1)};\vec{Z}^{(2)};m_A) 
    \nonumber\\
    &\qquad
    \times
    \Delta_N(\vec{Z}^{(2)};m_A) 
    \Zcal_{\Scal^{\pm1}}^{(N,N)}(\vec{Z}^{(2)};\vec{Y};m_A) 
    \nonumber\\[5pt]
    &\quad=
    \Zcal_{\Scal^{\mp1}}^{(N,N)}(\vec{X};\vec{Z}^{(1)};m_A) 
    \Delta_N(\vec{Z}^{(1)};m_A) 
    \Zcal_{\Tcal^{\mp1}}^{(N,N)}(\vec{Z}^{(1)};\vec{Z}^{(2)};m_A) 
    \textcolor{redhot}{\VloopL{r}{N}(\vec{Z}^{(2)};m_A)} 
    \nonumber\\
    &\qquad
    \times
    \Delta_N(\vec{Z}^{(2)};m_A) 
    \Zcal_{\Scal^{\pm1}}^{(N,N)}(\vec{Z}^{(2)};\vec{Y};m_A) 
    \nonumber\\[5pt]
    &\quad=
    \Zcal_{\Scal^{\mp1}}^{(N,N)}(\vec{X};\vec{Z}^{(1)};m_A) 
    \Delta_N(\vec{Z}^{(1)};m_A) 
    \Zcal_{\Tcal^{\mp1}}^{(N,N)}(\vec{Z}^{(1)};\vec{Z}^{(2)};m_A) 
    \nonumber\\
    &\qquad
    \times
    \Delta_N(\vec{Z}^{(2)};m_A) 
    \textcolor{redhot}{\VloopR{r}{N}(-\vec{Z}^{(2)};m_A)} 
    \Zcal_{\Scal^{\pm1}}^{(N,N)}(\vec{Z}^{(2)};\vec{Y};m_A)
    \nonumber\\[5pt]
    &\quad=
    \Zcal_{\Scal^{\mp1}}^{(N,N)}(\vec{X};\vec{Z}^{(1)};m_A) 
    \Delta_N(\vec{Z}^{(1)};m_A) 
    \Zcal_{\Tcal^{\mp1}}^{(N,N)}(\vec{Z}^{(1)};\vec{Z}^{(2)};m_A) 
    \nonumber\\
    &\qquad
    \times
    \Delta_N(\vec{Z}^{(2)};m_A) 
    \Zcal_{\Scal^{\pm1}}^{(N,N)}(\vec{Z}^{(2)};\vec{Y};m_A)
    \textcolor{redhot}{\Wloop_r^{(N)}(\pm\vec{Y})}
    \nonumber\\[5pt]
    &\quad=
    \Zcal_{(\Ttcal)^{\pm1}}^{(N,N)}(\vec{X};\vec{Y};m_A)  
    \textcolor{redhot}{\Wloop_r^{(N)}(\pm\vec{Y})}
    \,.
    \label{eq:proof_Dloop_on_Tt}
\end{align}

\printbibliography

\endgroup
\end{document}